\documentclass[11pt,a4paper]{article}
\usepackage[T1]{fontenc}
\usepackage{lmodern,microtype}
\ifdefined\pdfgentounicode
  \IfFileExists{glyphtounicode.tex}{\input{glyphtounicode}\pdfgentounicode=1}{}
\fi
\usepackage{amsmath,amssymb,amsthm,mathtools}
\usepackage[a4paper,left=25mm,right=25mm,top=25mm,bottom=23mm,headsep=6mm,footskip=12mm]{geometry}
\usepackage{xcolor,fancyhdr,titlesec}
\usepackage{tikz}
\usetikzlibrary{arrows.meta,calc}
\usepackage{array,longtable}
\usepackage[colorlinks=true,bookmarksnumbered=true]{hyperref}

\definecolor{ink}{HTML}{173849}
\definecolor{accent}{HTML}{126369}
\definecolor{pale}{HTML}{EFF6F5}
\definecolor{rulecolor}{HTML}{B2C9C8}
\definecolor{muted}{HTML}{4F6169}
\title{Quantum theory from correlations}
\newcommand{\paperauthor}{Alexander Streltsov}
\author{\paperauthor}
\date{}
\hypersetup{pdftitle={Quantum theory from correlations},
  pdfauthor={\paperauthor},
  pdfsubject={A device-independent test of quantum theory: under information causality, one network table forces a theory to contain a full quantum subtheory},
  pdfkeywords={quantum foundations, device-independent certification, correlations, information causality, operational theories, Bell experiments, network correlations, entanglement swapping, gate teleportation, self-testing},
  linkcolor=black,citecolor=black,urlcolor=black}
\newcommand{\partlabel}{}
\fancypagestyle{firstpage}{\fancyhf{}
  \fancyfoot[R]{\small\sffamily\color{black}\thepage}}
\titleformat{\section}{\LARGE\sffamily\bfseries\color{black}}{\thesection}{.55em}{}
\titlespacing*{\section}{0pt}{12pt plus 2pt}{6pt}
\newcommand{\topic}[1]{\par\addvspace{5pt}{\sffamily\bfseries\color{black}#1}\par\nopagebreak}
\newcommand{\newsection}[2]{\clearpage\section{#1}\label{#2}}
\newtheoremstyle{local}{\topsep}{\topsep}{\itshape}{}{\bfseries}{.}{.5em}{}
\theoremstyle{local}
\newtheorem{theorem}{Theorem}
\newtheorem{lemma}{Lemma}

\newcommand{\C}{\mathbb C}

\newcommand{\T}{\mathcal T}
\newcommand{\Hil}{\mathcal H}

\newcommand{\PQ}{\mathcal P_{\C}}
\newcommand{\Tr}{\operatorname{Tr}}
\newcommand{\Herm}{\operatorname{Herm}}
\newcommand{\Den}{\operatorname{Den}}

\newcommand{\id}{\mathrm{id}}
\newcommand{\Ad}{\operatorname{Ad}}
\newcommand{\one}{I}
\newcommand{\ket}[1]{\lvert #1\rangle}
\newcommand{\bra}[1]{\langle #1\rvert}
\newcommand{\proj}[1]{\ket{#1}\!\bra{#1}}
\newcommand{\opt}{\mathbin{\boxtimes}}
\newcommand{\sref}[1]{Section~\ref{#1}}
\newcommand{\Sel}{\mathcal S}
\newcommand{\PS}{\mathcal P_{\T}^{\Sel}}
\newcommand{\lab}[1]{\mathsf{#1}}
\newcommand{\rw}{\mathsf w}
\newcommand{\gw}{\mathsf v}
\newcommand{\enc}{\eta}
\newcommand{\obs}{\vartheta}
\newcommand{\bellp}{\beta}
\newcommand{\gH}{\mathrm H}
\newcommand{\gT}{\mathrm T}
\newcommand{\CZ}{\mathrm{CZ}}
\newcommand{\SWAP}{\mathrm{SWAP}}

\titleformat{\subsection}{\Large\sffamily\bfseries\color{black}\raggedright}{}{0pt}{}
\titlespacing*{\subsection}{0pt}{11pt plus 2pt}{2pt}
\newcounter{mainsec}
\newcommand{\mainhead}[1]{\par\stepcounter{mainsec}\subsection*{\pdfbookmark[1]{#1}{main.\arabic{mainsec}}#1\markboth{#1}{}}}
\newcommand{\figcap}[3]{\par\vspace{5pt}\refstepcounter{figure}\label{#1}\begingroup\small\sffamily\raggedright
  {\bfseries\color{black}Fig.~\thefigure\ \textbar\ #2}\ #3\par\endgroup}
\newcommand{\tabcap}[3]{\refstepcounter{table}\label{#1}\begingroup\small\sffamily\raggedright
  {\bfseries\color{black}Table~\thetable\ \textbar\ #2}\ #3\par\endgroup}
\newcommand{\statebox}[3]{\par\smallskip
  \begingroup\setlength{\fboxsep}{10pt}\noindent
  \fcolorbox{rulecolor}{pale}{\begin{minipage}{\dimexpr\linewidth-2\fboxsep-2\fboxrule\relax}
  {\bfseries\color{black}Theorem~\ref{#1}} {\color{black}(#2)}{\bfseries\color{black}.}\enspace #3
  \end{minipage}}\endgroup\par\smallskip}
\newcommand{\startmethods}{\setcounter{section}{0}\renewcommand{\thesection}{M\arabic{section}}\renewcommand{\theHsection}{M.\arabic{section}}\renewcommand{\partlabel}{\enspace\textperiodcentered\enspace Methods}}
\newcommand{\startsupp}{\setcounter{section}{0}\renewcommand{\thesection}{S\arabic{section}}\renewcommand{\theHsection}{S.\arabic{section}}\renewcommand{\partlabel}{\enspace\textperiodcentered\enspace Supplementary Information}}
\usepackage{placeins}
\fancypagestyle{firstpage}{\fancyhf{}\fancyfoot[C]{\thepage}}
\newcommand{\prheadfont}{\normalfont\small\bfseries}
\newcommand{\prsecformat}{\titleformat{\section}{\prheadfont\filcenter}{\thesection.}{.5em}{\MakeUppercase}\titleformat{name=\section,numberless}{\prheadfont\filcenter}{}{0pt}{\MakeUppercase}\titlespacing{\section}{0pt}{3.4ex plus 1ex minus .2ex}{1.7ex plus .2ex}\titlespacing{name=\section,numberless}{0pt}{3.4ex plus 1ex minus .2ex}{1.7ex plus .2ex}}
\newcommand{\prsubsecformat}{\titleformat{\section}{\prheadfont\filcenter}{\thesection.}{.5em}{}\titleformat{name=\section,numberless}{\prheadfont\filcenter}{}{0pt}{\MakeUppercase}\titlespacing{\section}{0pt}{3.0ex plus 1ex minus .2ex}{1.4ex plus .2ex}\titlespacing{name=\section,numberless}{0pt}{3.4ex plus 1ex minus .2ex}{1.7ex plus .2ex}}
\prsecformat
\titleformat{name=\subsection,numberless}{\prheadfont\filcenter}{}{0pt}{\MakeUppercase}
\titlespacing{name=\subsection,numberless}{0pt}{3.4ex plus 1ex minus .2ex}{1.7ex plus .2ex}
\renewcommand{\mainhead}[1]{\par\stepcounter{mainsec}\subsection*{\NoCaseChange{\pdfbookmark[1]{#1}{main.\arabic{mainsec}}}#1}}
\newcommand{\prheading}[1]{\par\addvspace{3.4ex plus 1ex minus .2ex}{\prheadfont\centering\MakeUppercase{#1}\par}\nopagebreak
  \addvspace{1.7ex plus .2ex}}
\newcommand{\topicfont}{\normalfont\small\bfseries}
\renewcommand{\topic}[1]{\par\addvspace{2.4ex plus .6ex minus .2ex}{\topicfont\centering #1\par}\nopagebreak\addvspace{1.0ex plus .2ex}}
\renewcommand{\newsection}[2]{\section{#1}\label{#2}}
\renewcommand{\startmethods}{\FloatBarrier\setcounter{section}{0}\renewcommand{\thesection}{M\arabic{section}}\renewcommand{\theHsection}{M.\arabic{section}}\renewcommand{\partlabel}{\enspace\textperiodcentered\enspace Methods}\prheading{Methods}\prsubsecformat
  \renewcommand{\topicfont}{\normalfont\small\itshape}}
\renewcommand{\startsupp}{\setcounter{section}{0}\renewcommand{\thesection}{S\arabic{section}}\renewcommand{\theHsection}{S.\arabic{section}}\renewcommand{\partlabel}{\enspace\textperiodcentered\enspace Supplementary Information}\prsecformat\renewcommand{\topicfont}{\normalfont\small\bfseries}}
\renewcommand{\statebox}[3]{\par\addvspace{\topsep}\noindent{\bfseries Theorem~\ref{#1}}#2\textbf{.}\enspace{\itshape #3\par}\addvspace{\topsep}}
\renewcommand{\figcap}[3]{\par\vspace{6pt}\refstepcounter{figure}\label{#1}\begingroup\small\setlength{\parindent}{0pt}\setlength{\leftskip}{0pt}\setlength{\rightskip}{0pt}\setlength{\parfillskip}{0pt plus 1fil}FIG.~\thefigure.\ #2\ #3\par\endgroup}
\renewcommand{\tabcap}[3]{\refstepcounter{table}\label{#1}\begingroup\small\setlength{\parindent}{0pt}\setlength{\leftskip}{0pt}\setlength{\rightskip}{0pt}\setlength{\parfillskip}{0pt plus 1fil}TABLE~\thetable.\ #2\ #3\par\endgroup}
\newenvironment{assertions}{\begin{list}{}{\setlength{\leftmargin}{2.6em}\setlength{\labelwidth}{2.2em}\setlength{\labelsep}{.4em}\setlength{\itemsep}{1.5pt}\setlength{\parsep}{0pt}\setlength{\topsep}{3pt plus 1pt}\setlength{\partopsep}{0pt}}}{\end{list}}
\newenvironment{prabstract}{\begin{list}{}{\setlength{\leftmargin}{.07\linewidth}\setlength{\rightmargin}{\leftmargin}\setlength{\listparindent}{1.2em}\setlength{\itemindent}{1.2em}\setlength{\parsep}{0pt}\setlength{\topsep}{0pt}}\item\relax\small}{\end{list}}
\newtheorem{restatement}[theorem]{Formal restatement of Theorem}
\definecolor{figblue}{HTML}{0072B2}
\definecolor{figorange}{HTML}{D55E00}
\definecolor{figgrey}{HTML}{E2E5E8}
\definecolor{figline}{HTML}{1A1A1A}
\tikzset{
  figpic/.style={x=1cm,y=1cm,>={Stealth[length=4.6pt,width=3.8pt]},line cap=round,line join=round},
  figlab/.style={draw=figline,line width=.6pt,rounded corners=1.6pt,fill=white,inner sep=1.5pt,
                 minimum width=10mm,minimum height=6.2mm,font=\small,text=black},
  fighub/.style={figlab,fill=figgrey,line width=.8pt},
  figdev/.style={figlab,fill=figgrey},
  figsrc/.style={circle,fill=figline,inner sep=1.6pt},
  figwire/.style={draw=figline,line width=.7pt},
  figdata/.style={draw=figorange,line width=.7pt},
  figenc/.style={draw=figblue,line width=.95pt},
  figlink/.style={figenc,dash pattern=on 2.6pt off 1.7pt},
  figtext/.style={font=\sffamily\footnotesize,text=black,inner sep=1.5pt},
  figmath/.style={font=\footnotesize,text=black,inner sep=1.5pt},
  fignote/.style={font=\sffamily\footnotesize,text=black,inner sep=1pt,align=center},
  figpan/.style={font=\sffamily\bfseries,text=black,inner sep=0pt,anchor=base west}}
\begin{document}
\thispagestyle{firstpage}
\begin{center}
{\large\bfseries Quantum theory from correlations\par}
\vspace{2.2ex}
{\renewcommand{\thefootnote}{\fnsymbol{footnote}}\paperauthor\footnote{\href{mailto:astrel@ippt.pan.pl}{astrel@ippt.pan.pl}}\par}
\vspace{.7ex}
{\small\itshape Institute of Fundamental Technological Research, Polish Academy of Sciences\\
Pawi\'nskiego 5B, 02-106 Warsaw, Poland\par}
\end{center}
\setcounter{footnote}{0}
\pdfbookmark[0]{Main text}{maintext}
\begin{prabstract}
Quantum mechanics describes nature through an abstract mathematical formalism, yet experiments record only the statistics of their outcomes. Do these statistics force the formalism, or could a different theory reproduce them? Here we show that the correlations of a single experiment can certify that a theory contains quantum mechanics. We work in a finite-dimensional framework in which a theory allows any deterministic operation it can approximate to arbitrary accuracy. We also assume information causality, under which the information a receiver can gain about independent random bits, summed over all possible requests, cannot exceed the number of bits sent. If such a theory reproduces the quantum predictions for one network experiment exactly, with seven laboratories and eight independent sources, then it contains systems that behave like quantum bits: alone and in any number, their states, measurements and transformations are precisely those of quantum mechanics. The certification is device-independent: these systems are built from the tested devices, about whose inner workings nothing is assumed. The theory then reproduces every correlation that quantum mechanics predicts for finite-dimensional systems.
\end{prabstract}
\vspace{2.6ex}\par

Physical theories are tested by comparing their predictions with the results of experiments. Many experiments central to quantum theory probe correlations between the outcomes of measurements made in distant laboratories. Each laboratory chooses a measurement setting and records an outcome. Repeating the experiment reveals how often each combination of outcomes occurs for a given choice of settings. Bell showed that such statistics alone can rule out a whole class of theories~\cite{bell}. Suppose that the measurement settings are chosen freely and that each outcome is determined solely by the local setting and by properties that the measured system carries from its source. Then the correlations between distant laboratories obey limits known as Bell inequalities~\cite{bell,chsh}. Quantum theory predicts that measurements on entangled systems can violate these limits, and experiments have confirmed this prediction~\cite{freedmanclauser,aspect1981,aspect1982,hensen,giustina,shalm}. Such a violation can be established from the observed statistics alone, without knowing how the devices work. A violation tells us which theories we can rule out. Can correlations also tell us which theory nature obeys? Quantum theory obtains its predictions from a formalism of states, measurements, transformations and a rule for combining systems, none of which is observed directly. Can correlations single out this formalism, or could a different theory reproduce everything that is observed?

Two lines of work address this question.
Many reconstructions derive the formalism from specific assumptions, for example about continuous reversible transformations, purification, local tomography~\cite{hardy,cdpderivation,masanes} or the existence of ideal measurements~\cite{cabello}. Device-independent methods start from the
correlations. Self-testing infers the states, measurements and transformations of
uncharacterized devices from their correlations
alone~\cite{mayersyao,selftestreview,ruv,buildingblocks,instruments,sarkar,idealselftest}. These methods treat the
devices as black boxes, but they assume that the boxes obey quantum
theory. Principles that constrain correlations without this assumption,
such as the absence of signalling~\cite{pr}, information
causality~\cite{ic} and macroscopic locality~\cite{ml}, do not single
out the quantum correlations~\cite{almostquantum,icnotq}. A set of
correlations, moreover, does not by itself determine states or transformations.
Whether a
theory, and not only a device, can be identified from correlations was
asked in ref.~\cite{theoryselftest}. Recent work explores this question for an effective theory derived from
the preparations and measurements of an experiment~\cite{teleportation}.
The proposed hierarchy of tests requires certain correlations to remain
stable through arbitrarily many teleportation steps.
In our approach, information causality allows us to infer
the behaviour of the devices under repeated teleportation from the
correlations of a single finite network experiment.

We show that the network in Fig.~\ref{fig:experiments} provides a
device-independent test for a full quantum subtheory, in which states,
measurements and transformations are exactly those of quantum theory. Within the operational framework below, we assume one further principle, information causality~\cite{ic}. Summed over all possible requests, the information in the receiver's guesses about the requested bits cannot exceed the number of bits sent. If the theory reproduces the correlations of the network exactly, then
it contains such a subtheory (Theorem~\ref{thm:code}), built from the
tested devices.

\mainhead{A network test for a quantum subtheory}
We describe a theory operationally, in terms of what experimenters can do and observe~\cite{barrett,cdp}. A theory has an elementary system, and it describes
experiments on any number of copies of it. It specifies which
preparations, measurements and transformations exist, and it assigns
probabilities to the outcomes of every experiment built from them.
A preparation is a state \(\omega\), a measurement is a list of
effects \(e_a\), and \(e_a(\omega)\) is the probability of outcome
\(a\). Theories described in this way are known as general probabilistic theories~\cite{barrett,cdp}. We
assume the usual rules of such a description (Methods, assumptions F1--F7). Preparations can
be mixed, and a later device can be chosen according to an earlier
outcome. Independent devices compose in parallel, and the outcome
probabilities in one laboratory do not depend on choices made in
another.
Deterministic channels are closed under limits. If their outcome probabilities converge in every experiment, including those with a reference system, the limiting channel belongs to the theory. Each system has
finitely many independent state parameters, but their number is not
prescribed.

In an experiment, laboratories \(i=1,\dots,N\) choose settings
\(x_i\) and record outcomes \(a_i\). A table lists the outcome
probabilities \(p(a_1,\dots,a_N|x_1,\dots,x_N)\) of
an experiment for all choices of its settings. A
theory attains a table if some of its devices, arranged as in the
experiment, produce exactly these probabilities.
The two premises below concern tables, and neither refers to how a device works.

\begin{figure}[t]
\centering
\begin{tikzpicture}[figpic,
  wl/.style={font=\scriptsize,text=black,inner sep=1.7pt}]
\node[fighub,align=center,minimum height=9mm,inner sep=2pt] (H) at (0,0) {\(\lab C\)\\[-3pt]{\sffamily\scriptsize hub}};
\foreach \s/\q/\t/\pa/\pb/\pc/\pd in {-1/{}/l/south west/south east/north east/north west,
                                      1/{'}/r/south east/south west/north west/north east}{
  \node[figlab] (a\t) at (\s*3.1,1.45) {\(\lab X\q_1\)};
  \node[figlab] (b\t) at (\s*6.2,0) {\(\lab X\q_2\)};
  \node[figlab] (c\t) at (\s*3.1,-1.45) {\(\lab X\q_3\)};
  \draw[figwire] (H) -- node[wl,anchor=\pa,pos=.24] {\(\rw\q_1\)}
     node[figsrc,pos=.5] {} node[wl,anchor=\pa,pos=.76] {\(\bar\rw\q_1\)} (a\t);
  \draw[figwire] (a\t) -- node[wl,anchor=\pb,pos=.24] {\(\rw\q_2\)}
     node[figsrc,pos=.5] {} node[wl,anchor=\pb,pos=.76] {\(\bar\rw\q_2\)} (b\t);
  \draw[figwire] (b\t) -- node[wl,anchor=\pc,pos=.24] {\(\rw\q_3\)}
     node[figsrc,pos=.5] {} node[wl,anchor=\pc,pos=.76] {\(\bar\rw\q_3\)} (c\t);
  \draw[figwire] (c\t) -- node[wl,anchor=\pd,pos=.24] {\(\rw\q_4\)}
     node[figsrc,pos=.5] (fourth\t) {} node[wl,anchor=\pd,pos=.76] {\(\bar\rw\q_4\)} (H);
}
\draw[figenc,line width=1.55pt,shorten >=.4pt] (fourthl) -- coordinate[pos=.36] (blockwire) (H);
\node[figtext,text=figblue] (blocklabel) at (blockwire |- cl) {block \(A_k\)};
\draw[figblue,line width=.55pt,-{Stealth[length=3.8pt,width=3.4pt]},shorten >=1.7pt]
  (blocklabel.north) -- (blockwire);
\node[fignote] at (-3.1,0) {first ring};
\node[fignote] at (3.1,0) {second ring};
\end{tikzpicture}
\figcap{fig:experiments}{The network of Theorem~\ref{thm:code}.}{Boxes are laboratories
and dots are independent sources. Each edge carries the two wires of one
source. In the quantum strategy,
every source emits an entangled pair of qubits. The highlighted wire \(\bar\rw_4\) carries the block \(A_k\) of \(k\) elementary systems.}
\end{figure}
In a device-independent test the experimenters do not know which
systems their devices exchange. A network consists of
independent sources and of laboratories.
Each source distributes systems to two laboratories. Each laboratory
applies one measurement, selected by its setting, to everything it
receives. We do not specify what the sources emit or how
many elementary systems travel along each wire. Within quantum theory, networks with independent sources can certify Bell measurements~\cite{renoubsm} and, indirectly, arbitrary quantum states and measurements~\cite{starself}. One can also compare physical theories by asking which Bell correlations they allow after entanglement swapping~\cite{adaptivechsh,iteratedchsh,stablechsh}.

Our network has seven laboratories and eight sources (Fig.~\ref{fig:experiments}). They form two
rings that share one laboratory, the hub. The reference table
\(P^\star\) is defined by a quantum strategy. Quantum theory serves
only to compute its entries, not to describe the experiment. Every source emits a
maximally entangled pair of qubits. Every laboratory can test its qubits
with Pauli measurements. Each of the six ring laboratories can also
perform a Bell measurement on its two qubits. The hub holds four qubits
and has five further settings. Each of them measures in a maximally
entangled basis of its two pairs of qubits, rotated by one of five
gates: the identity, the Hadamard gate, the \(\pi/8\) gate, the
controlled-\(Z\) gate and the swap. In quantum theory such a measurement
teleports two qubits and applies the gate, up to a recorded Pauli
operator~\cite{leung}. The table \(P^\star\) lists the joint outcome
probabilities of the seven laboratories for all combinations of their
settings (Methods).

A theory need not use qubits to attain \(P^\star\). Our principle
concerns all Bell experiments of the theory, in which
two laboratories measure a shared preparation, each
with finitely many settings. Information causality~\cite{ic} limits what such an experiment adds to classical communication. Suppose that one laboratory, Alice, is given a list of independent fair bits, and that the other, Bob, is asked to guess one of them. Alice does not know which. She may send Bob a message of a fixed number of bits. Alice and Bob may each measure their part of a shared state in a Bell experiment. Alice chooses her setting according to her bits and composes the message from her bits and her outcome. Bob may choose his setting using both the requested index and the message. He uses the index, the message and his outcome to make his guess. The principle of information causality (IC) states that the information which Bob's guess carries about the requested bit, added up over all the bits he may be asked for, is at most the number of bits in the message (Methods). This bound must hold for every shared preparation allowed by the theory.

Classical and quantum theory obey information causality~\cite{ic}. So does every theory without post-quantum correlations, in which the table of every Bell experiment is also the table of a quantum state and quantum measurements, for example quantum theory over the real numbers~\cite{stueckelberg,mckagueReal,hardywootters} and every subtheory of quantum theory. Information causality excludes correlations such as those of a Popescu--Rohrlich box~\cite{pr,ic}, but not all correlations that are outside the quantum set~\cite{icnotq}. For bounds on correlators, see refs.~\cite{iccorrelators,allcock}.

The theorem uses the formalism of quantum theory, in which states are density matrices that determine the outcome probabilities for all quantum measurements. Deterministic transformations are quantum channels, and independent systems compose by the tensor product.

\statebox{thm:code}{}{Consider
a theory in the operational framework that obeys information causality (IC), and suppose that it attains the table \(P^\star\). Then the
theory contains a full quantum subtheory. There are a number \(k\) and a
physical operation on a block of \(k\) elementary systems, the selector, which
acts as a projection. Its range is the code, and the following holds for
every \(n\). The states of \(n\) blocks in the code are exactly the
density matrices of \(n\) qubits. On these states, the measurements of the theory act exactly as quantum measurements on \(n\) qubits. Its transformations, followed by the
selector, act on them exactly as the quantum operations. Independent
copies of the code compose by the tensor product.}

The formal statement appears in \sref{sec:code} of the Methods. The code consists of the states that the selector leaves unchanged. The correspondence
with quantum theory is
exact, and one block size and one selector serve all \(n\). In
particular every unitary gate on any number of blocks is a physical
operation of the theory. This is what we call a full quantum
subtheory.

The test is device-independent. Beyond the table \(P^\star\) and
(IC), it uses only
the operational framework, with independent sources and separated
laboratories. Unlike a
self-test, its conclusion is not limited to these devices: it describes
every state, measurement and transformation that the theory has on the
code. The proof is constructive, and the subtheory is built from the tested devices themselves. The selector, the
encoded states and a universal set of gates are compositions of the
sources and measurements of the experiment, or limits of such
compositions.

\begin{figure}[t]
\centering
\begin{tikzpicture}[figpic,
  slab/.style={figlab,minimum width=8.5mm,minimum height=5.6mm,font=\footnotesize},
  shub/.style={fighub,minimum width=8.5mm,minimum height=5.6mm,font=\footnotesize}]
\begin{scope}[shift={(-5.85,0)}]
  \node[figpan] at (-1.85,1.8) {a};
  \node[slab,font=\sffamily\footnotesize] (T) at (-.95,.1) {test};
  \node[figsrc] (S) at (.05,.1) {};
  \draw[figwire] (T) -- (S);
  \draw[figenc,->] (S) -- (1.5,.1);
  \draw[figdata,->] (-.95,.9) node[figmath,above] {\(c\)} -- (T);
  \draw[figdata,->] (T) -- (-.95,-.7) node[figmath,below] {\(a\)};
  \node[figmath,above] at (.85,.14) {\(\enc(\pi^{\mathsf T}_{a|c})\)};
\end{scope}
\begin{scope}[shift={(-1.95,0)}]
  \node[figpan] at (-1.85,1.8) {b};
  \node[slab,font=\sffamily\footnotesize] (B) at (0,.1) {Bell};
  \node[figsrc] (S1) at (-.95,.1) {}; \node[figsrc] (S2) at (.95,.1) {};
  \draw[figwire] (S1) -- (B) -- (S2);
  \draw[figenc] (S1) -- (-1.7,.1);
  \draw[figenc] (S2) -- (1.7,.1);
  \draw[figdata,->] (B) -- (0,-.7) node[figmath,below] {\(j\)};
  \draw[figlink] (-1.7,.1) to[out=85,in=95,looseness=1.05] (1.7,.1);
  \node[figmath] at (0,1.38) {\((\enc\otimes\enc)(\bellp_j)\)};
  \node[figsrc] at (-.95,.1) {}; \node[figsrc] at (.95,.1) {};
\end{scope}
\begin{scope}[shift={(1.95,0)}]
  \node[figpan] at (-1.85,1.8) {c};
  \node[shub] (H) at (0,-.85) {\(\lab C\)};
  \node[slab] (X1) at (-1.3,.2) {\(\lab X_1\)};
  \node[slab] (X2) at (0,1.2) {\(\lab X_2\)};
  \node[slab] (X3) at (1.3,.2) {\(\lab X_3\)};
  \draw[figwire] (H) -- node[figsrc,pos=.5] {} (X1);
  \draw[figwire] (X1) -- node[figsrc,pos=.5] {} (X2);
  \draw[figwire] (X2) -- node[figsrc,pos=.5] {} (X3);
  \draw[figwire] (X3) -- node[figsrc,pos=.5] {} (H);
  \draw[figlink] ($(H)!.34!(X1)$) to[out=65,in=115,looseness=1.6] ($(H)!.34!(X3)$);
  \node[figtext] at (0,.18) {link};
\end{scope}
\begin{scope}[shift={(5.85,0)}]
  \node[figpan] at (-1.85,1.8) {d};
  \node[shub,minimum width=12mm] (M) at (0,.05) {\(U\)};
  \draw[figdata,->] (M.north) -- (0,.68) node[figmath,above] {\(j\)};
  \draw[figenc,->] (-.2,-.85) -- (-.2,-.23);
  \draw[figenc,->] (.2,-.85) -- (.2,-.23);
  \node[figmath,below] at (0,-.85) {\((\enc\otimes\enc)(\rho)\)};
  \draw[figlink] (M.west) to[out=180,in=-90,looseness=1.1] (-1.3,.62);
  \draw[figenc,->] (-1.3,.62) -- (-1.3,1.22);
  \draw[figlink] (M.east) to[out=0,in=-90,looseness=1.1] (1.3,.62);
  \draw[figenc,->] (1.3,.62) -- (1.3,1.22);
  \node[figmath,above] at (0,1.22) {\((\enc\otimes\enc)(\tau_jU\rho\,U^\dagger\tau_j)\)};
  \node[figtext] at (-1.08,-.2) {link};
  \node[figtext] at (1.08,-.2) {link};
\end{scope}
\end{tikzpicture}
\figcap{fig:proof}{How the network table yields quantum theory.}{\textbf{a}, Pauli tests steer the partner wire into one of six states that define the encoder \(\enc\). \textbf{b}, By (IC), a Bell measurement with outcome \(j\) leaves the partner wires in the encoded Bell state \((\enc\otimes\enc)(\bellp_j)\). \textbf{c}, Three entanglement swaps around a ring, each with outcome \(0\), create a link with both ends at the hub. \textbf{d}, Using both links, the hub measurement teleports an encoded input and applies gate \(U\) followed by the Pauli operator \(\tau_j=\sigma_{j_1}\otimes\sigma_{j_2}\) determined by outcome \(j=(j_1,j_2)\). Repetition removes \(\tau_j\). Encoded states are drawn in blue, and settings and outcomes in orange.}
\end{figure}
\mainhead{From correlations to the quantum formalism}
The proof of Theorem~\ref{thm:code} obtains transformations from
correlations by teleportation
(Fig.~\ref{fig:proof}). We outline the argument here. The Methods summarize its main ingredients, and the
Supplementary Information gives the full proof.

The table first relates the system on each wire to a qubit. Its entries show that the two
wires of each source pass the Pauli tests of an entangled pair. A test
outcome on one wire leaves the other in one of six states. Their linear
combinations assign a vector in the state span of that wire to every \(2\times2\) Hermitian matrix. This assignment is the encoder (Fig.~\ref{fig:proof}a). On
these encoded vectors every device of the table has the statistics of its
quantum operator. At this point it is not known whether all encoded
density matrices are states.

We next determine the states that the Bell measurements leave on other systems. The table specifies probabilities only for the measurements in the network. To identify the states, we need to predict what every measurement of the theory would give. This is where information causality enters. In a Bell experiment, one ring laboratory measures
its two wires, and the partners of these wires are measured together. We
add an arbitrary measurement of the theory to the settings of the partners. For each Pauli matrix, the ring laboratory can obtain a sign in two ways: as the product of the outcomes of its two Pauli tests, or from the outcome of its Bell measurement. The table shows that each of these signs agrees with certainty with the product of the outcomes of the partners' tests of the same matrix. Suppose now that the ring laboratory holds two random bits. Because of these perfect correlations, a single transmitted bit lets the partners recover the first of them with certainty, and by information causality their guess based on the added measurement and the message must be independent of the second bit (Supplementary \sref{sec:rigidity}). This holds only if the two signs have the same correlations with the added measurement. For everything that the partners can observe, the Bell measurement thus acts as the combination of Pauli tests that represents it in quantum theory.
Since the added measurement is arbitrary, a Bell measurement leaves the
partners of its two wires in an encoded Bell state, as in entanglement swapping
(Fig.~\ref{fig:proof}b). Information causality thus does more than bound
correlations. It converts the statistics of a device into a statement
about the states that the device leaves on other systems.

The rings turn this result into teleportation. Three Bell measurements around
a ring connect the two wires that the ring sends to the hub by an
encoded Bell state, a link (Fig.~\ref{fig:proof}c). A hub
measurement on an arbitrary input and on one end of each link
sends the input into the code. On encoded inputs, the hub measurement acts as the corresponding rotated Bell measurement. It therefore applies its gate, up
to a recorded Pauli operator (Fig.~\ref{fig:proof}d). The output appears on the other ends of the links. Since each ring returns to the hub, these are hub wires as well, so the output can be the input of the next hub measurement, and the step can be repeated.

To correct the output, we adapt Nielsen's idea of using further teleportations~\cite{nielsen}. Teleportations without a
gate are repeated until the recorded operators cancel. After \(t\)
rounds this fails with probability at most \((15/16)^{t-1}\), and the
limit is a transformation of the theory. For the identity setting we adjoin an ancilla from the second ring, apply this channel and discard the ancilla. This gives the one-block selector of Theorem~\ref{thm:code}. The selector leaves every encoded state unchanged and maps every other state of the block into the code. It thus resembles the recovery operation of a quantum error-correcting code, although here we do not require protection against noise. The Hadamard, \(\pi/8\) and
controlled-\(Z\) gates approximate every unitary on any number of blocks~\cite{universal}, and
closure under limits makes all unitaries available. They turn one encoded state into every pure state and, with
auxiliary blocks, the Pauli tests into every quantum measurement. The code contains nothing else, because any
further state or measurement would give a negative probability with one
of these.

\mainhead{Discussion}

We have shown that correlations can certify not only quantum devices but quantum theory itself. If a theory in our operational framework obeys information causality and reproduces the correlations of a single network experiment exactly, then it contains a full quantum subtheory (Theorem~\ref{thm:code}). Its systems are encoded in blocks of elementary systems. Their states and measurements are exactly those of quantum theory. Physical transformations followed by the selector realize exactly the quantum operations on the code. Independent copies of the code compose by the tensor product. The selector, the encoded states and the gates of this subtheory are assembled from the tested devices. The theory then reproduces every correlation of finite-dimensional quantum theory and contains quantum systems of every finite dimension. For example, a three-level system can be encoded in the subspace spanned by three of the four basis states of two qubits. In general, \(n\) qubits suffice for a \(d\)-level system whenever \(2^n\ge d\). What is certified is a code inside the tested systems. The code may occupy part or all of the state space of a block. The theorem does not describe the states of a block outside the code, and it does not determine how many elementary systems form a block. Hence it does not show that the elementary system itself is a quantum system, whose states are density matrices and whose measurements are quantum measurements, or that the theory contains nothing beyond quantum theory.

For alternatives to quantum theory the theorem has a concrete
meaning. A theory in this framework that obeys information causality and passes the network test cannot avoid quantum theory, whatever else it
contains. In particular, real quantum theory as defined in refs.~\cite{hardywootters,realqt} cannot pass the test. When independent sources prepare a product state, some quantum network correlations lie outside real quantum theory~\cite{realqt}. The product assumption matters here. If independence requires only that separate measurements on the sources give statistically independent outcomes, real quantum theory can reproduce all finite quantum network correlations~\cite{realindep}. Under our assumptions, a full quantum subtheory
can be certified in the way quantum devices are certified, from the
correlations of uncalibrated devices, here in one finite experiment and
under one natural principle. Information causality by itself does not single out the quantum correlations~\cite{icnotq}.

Several questions remain open. What is the smallest experiment that can certify a full quantum subtheory? Our quantum strategy requires only sixteen qubits, and no measurement acts on more than four. An experimental test must also ensure that the sources are independent and that each laboratory acts only on the systems it receives. Since an experiment can reproduce the ideal table only approximately, such a test requires a version of Theorem~\ref{thm:code} that tolerates noise. Our proof uses information causality in the two-bit protocol described above, but does the network table already force a full quantum subtheory under (F1)--(F7) alone? The possibility of deriving quantum behaviour from weaker assumptions also opens an interesting direction for quantum cryptography. Security proofs, including device-independent ones~\cite{diqkd}, usually assume that an eavesdropper obeys quantum theory. Some key distribution protocols are secure even against an eavesdropper constrained only by no-signalling~\cite{bhk}. A multipartite version of information causality also suffices to prove security against individual attacks in a device-independent key distribution protocol~\cite{icqkd}. Theorem~\ref{thm:code} shows that every measurement acts on the code as a quantum measurement and every transformation, followed by the selector, as a quantum operation. Could quantum protocols carried out on the code therefore remain secure against an eavesdropper with access to all devices allowed by the theory? If so, within our framework, security could be established from information causality and the observed network correlations alone.

\startmethods
\pdfbookmark[0]{Methods}{methods}
\newsection{The operational framework}{sec:rules}
Sections~\ref{sec:rules}--\ref{sec:brief} state the framework,
Theorem~\ref{thm:code} and the network precisely, and they summarize the
proof.

The framework describes a theory by the probabilities that it assigns to experiments,
and it reduces to familiar notions in quantum theory. It consists of
the assumptions (F1)--(F7) below, which follow the usual description of
general probabilistic theories~\cite{barrett,cdp}. Nothing below is
assumed to be quantum. Classical probability
theory and quantum theory over the real or the complex numbers satisfy
all the rules. The state spaces are finite-dimensional, but their
dimension and their shape are not prescribed. Additional structural assumptions that reconstructions of quantum theory often make, such as local tomography, purification or reversible dynamics, are not made.

\emph{(F1) Systems.} The theory has one elementary system \(A\), the
carrier. The power \(A_n\) consists of \(n\) copies of it. A wire connects two devices, for example a source and a laboratory, and carries some power of \(A\) from one to the other. The power \(A_0\) is the empty wire, which carries nothing. If the carrier is a \(d\)-level quantum system, \(A_n\)
has the Hilbert space \((\C^d)^{\otimes n}\).

\emph{(F2) States.}
A preparation of \(A_n\) is normalized if it prepares the system with probability one, without selecting a recorded outcome. On \(A_n\) the normalized preparations, the states, form a compact convex set
\(\Omega_n\). Their real span \(V_n\), the state span, is finite dimensional, and its elements are called vectors. In quantum theory \(V_n\) is the space of Hermitian
matrices, and the states are the density matrices.
The part of a preparation or of an instrument that belongs to one
recorded outcome is called a branch, and the probability of the outcome
is its weight. Each nonzero preparation branch is \(p\omega\),
where \(\omega\in\Omega_n\) and \(0<p\le1\), so that every preparation branch lies in \(V_n\). Finite ensembles can be
prepared and their labels recorded. The vectors \(t\omega\) with \(t\ge0\) and \(\omega\in\Omega_n\) are
the unnormalized states, also called substates. In quantum theory the vectors are all Hermitian matrices, and the substates are the positive ones.

\emph{(F3) Effects.} An effect is an outcome of a physical measurement. For an effect \(e\), \(e(\omega)\) is the probability of
its outcome in the state \(\omega\).
If a preparation produces \(\omega_1\) with probability \(p\) and
\(\omega_2\) otherwise, then
\[
 e\bigl(p\omega_1+(1-p)\omega_2\bigr)=
 p\,e(\omega_1)+(1-p)e(\omega_2).
\]
Thus \(e\) is affine on \(\Omega_n\).
In quantum theory
a measurement is described by a positive-operator-valued measure (POVM), a family of positive matrices that sum to the identity, and \(e(\rho)=\Tr(E\rho)\) for one of these matrices \(E\).
Here \(\rho\) is the density matrix of the measured system.
Effects separate normalized states: if two states are different, then at least one effect gives them different probabilities. Preparations that no measurement can tell apart are therefore described by the same state, as in quantum theory, where a density matrix \(\rho\) is determined by the probabilities \(\Tr(E\rho)\) of all POVM elements \(E\).

\emph{(F4) Observations and causality.} Causality gives one discard effect \(u_n\),
a linear functional on \(V_n\) with \(u_n(\omega)=1\) on
\(\Omega_n\). In quantum theory it is the trace, \(u_n(\rho)=\Tr\rho\).
Since the normalized states lie in the hyperplane \(u_n=1\)
and span \(V_n\), each affine function \(e\) in (F3) extends uniquely
to a linear functional on \(V_n\).
An observation of \(A_n\) is a finite family of effects summing to \(u_n\),
as the elements of a POVM sum to the identity in quantum theory. It describes a measurement of the theory.
Every observation sums to the same
effect \(u_n\). The outcome probabilities in one laboratory therefore do
not depend on the measurement that is chosen in another. This property
is called causality. By (F3) and the discard effect, a vector on which every effect vanishes is
zero.

\emph{(F5) Composition and conditional states.} Devices compose in sequence and in parallel. A device can be used repeatedly, and independent copies can be run in parallel. For compatible branches, parallel and sequential composition satisfy the interchange law
\[
 (T\opt U)\circ(R\opt S)=(T\circ R)\opt(U\circ S).
\] Physical parallel composition
\(\opt\) is associative, has reversible swaps and has the empty wire
\(A_0\) as its unit. A swap is a deterministic channel that exchanges two systems placed side by side, taking \(v\opt w\) to \(w\opt v\), and a second swap undoes it. Swaps that implement the same permutation of wires give the same channel. Placing the empty wire beside a system, a state or a device changes nothing. In quantum theory the swap is the unitary that exchanges two subsystems, and the empty wire is the trivial system with Hilbert space \(\C\). Independent preparations and effects satisfy
\((e\opt f)(v\opt w)=e(v)f(w)\). The product \(\opt\) is general: it is the parallel composition of the theory, whatever the theory is. In quantum theory it is the tensor product.
Products need not span the joint space, because local tomography is not
assumed. For a vector \(\mu\) of two systems and an effect \(e\) of the
first, \(e\cdot\mu=(e\opt\id)\mu\) is the vector left on the second. In
quantum theory it is the unnormalized conditional state
\(\Tr_1[(E\otimes\one)\rho]\), whose trace is the probability of the
outcome.

\emph{(F6) Transformations.} An instrument is a device that receives a system, records an outcome and passes a system on. It is described by a finite family of linear maps
\((T_o)_o\), one for each recorded outcome \(o\), whose sum is a
deterministic channel, a map that preserves the discard effect \(u\).
For an instrument with input \(A_m\) and output \(A_n\), this means
\(u_n\circ T=u_m\) for \(T=\sum_o T_o\). Applying \(T\) and then
discarding its output is equivalent to discarding the input directly.
In quantum theory the discard effect is the trace, so this condition is precisely
trace preservation, \(\Tr[T(X)]=\Tr X\) for every input matrix \(X\).
A deterministic quantum channel is a completely positive trace-preserving (CPTP) map, and a quantum instrument is a family of completely positive maps whose sum is a CPTP map. The map \(T_o\) is the branch of the outcome \(o\). It takes a state \(\omega\) to the substate \(T_o(\omega)\), whose weight is the probability of \(o\). Like an effect, a branch acts linearly on the state span: appending any output effect gives probabilities that respect input mixtures and branch weights, and those output effects separate the resulting substates. One can append independently prepared
auxiliaries, discard wires, join outcome labels by summing their branches,
and choose a later device using an actual earlier outcome on compatible
ports.
A reference system, or reference for short, is a further power \(A_s\), with \(s\ge0\), that is
carried beside the systems under study and left untouched. The reference
and the systems under study may be prepared in any joint state allowed
by the theory. Their joint state need not be a product. A map \(\Lambda\) then acts on
the joint span as \(\Lambda\opt\id_{A_s}\), which is
\(\Lambda\otimes\id\) in quantum theory. A statement that holds beside
every reference remains true when the systems are part of a larger one.
Two events, that is, two devices or two of their branches, are equal if substituting one for the other in any circuit of the theory preserves all outcome probabilities. Such circuits may
carry a reference \(A_s\) alongside the device under test. In every such circuit, joining outcomes sums the corresponding branches. Without local tomography, equality of the maps on the input system alone need not imply equality of the events.

\emph{(F7) Closure.} Deterministic channels are closed under operational
limits, meaning convergence of their outcome probabilities in tests
including references. That is, if the outcome probabilities of a sequence of deterministic
channels converge in every test, also beside a reference, the limit is
a deterministic channel of the theory. We refer to this assumption
as closure. In quantum theory it holds, since channels form a compact
set.

\emph{Tables.} A table lists the outcome probabilities of an
experiment for all choices of its settings. The theory attains a table
if some of its devices, arranged as in the experiment, produce exactly
these probabilities. Let \(G\) specify finite
preparation labels \(x\), measurement settings \(y\), and outcomes \(b\) for
each setting. We call \(G\) a menu. For this menu,
a prepare-and-measure table \(P\) on \(A_n\) in the theory under study
and a quantum table \(P^{\rm q}\) on \(\C^D\) have entries
\begin{equation}
  P_{x,(b,y)}=e_{b|y}(\omega_x),\qquad
  P^{\rm q}_{x,(b,y)}=\Tr(\rho_x E_{b|y}).
  \label{eq:table}
\end{equation}
Here \(\omega_x\) is a state and \((e_{b|y})_b\) an observation of \(A_n\), \(\rho_x\) is a density matrix and each family \((E_{b|y})_b\) is a
POVM.
Write \(\T\) for the theory and \(\PQ(D;G)\) for the set of quantum tables on
\(\C^{D}\), with all density matrices \(\rho_x\) and all POVMs
\((E_{b|y})_b\).

\emph{Quantum notation.} \(\Herm_D\) is the real vector space of
Hermitian \(D\times D\) matrices, of dimension \(D^2\), and \(\Den(\Hil)\)
is the set of density matrices on a Hilbert space \(\Hil\). The
maximally entangled vector of two \(D\)-level systems is
\(\ket{\Omega_D}=D^{-1/2}\sum_{i=0}^{D-1}\ket i\otimes\ket i\). It should
not be confused with the state sets \(\Omega_n\). For a unitary \(W\), \(\Ad_W(X)=WXW^\dagger\) is the conjugation by \(W\).

\newsection{\texorpdfstring{Formal statement of Theorem~\ref*{thm:code}}{Formal statement of Theorem 1}}{sec:code}
In a network nothing identifies the systems that the devices
exchange: a wire may carry any power \(A_n\) of the carrier \(A\). Hence a qubit need not be a carrier, or a power of the carrier. It can be encoded in a block of several carriers and occupy only a part of its state space, like a logical qubit in an error-correcting code. Theorem~\ref{thm:code} states
that one principle and one table force
such a code on a block \(A_k\) of \(k\) carriers.
The block size \(k\) may depend on how the devices realize the table,
but it is independent of the number of qubits. We use the same code
on each of \(n\) blocks to encode \(n\) qubits in \(kn\) carriers.

\topic{Selectors and codes}
A \emph{selector} on a block \(A_k\) is a deterministic channel \(\Sel\)
with \(\Sel^2=\Sel\), also beside every reference.
For every \(s\ge0\) and every joint state \(\omega\in\Omega_{k+s}\)
of the block and a reference \(A_s\), we have
\[
 (\Sel\opt\id_{A_s})^2(\omega)=(\Sel\opt\id_{A_s})(\omega).
\]
Its output states form
the \emph{code}. In the related construction of a quantum subtheory by hyperdecoherence~\cite{leeselby}, pure states of the subtheory must also be pure in the full theory. We impose no such requirement on the code. On \(n\) blocks use \(\Sel^{\opt n}\). Let
\(\PS(A_{kn};G)\) consist of the tables with entries
\(e_{b|y}(\Sel^{\opt n}\omega_x)\), for arbitrary preparations and
observations of \(A_{kn}\).

\topic{The two premises}
In a \emph{network}, finitely many independent sources each prepare a
state of some power \(A_n\) and distribute its \(n\) carriers among laboratories.
A wire connects a source to one laboratory. For example, if a
source sends \(r\) carriers to one laboratory and the remaining \(n-r\)
to another, its two wires carry \(A_r\) and \(A_{n-r}\), respectively.
Each laboratory applies one observation,
selected by its setting, to all the wires it holds. The table lists the
joint outcome probabilities. The theory may use any number of carriers in
each wire. The preparation of the whole network is the product of the states of
its sources (F5).

\emph{(IC) Information causality.} A \emph{Bell experiment} of \(\T\) consists of two laboratories that share a state \(\mu\in\Omega_{m+n}\), one holding its first \(m\) carriers and the other its last \(n\). For its setting \(x\), chosen from a finite list, the first laboratory applies the observation \((e_{a|x})_a\), and for its setting \(y\) the second applies \((f_{b|y})_b\). The table of the experiment has the entries
\[
 p(a,b|x,y)=(e_{a|x}\opt f_{b|y})(\mu).
\]
Information causality~\cite{ic} limits what the two laboratories, Alice and Bob, achieve with such an experiment in the following task (Fig.~\ref{fig:ic} in Supplementary \sref{out:proof}). Alice is given bits \(z_0,\ldots,z_{N-1}\), which are independent and take each of the values \(0\) and \(1\) with probability \(1/2\). Bob is given an index \(i\in\{0,\ldots,N-1\}\) and has to guess the bit \(z_i\). Alice chooses her setting \(x\) as a function of her bits, and she sends Bob a message of \(\ell\) classical bits, which is a function of her bits and of her outcome \(a\). Bob chooses his setting \(y\) as a function of \(i\) and of the message, and his guess \(\hat z\in\{0,1\}\) is a function of \(i\), of the message and of his outcome \(b\). Let \(\mathcal I_i\) be the Shannon mutual information, in bits, between the bit \(z_i\) and the guess \(\hat z\) when Bob is given the index \(i\). Its formula is recalled in Supplementary \sref{sec:rigidity}. For every Bell experiment of \(\T\), all \(N\) and \(\ell\) and all such functions,
\[
 \mathcal I_0+\mathcal I_1+\cdots+\mathcal I_{N-1}\le\ell .
\]
Thus the information in Bob's guesses, summed over the possible requests, is at most \(\ell\) bits, whatever the two laboratories share. This is the condition of ref.~\cite{ic}, required of every Bell experiment of the theory. Here Alice sends classical bits. A variant in which she sends a physical system of bounded information capacity has been used to constrain how locally quantum systems compose~\cite{patracomposition}.

\emph{(R) The ring table is attained.} The theory attains the table
\(P^\star\) of \sref{sec:rings}, in which seven laboratories perform
Pauli tests and Bell measurements on eight entangled pairs in two
rings.

\smallskip
\begingroup
\samepage
\begin{restatement}[A reusable qubit code]\label{thm:code}
Assume the framework (F1)--(F7) of \sref{sec:rules}, (IC) and (R). There are
\(k\ge1\), a selector \(\Sel\) on \(A_k\) and an injective linear map
\(\enc:\Herm_2\to V_k\) with the following properties for all
\(m,n\ge1\). Let \(\enc_n:\Herm_{2^n}\to V_{kn}\) be the linear map with
\(\enc_n(X_1\otimes\cdots\otimes X_n)=\enc(X_1)\opt\cdots\opt\enc(X_n)\).
\begin{assertions}
\item[\emph{(i)}] Beside every reference \(A_s\), \(\Sel^{\opt n}\) is
idempotent with range \(\enc_n(\Herm_{2^n})\opt V_s\).
\item[\emph{(ii)}] The code states are
\(\Sel^{\opt n}\Omega_{kn}=\enc_n(\Den(\C^{2^n}))\). For every observation \((e_b)_b\) of \(A_{kn}\) there is a POVM
\((E_b)_b\) on \(n\) qubits such that
\[
 e_b\bigl(\enc_n(X)\bigr)=\Tr(E_b X)
\]
for every outcome \(b\) and every \(X\in\Herm_{2^n}\).
Conversely, for every POVM \((E_b)_b\) on \(n\) qubits there is an observation
\((e_b)_b\) of \(A_{kn}\) that satisfies the same equality for every
outcome \(b\) and every \(X\in\Herm_{2^n}\).
\item[\emph{(iii)}] For every instrument \((T_o)_o:A_{km}\to A_{kn}\) of \(\T\) there
is a finite family \((\Phi_o)_o\) of completely positive maps from \(m\)
to \(n\) qubits such that \(\sum_o\Phi_o\) is trace preserving and
\[
 \Sel^{\opt n}T_o\bigl(\enc_m(X)\bigr)=\enc_n\bigl(\Phi_o(X)\bigr)
\]
for every outcome \(o\) and every \(X\in\Herm_{2^m}\).
Conversely, for every quantum instrument \((\Phi_o)_o\) from
\(m\) to \(n\) qubits with finitely many outcomes
there is an instrument \((T_o)_o:A_{km}\to A_{kn}\) of \(\T\)
that satisfies the same equality for every outcome \(o\) and every
\(X\in\Herm_{2^m}\).
\end{assertions}
\end{restatement}
\endgroup
\smallskip

We call the qubit code \emph{reusable} because the same encoding
and selector work for any number of blocks, even when the encoded
qubits are entangled.

\begin{samepage}
\emph{Different system types.} We assume a common elementary system \(A\)
in (F1) for simplicity. The proof also applies when different wires carry
arbitrary system types, with (F2)--(F7) and (IC) understood accordingly.
The block is then the system \(B\) carried by the hub wire \(\bar\rw_4\),
and \(n\) blocks form \(B^{\opt n}\). In each teleportation round the hub
measures the two inputs together with one end of a fresh link from each
ring (Fig.~\ref{fig:station}b). The inputs occupy the measurement ports for
the other ends, \(\bar\rw_4\) and \(\bar\rw_4'\). These unmeasured ends
carry the output, so each output system has the type required at the
corresponding input of the next round.\par
\end{samepage}

\newsection{A network of two rings}{sec:rings}
We now define the table \(P^\star\) in premise (R) of
Theorem~\ref{thm:code}.

\topic{Laboratories, sources and wires}
There are seven laboratories, a hub \(\lab C\) and \(\lab X_i,\lab X_i'\)
for \(i=1,2,3\) (Fig.~\ref{fig:experiments}). Put \(\lab X_0=\lab X_4=\lab C\), and likewise with
primes. There are eight independent sources. For \(i=1,\ldots,4\) the
\(i\)th source of the first ring sends a wire \(\rw_i\) to
\(\lab X_{i-1}\) and a wire \(\bar\rw_i\) to \(\lab X_i\). The second ring
is built in the same way from wires \(\rw_i',\bar\rw_i'\) and the
laboratories \(\lab X_i'\). Thus \(\lab X_i\) holds \(\bar\rw_i\) and
\(\rw_{i+1}\), and the hub holds
\(\bar\rw_4,\bar\rw_4',\rw_1,\rw_1'\). For any wire \(\gw\), its
\emph{partner} \(\bar\gw\) is the other wire of its source. Laboratories
sharing a source are \emph{neighbours}. Two laboratories share at most
one source, and no three laboratories are pairwise neighbours.

\topic{The table \(P^\star\)}
The quantum strategy below only defines the numbers in \(P^\star\).
Premise (R) asks the theory to reproduce them with devices of its own,
and quantum theory is not assumed. In the quantum strategy each source emits the Bell state
\begin{equation*}
  \ket{\Omega_2}=\frac{\ket{00}+\ket{11}}{\sqrt{2}},
\end{equation*}
with one qubit on each wire. Let \(\sigma_0=\one\), let
\(\sigma_1,\sigma_2,\sigma_3\) be the Pauli matrices, and put
\begin{equation*}
  \pi_{a|c}=\frac{\one+a\sigma_c}{2},\qquad a=\pm1.
\end{equation*}
\begin{samepage}
For a pair
\(j=(j_1,j_2)\) of labels write \(\tau_j=\sigma_{j_1}\otimes\sigma_{j_2}\), a Pauli matrix of two qubits.
Write the labels \(0,1,2,3\) in binary as \(00,01,10,11\), respectively.
The sum \(i\oplus j\) of two labels adds their binary digits modulo~2.
In each position, equal digits give \(0\) and different digits give \(1\).
For example, \(01\oplus11=10\), so \(1\oplus3=2\).
Similarly, \(1\oplus2=3\), \(2\oplus3=1\) and
\(j\oplus j=0\). We add pairs componentwise, so
\((1,2)\oplus(3,2)=(1\oplus3,2\oplus2)=(2,0)\).
Then
\begin{equation*}
  \sigma_i\sigma_j\propto\sigma_{i\oplus j}
  \qquad\text{and}\qquad
  \tau_i\tau_j\propto\tau_{i\oplus j}.
\end{equation*}
\end{samepage}

\emph{Tests.} For each wire \(\gw\) of a laboratory and each
\(c\in\{1,2,3\}\) there is a setting \((\gw,c)\). It measures
\(\sigma_c\) on \(\gw\) and \(\sigma_3\) on the other wires held there,
and records one sign per wire (Fig.~\ref{fig:settings}a).

\emph{Rings.} Each \(\lab X_i\) and \(\lab X_i'\) with \(i=1,2,3\) has
one more setting, the Bell measurement with the projectors
\begin{equation*}
  \bellp_j=(\sigma_j\otimes\one)\proj{\Omega_2}(\sigma_j\otimes\one),
  \qquad 0\le j\le3,
\end{equation*}
onto the four Bell states, and \(\bellp=\bellp_0\) (Fig.~\ref{fig:settings}b).

\emph{Hub.} The hub has five more settings, labelled by the two-qubit
unitaries
\begin{equation*}
  U\in\{\one,\ \gH\otimes\one,\ \gT\otimes\one,\ \CZ,\ \SWAP\}.
\end{equation*}
Here \(\gH\) is the Hadamard matrix,
\(\gT=\operatorname{diag}(1,e^{i\pi/4})\) and
\(\CZ=\operatorname{diag}(1,1,1,-1)\). Order the hub qubits as
\((\bar\rw_4,\bar\rw_4';\rw_1,\rw_1')\). Setting \(U\) measures in the
orthonormal basis
\begin{equation*}
  \ket{B^U_j}=(U^\dagger\tau_j\otimes\one)\ket{\Omega_4}
\end{equation*}
of \(\C^4\otimes\C^4\). Here the outcome \(j=(j_1,j_2)\) is an ordered pair.
Each factor in \(\tau_j=\sigma_{j_1}\otimes\sigma_{j_2}\) can be any of
the four matrices \(\one,\sigma_1,\sigma_2,\sigma_3\). This gives
16 distinct matrices \(\tau_j\), one for each outcome
(Fig.~\ref{fig:settings}c). The first factor \(\C^4\) holds the qubits \(\bar\rw_4,\bar\rw_4'\) and the second the qubits \(\rw_1,\rw_1'\), \(\one\) is the identity of the second factor, and
\begin{equation*}
  \ket{\Omega_4}=\frac12\sum_{i=0}^{3}\ket i\otimes\ket i
\end{equation*}
is the maximally entangled state of the two factors (\sref{sec:rules}), the product of the Bell states \(\ket{\Omega_2}\) of the pairs \((\bar\rw_4,\rw_1)\) and \((\bar\rw_4',\rw_1')\).

\begin{figure}[t]
\centering
\begin{tikzpicture}[figpic,
  wl/.style={figmath,inner sep=2pt},
  setlbl/.style={above,text depth=2.25pt},
  outlbl/.style={figmath,below,text height=7.2pt},
  stub/.style={figwire,dash pattern=on 1.1pt off 1.5pt}]
\begin{scope}[shift={(0,0)}]
  \node[figpan] at (-2.3,1.4) {a};
  \node[figlab] (L) at (0,0) {\(\lab X_i\)};
  \node[figsrc] (S1) at (-1.7,0) {}; \node[figsrc] (S2) at (1.7,0) {};
  \draw[figwire] (S1) -- node[wl,above,pos=.45] {\(\bar\rw_i\)} (L);
  \draw[figwire] (L) -- node[wl,above,pos=.55] {\(\rw_{i+1}\)} (S2);
  \draw[stub] (S1) -- ++(-.45,0); \draw[stub] (S2) -- ++(.45,0);
  \node[wl,below] at (-1.05,0) {\(\sigma_c\)};
  \node[wl,below] at (1.05,0) {\(\sigma_3\)};
  \draw[figdata,->] (0,.95) node[figmath,setlbl] {\((\bar\rw_i,c)\)} -- (L);
  \draw[figdata,->] (-.22,-.31) -- (-.22,-.95) node[outlbl] {\(s\)};
  \draw[figdata,->] (.22,-.31) -- (.22,-.95) node[outlbl] {\(s'\)};
  \node[fignote,anchor=north] at (0,-1.52) {a test setting:\\one sign per wire};
\end{scope}
\begin{scope}[shift={(5.25,0)}]
  \node[figpan] at (-2.3,1.4) {b};
  \node[figlab] (L) at (0,0) {\(\lab X_i\)};
  \node[figsrc] (S1) at (-1.7,0) {}; \node[figsrc] (S2) at (1.7,0) {};
  \draw[figwire] (S1) -- node[wl,above,pos=.45] {\(\bar\rw_i\)} (L);
  \draw[figwire] (L) -- node[wl,above,pos=.55] {\(\rw_{i+1}\)} (S2);
  \draw[stub] (S1) -- ++(-.45,0); \draw[stub] (S2) -- ++(.45,0);
  \draw[figdata,->] (0,.95) node[figtext,setlbl] {Bell} -- (L);
  \draw[figdata,->] (L) -- (0,-.95) node[outlbl] {\(j\)};
  \node[fignote,anchor=north] at (0,-1.52) {the Bell setting:\\projectors \(\bellp_j\), \(0\le j\le3\)};
\end{scope}
\begin{scope}[shift={(10.5,0)}]
  \node[figpan] at (-2.3,1.4) {c};
  \node[fighub,minimum width=11mm,minimum height=9.6mm] (H) at (0,0) {\(\lab C\)};
  \foreach \y in {.24,-.24}{
    \draw[figwire] (-1.7,\y) -- (-.55,\y); \draw[figwire] (.55,\y) -- (1.7,\y);
    \draw[stub] (-1.7,\y) -- ++(-.45,0); \draw[stub] (1.7,\y) -- ++(.45,0);
    \node[figsrc] at (-1.7,\y) {}; \node[figsrc] at (1.7,\y) {};
  }
  \node[wl,above] at (-1.15,.24) {\(\bar\rw_4\)};
  \node[wl,below] at (-1.15,-.24) {\(\bar\rw_4'\)};
  \node[wl,above] at (1.15,.24) {\(\rw_1\)};
  \node[wl,below] at (1.15,-.24) {\(\rw_1'\)};
  \draw[figdata,->] (0,.95) node[figmath,setlbl] {\(U\)} -- (H);
  \draw[figdata,->] (H) -- (0,-.95) node[outlbl] {\(j\)};
  \node[fignote,anchor=north] at (0,-1.52) {a hub setting: the basis\\\(\ket{B^U_j}\), sixteen outcomes \(j\)};
\end{scope}
\end{tikzpicture}
\figcap{fig:settings}{The settings of the laboratories.}{%
\textbf{a}, A ring laboratory records one sign per wire in a Pauli test.
\textbf{b}, Its Bell measurement gives one of four labels \(j\).
\textbf{c}, Each hub setting \(U\) gives one of sixteen ordered pairs
\(j=(j_1,j_2)\). Settings and outcomes are drawn in orange.}
\end{figure}

The table \(P^\star\) lists the joint outcome probabilities for all joint
settings. A two-qubit input \(\ket\psi\) and a
further copy of \(\ket{\Omega_4}\) satisfy
\begin{equation}
 (\bra{B^U_j}\otimes\one)(\ket\psi\otimes\ket{\Omega_4})
       =\tfrac14\,\tau_jU\ket\psi . \label{eq:hub}
\end{equation}
Indeed \(\bra{B^U_j}=\bra{\Omega_4}(\tau_jU\otimes\one)\), and
\begin{equation*}
  (\bra{\Omega_4}\otimes\one)(\ket\phi\otimes\ket{\Omega_4})
  =\frac14\ket\phi
\end{equation*}
for every two-qubit vector \(\ket\phi\), which is the identity behind
teleportation.
Each hub setting is thus a teleportation measurement that applies
\(U\) and a recorded Pauli matrix.
\newsection{The proof in brief}{sec:brief}
The proof starts from one table of probabilities and ends with the
quantum formalism of density matrices, POVMs, CPTP maps
and tensor products. The premises supply one table, for systems that are not identified. The proof first has to find a qubit inside the wires of the network, and it builds the states, measurements and transformations of this code from the devices of the network. The proof combines three ingredients.

\emph{Coordinates from correlations (Supplementary Sections~\ref{sec:tests}--\ref{sec:transfer}).} To test a wire \(\gw\), we prepare the other wires of its laboratory independently in their marginal states.
We choose the setting \((\gw,c)\) with \(c\in\{1,2,3\}\) and keep only the sign \(a=\pm1\) recorded for \(\gw\).
On each wire the six states prepared by the three Pauli tests on its partner span a four-dimensional space.
We define the encoder of the wire as the linear map from \(2\times2\) Hermitian matrices onto this space that
sends \(\pi_{a|c}^{\mathsf T}\) to the state prepared by outcome \(a\) of test \(c\).
When each input wire is independently prepared in one of these six states, every network device gives the outcome probabilities predicted by the quantum strategy.
By linearity this agreement extends to all encoded vectors.
Information causality (IC) then shows that the Bell measurements of the network
steer distant wires exactly as in quantum theory.

\emph{Transformations from teleportation (Supplementary Sections~\ref{sec:transfer}--\ref{sec:selector}).} The premises contain no transformation, so the transformations of the code have to be built from states and measurements. The construction is motivated by gate teleportation in quantum theory.
A joint measurement of an input and one half of a maximally entangled pair moves the input to the other half. With the maximally entangled basis chosen for gate \(U\), the input arrives there with \(U\) applied, up to a Pauli operator that depends on the recorded outcome~\eqref{eq:hub}. In the network the entangled pairs are encoded Bell pairs: when the three laboratories of a ring all record the outcome \(0\) of their Bell measurements, entanglement swapping leaves the two hub wires of the ring in an encoded Bell pair, a link (Fig.~\ref{fig:proof}c). The gates are applied by the five hub settings: each of them measures a two-qubit input together with one end of each of two fresh links, one from each ring, and the input reappears at the other ends, with the gate \(U\) of the setting applied, up to a Pauli operator (Fig.~\ref{fig:proof}d). In standard quantum teleportation the receiver undoes the Pauli operator.
No device of the network can do so directly. Instead the output is teleported again, without a gate, until the recorded Pauli operators cancel. In each repetition only one of the \(16\) equally likely outcomes cancels the accumulated Pauli operator.
Each repetition therefore multiplies the failure probability by \(15/16\).
After \(t\) rounds it is at most \((15/16)^{t-1}\), which tends to zero.
Thus the success probability tends to one, and closure (F7) makes the limit an exact transformation of the theory.

\emph{Positivity from the devices obtained (Supplementary \sref{sec:inside}).} Once all pure states
and all projective measurements of the code are available, every state of the code has a
positive matrix and every effect acts on the code as a POVM element. A maximally
entangled state turns a transformation into its Choi matrix, which is
then positive, so every transformation, followed by the selector, acts on the code as a completely positive map.
Conversely an isometric dilation builds every quantum instrument from a
unitary, auxiliary systems and a measurement.

\bigskip
\noindent This work was supported by the National Science Centre, Poland, under Grant number 2022/46/E/ST2/00115.

\pdfbookmark[0]{Use of artificial intelligence}{aiuse}
\prheading{Use of artificial intelligence}
The author used the large language models GPT-6~Astra, GPT-6.2~Astra,
GPT-6.3~Astra, Claude~Opus~5.5, Claude~Opus~5.6 and Claude~Fable~5.2
to assist in developing and checking the mathematical proofs, identifying
relevant literature, and preparing and revising the text and figures.
The author has carefully reviewed and verified all AI-assisted content,
including the mathematical arguments, factual statements and references,
and has made corrections where necessary. The author takes full responsibility
for the accuracy, integrity and scientific content of the manuscript.

\renewcommand{\partlabel}{}\markboth{References}{}
\begingroup\small
\pdfbookmark[0]{References}{references}
\makeatletter\let\@mkboth\@gobbletwo\makeatother
\hypersetup{urlcolor=blue}

\endgroup
\clearpage\startsupp
\thispagestyle{fancy}\markboth{Contents}{}
\pdfbookmark[0]{Supplementary Information}{supp}
\begin{center}
{\large\bfseries Supplementary Information\par}
\vspace{.6ex}
{Quantum theory from correlations\par}
\end{center}

\begingroup\small
\sref{out:proof} presents the proof of Theorem~\ref{thm:code} in five steps.
\sref{out:notation} lists the notation.
Sections~\ref{sec:tests}--\ref{sec:inside} prove the results stated at the end of each step. All parts
use the framework, the formal statement of the theorem and the
definition of the network in Sections~\ref{sec:rules}--\ref{sec:rings} of
the Methods, and the reference list of the main text.

\medskip
{\renewcommand{\arraystretch}{.97}\noindent
\begin{tabular*}{\linewidth}{@{}l@{\hspace{1.5em}}l@{\extracolsep{\fill}}r@{}}
\emph{Section} & \emph{Title} & \emph{Page}\\
\ref{out:proof} & Proof of Theorem~\ref{thm:code} & \pageref{out:proof}\\
\ref{out:notation} & Notation & \pageref{out:notation}\\
\ref{sec:tests} & Tests on a single wire & \pageref{sec:tests}\\
\ref{sec:encoders} & Qubit coordinates from Pauli tests & \pageref{sec:encoders}\\
\ref{sec:rigidity} & A Bell measurement expressed through the tests & \pageref{sec:rigidity}\\
\ref{sec:transfer} & From Bell tables to steered states & \pageref{sec:transfer}\\
\ref{sec:hub} & Teleportation through a clean link & \pageref{sec:hub}\\
\ref{sec:selector} & The selector and its powers & \pageref{sec:selector}\\
\ref{sec:inside} & Quantum theory inside the code & \pageref{sec:inside}\\
\end{tabular*}}\par
\endgroup
\begingroup
\linespread{1.17}\selectfont
\setlength{\parskip}{6pt plus .5pt}
\setlength{\textfloatsep}{32pt plus 2pt minus 2pt}
\newsection{Proof of Theorem 1}{out:proof}

This section proves Theorem~\ref{thm:code} in five steps. A useful guide is the
special case in which \(\T\) is quantum theory. A realization of
\(P^\star\) then consists of unknown Hilbert spaces, an unknown state
for each source and an unknown POVM for each setting, as in a self-test.
The general framework assumes no Hilbert space structure.
States are represented by vectors, effects act as linear functionals on them, and \(\opt\) takes
the place of the tensor product. The proof uses only the rules
(F1)--(F7) of \sref{sec:rules}, the table \(P^\star\) and, in one
place, principle (IC). Each step is motivated by a familiar protocol or construction from quantum
information theory. These are
steering, entanglement swapping, gate teleportation repeated until
success, a universal set of gates, and the dilations of Naimark and
Stinespring.
Sections~\ref{sec:tests}--\ref{sec:inside} give more technical details.

In the network of \sref{sec:rings} (Fig.~\ref{fig:experiments}), eight sources and seven
laboratories form two rings that share one laboratory, the hub. Each
source sends one system, called a wire, to each of two laboratories,
and the two wires of a source are partners. In the quantum strategy
that defines \(P^\star\), every source emits a Bell pair, every
laboratory can make Pauli measurements, each ring laboratory can also
make a Bell measurement of its two qubits, and the hub has five settings
that teleport two qubits while applying one of the gates \(\one\),
\(\gH\otimes\one\), \(\gT\otimes\one\), \(\CZ\) and \(\SWAP\). A
realization replaces all of this by unknown devices of the theory.

\suppressfloats[t]
\begin{figure}[t]
\centering
\begin{tikzpicture}[figpic,
  party/.style={figlab,minimum width=14mm,minimum height=13.5mm,font=\sffamily\footnotesize,align=center},
  wl/.style={figmath,inner sep=2pt},
  wlb/.style={wl,below,text height=5.8pt}]
\begin{scope}[shift={(0,0)}]
  \node[figpan] at (-1.80,.94) {a};
  \node[party] (X) at (0,0) {Bell\\or tests};
  \node[party] (Y) at (3.9,0) {tests\\or \(M\)};
  \foreach \y/\i in {.42/1,-.42/2}{
    \node[figsrc] (s\i) at (1.95,\y) {};
    \draw[figwire] (.7,\y) -- (s\i) -- (3.2,\y);
  }
  \node[wl,above] at (1.3,.42) {\(\gw_1\)};
  \node[wl,above] at (2.6,.42) {\(\bar\gw_1\)};
  \node[wlb] at (1.3,-.42) {\(\gw_2\)};
  \node[wlb] at (2.6,-.42) {\(\bar\gw_2\)};
  \draw[figdata,->] (X.south) -- ++(0,-.40) node[figmath,below] {\(j\)};
  \draw[figdata,->] (Y.south) -- ++(0,-.40) node[figmath,below] {\(h\)};
  \node[figtext] at (0,1.05) {ring laboratory \(\lab X\)};
  \node[figtext] at (3.9,1.05) {second party};
\end{scope}
\begin{scope}[shift={(7.7,0)}]
  \node[figpan] at (-1.80,.94) {b};
  \node[party] (B) at (0,0) {Bell};
  \foreach \y/\i in {.42/1,-.42/2}{
    \draw[figwire] (.7,\y) -- (1.95,\y);
    \draw[figenc] (1.95,\y) -- (3.2,\y);
    \node[figsrc] at (1.95,\y) {};
  }
  \node[wl,above] at (1.3,.42) {\(\gw_1\)};
  \node[wl,above] at (2.6,.42) {\(\bar\gw_1\)};
  \node[wlb] at (1.3,-.42) {\(\gw_2\)};
  \node[wlb] at (2.6,-.42) {\(\bar\gw_2\)};
  \draw[figlink] (3.2,.42) to[out=0,in=0,looseness=2.1] (3.2,-.42);
  \node[figmath,anchor=west] at (3.78,0) {\((\enc\otimes\enc)(\bellp_j)\)};
  \draw[figdata,->] (B.south) -- ++(0,-.40) node[figmath,below] {\(j\)};
  \node[figtext] at (0,1.05) {ring laboratory \(\lab X\)};
\end{scope}
\end{tikzpicture}
\figcap{fig:bellexp}{\textbf{a}, The dots denote the two sources.}{By (IC) the Pauli tests determine the joint probability of Bell outcome \(j\) and outcome \(h\) of any measurement \(M\) on the partner wires (Lemma~\ref{lem:rigid} in \sref{sec:rigidity}). \textbf{b},~Given \(j\), the partner wires carry the encoded Bell state (Lemma~\ref{lem:steer} in \sref{sec:transfer}). Encoded states are drawn in blue and outcomes in orange.}
\end{figure}

All systems of the proof are powers of the carrier \(A\) (F1). A realization assigns to every wire \(\gw\) a power of \(A\), the system that this wire carries, with the state span \(V_\gw\) (\sref{sec:tests}). The number of carriers on a wire is not known, and it may differ from wire to wire. The block is the system \(A_k\) on the hub wire \(\bar\rw_4\), and the ancilla of Step~4 is the system \(A_{k'}\) on the hub wire \(\bar\rw_4'\). Systems side by side form a larger power: \(n\) blocks form \(A_{kn}\), a block and the ancilla form \(A_{k+k'}\), and a reference \(A_s\) adds \(s\) further carriers (F6). The encoder of a wire maps the Hermitian \(2\times2\) matrices to vectors in the state span of the system on that wire.

\topic{Step 1: coordinates from steering (Sections~\ref{sec:tests} and~\ref{sec:encoders})}
For the Bell pair \(\ket{\Omega_2}\), a measurement outcome with POVM element
\(X^{\mathsf T}\) on one qubit leaves the other in the unnormalized state \(X/2\). In quantum theory this rule is derived from the formalism. The proof has no formalism for the wires, so it reverses the logic and uses the rule to build one: whatever state the outcome of a test leaves on the partner wire is, by definition, the encoded version of the qubit state that the rule predicts.

From the marginals of \(P^\star\) in which
a laboratory and its neighbours test, the proof extracts three binary tests for
every wire. On the two wires of a source they have the statistics of the
Pauli measurements on \(\ket{\Omega_2}\) (Lemma~\ref{lem:tests}). An outcome on one wire thus leaves its partner
in one of six states, which play the role of the Pauli eigenstates.
We define the encoder \(\enc_\gw\) as the linear map that sends each Pauli
eigenprojector to the steered state that plays its role. These six
projectors span the Hermitian \(2\times2\) matrices, so \(\enc_\gw(X)\)
is defined for every Hermitian matrix \(X\), as the corresponding
combination of steered states. The encoder is injective, because the Pauli measurements are tomographically complete.

We now show how to represent measurement effects on encoded vectors by Hermitian matrices.
Consider a measurement outcome with effect \(e\) on wire \(\gw\).
Since \(e(\enc_\gw(X))\) is linear in \(X\), there is a unique Hermitian
matrix \(E\) such that \(e(\enc_\gw(X))=\Tr(EX)\) for every Hermitian \(X\).
We call \(E\) the effective operator of \(e\). Whenever \(\enc_\gw(\rho)\) is
a state, the probability of this outcome is \(\Tr(E\rho)\). The same holds
on several wires, where the encoded vector of
\(X_1\otimes\cdots\otimes X_r\) is
\(\enc_{\gw_1}(X_1)\opt\cdots\opt\enc_{\gw_r}(X_r)\), extended linearly. We denote this map by \(\enc_{\gw_1}\otimes\cdots\otimes\enc_{\gw_r}\). Its values lie in the span of physical products. The wire labels on the encoders are implicit in the figures.
For a general effect, \(E\) is not yet known to be a POVM element. It is Hermitian, as every effective operator is, because \(e(\enc_\gw(X))\) is real and every real linear functional on the Hermitian matrices has the form \(X\mapsto\Tr(EX)\) with a Hermitian \(E\). What is not yet known is that \(0\le E\le\one\). The values \(\Tr(E\rho)\) are known to be probabilities only for the density matrices \(\rho\) whose encoded vectors are known to be states, so far for the six Pauli eigenprojectors and their convex combinations. These bounds do not imply \(0\le E\le\one\). Step~5 shows that every effect of the block acts on the code as a POVM element.

\begin{figure}[t]
\centering
\definecolor{figclassical}{HTML}{00766E}
\begin{tikzpicture}[figpic,
  classical/.style={figdata,draw=figclassical,->},
  region/.style={draw=black!38,line width=.5pt,rounded corners=4pt,fill=black!3},
  dnode/.style={draw=figclassical,line width=.6pt,rounded corners=1.6pt,fill=figclassical!12,
                inner sep=2pt,minimum width=14.5mm,minimum height=5.2mm,font=\sffamily\footnotesize,text=black}]
\draw[region] (-6.15,-1.44) rectangle (-3.4,1.10);
\draw[region] (-1.2,-1.44) rectangle (1.55,1.10);
\node[figtext,anchor=base] at (-4.775,-1.70) {Alice};
\node[figtext,anchor=base] at (.175,-1.70) {Bob};
\node[figdev,minimum width=12mm,minimum height=7mm,font=\sffamily\scriptsize] (A) at (-4.35,0) {device};
\node[figdev,minimum width=12mm,minimum height=7mm,font=\sffamily\scriptsize] (B) at (-.25,0) {device};
\foreach \d in {-.1,0,.1}{
  \draw[figwire,line width=.55pt] ([yshift=\d cm]A.east) -- ([yshift=\d cm]B.west);}
\node[figsrc,inner sep=2.1pt] at (-2.3,0) {};
\node[fignote,font=\sffamily\scriptsize] at (-2.3,.52) {shared\\[-1pt]preparation};
\node[dnode] (msg) at (-4.35,-1) {message};
\node[dnode] (gs) at (-.25,-1) {guess};
\node[figtext,anchor=base] at (-4.35,1.35) {random bits};
\node[figtext,anchor=base] at (-.25,1.35) {which bit to guess};
\draw[classical] (-4.35,1.25) -- node[figmath,xshift=1.6pt,right,pos=.8] {\(x\)} (A.north);
\draw[classical] (-.25,1.25) -- node[figmath,xshift=-1.6pt,left,pos=.8] {\(y\)} (B.north);
\draw[classical] (A.south) -- node[figmath,xshift=1.6pt,right] {\(a\)} (msg.north);
\draw[classical] (B.south) -- node[figmath,xshift=-1.6pt,left] {\(b\)} (gs.north);
\draw[classical,rounded corners=3pt] (-4.35,.88) -- (-5.75,.88) -- (-5.75,-1) -- (msg.west);
\draw[classical,rounded corners=3pt] (-.25,.88) -- (1.15,.88) -- (1.15,-1) -- (gs.east);
\fill[figclassical] (-4.35,.88) circle (1.3pt);
\fill[figclassical] (-.25,.88) circle (1.3pt);
\draw[classical] (msg.east) -- (gs.west);
\end{tikzpicture}
\figcap{fig:ic}{Information causality (IC).}{Alice and Bob measure a shared preparation. Here Alice chooses her measurement setting \(x\) based on her bits and Bob chooses \(y\) based on which bit he must guess. Alice forms a message from her random bits and outcome \(a\). Bob uses it and his outcome \(b\) to guess the requested bit. By information causality, Bob's guesses across all requests can reveal no more bits of Alice's data than her message contains. In Step~2, Alice has two random bits and sends a one-bit message. Teal arrows carry classical data.}
\end{figure}

Once the encoders are fixed, we can identify the effective operators of the
network devices from the table \(P^\star\). In every realization, the effective
operator for each outcome \(j\) is the corresponding projector \(\Pi_j\) of the
quantum strategy [see Eqs.~\eqref{eq:E1} and~\eqref{eq:E2} in \sref{sec:encoders}].
On encoded vectors, all devices then act as the corresponding
measurements of the quantum strategy: the tests as Pauli measurements,
the Bell devices of the ring laboratories as Bell measurements, and the
five further hub settings as rotated Bell measurements. 

\newpage
\emph{Result of Step~1 (Sections~\ref{sec:tests} and~\ref{sec:encoders}).} By Lemma~\ref{lem:tests}, the tests on the two wires of every source have the statistics of the Pauli measurements on \(\ket{\Omega_2}\), and every device of the network, together with the tests of the partner wires, has the statistics of the quantum strategy. The encoder \(\enc_\gw\) of every wire \(\gw\) is an injective linear map, and on encoded vectors the tests and the devices of the network have the effective operators of the quantum strategy.
We know that the six encoded Pauli eigenprojectors are states of the theory, but it remains to show that the block encoder maps every qubit density matrix to a state.
We must also determine from the probabilities in \(P^\star\) which state each Bell measurement outcome prepares on the two partner wires.

\topic{Step 2: from probabilities to states (Sections~\ref{sec:rigidity} and~\ref{sec:transfer})}
Let a ring laboratory apply its Bell device
\((g_j)_j\) to its wires \(\gw_1,\gw_2\), and consider the Bell
experiment between this laboratory and the partner wires
\(\bar\gw_1,\bar\gw_2\) (Fig.~\ref{fig:bellexp}a). Give the second party, besides its Pauli tests,
one arbitrary measurement \(M\) of the theory.

\begin{figure}[t]
\centering
\begin{tikzpicture}[figpic,
  slab/.style={figlab,minimum width=11mm,minimum height=6.4mm,font=\sffamily\footnotesize},
  wl/.style={figmath,inner sep=2pt},
  wlb/.style={wl,below,text height=5.8pt}]
\begin{scope}[shift={(0,0)}]
  \node[figpan] at (-2.6,1.4) {a};
  \node[slab] (B) at (0,0) {Bell};
  \node[figtext] at (0,.68) {ring laboratory \(\lab X\)};
  \draw[figenc,->] (-1.5,0) -- (B.west);
  \node[figmath,anchor=east] at (-1.52,0) {\(\enc(X)\)};
  \node[wlb] at (-1.05,0) {\(\gw_1\)};
  \draw[figwire] (B.east) -- (1.4,0);
  \node[wlb] at (.975,0) {\(\gw_2\)};
  \draw[figenc,->] (1.4,0) -- (2.75,0);
  \node[figsrc] at (1.4,0) {};
  \node[wlb] at (2.05,0) {\(\bar\gw_2\)};
  \node[figmath,anchor=west] at (2.77,0) {\(\enc(\sigma_jX\sigma_j)\)};
  \draw[figdata,->] (B.south) -- ++(0,-.62) node[figmath,below] {\(j\)};
\end{scope}
\begin{scope}[shift={(9.0,0)}]
  \node[figpan] at (-3.75,1.4) {b};
  \node[slab,font=\footnotesize] (T) at (-3.0,0) {\(X^{\mathsf T}\)};
  \node[figtext] at (-3.0,.6) {tests};
  \node[slab] (B) at (0,0) {Bell};
  \draw[figwire] (T.east) -- (-1.5,0);
  \draw[figenc,->] (-1.5,0) -- (B.west);
  \node[figsrc] at (-1.5,0) {};
  \draw[figwire] (B.east) -- (1.4,0);
  \draw[figenc,->] (1.4,0) -- (2.75,0);
  \node[figsrc] at (1.4,0) {};
  \node[wlb] at (-2.0,0) {\(\bar\gw_1\)};
  \node[wlb] at (-1.05,0) {\(\gw_1\)};
  \node[wlb] at (.975,0) {\(\gw_2\)};
  \node[wlb] at (2.05,0) {\(\bar\gw_2\)};
  \node[figmath,above] at (-1.05,.02) {\(\enc(X)\)};
  \draw[figlink] (-2.0,.1) to[out=68,in=112,looseness=.85] (2.05,.1);
  \node[figmath] at (.03,1.42) {\((\enc\otimes\enc)(\bellp_j)\)};
  \node[figmath,anchor=west] at (2.77,0) {\(\enc(\sigma_jX\sigma_j)\)};
  \draw[figdata,->] (B.south) -- ++(0,-.62) node[figmath,below] {\(j\)};
\end{scope}
\end{tikzpicture}
\figcap{fig:ringtel}{\textbf{a}, For Bell outcome \(j\), the ring laboratory \(\lab X\) teleports the encoded input from \(\gw_1\) to \(\bar\gw_2\) up to the Pauli operator \(\sigma_j\).}{\textbf{b},~The Bell device first prepares an encoded Bell state on the partner wires by entanglement swapping (dashed line, Lemma~\ref{lem:steer}). The same linear combination of test effects on \(\bar\gw_1\) that steers the input then steers the output on \(\bar\gw_2\).}
\end{figure}

Fix a \(c\in\{1,2,3\}\). The first party can obtain a sign in two ways. It can test \(\sigma_c\) on both of its wires and multiply the two recorded signs \(s,s'\), which gives the sign \(ss'\), or it can apply its Bell device and assign to the recorded outcome \(j\) the sign \(b_{j,c}\). In quantum theory both are measurements of the observable \(\sigma_c\otimes\sigma_c\), since
\[
 \sigma_c\otimes\sigma_c=\sum_{s,s'}ss'\,\pi_{s|c}\otimes\pi_{s'|c}=\sum_jb_{j,c}\,\bellp_j .
\]
In the two-party table of the Bell experiment in Fig.~\ref{fig:bellexp}a, each of the two signs, \(ss'\) and \(b_{j,c}\), agrees with certainty with the product \(tt'\) of the two signs \(t,t'\) that the second party records in its tests of \(\sigma_c\). These perfect correlations hold in every realization of the network table \(P^\star\) because they hold in the quantum strategy. There each wire of the first party carries one qubit of a Bell pair \(\ket{\Omega_2}\), whose other qubit is on the partner wire, held by the second party. In \(\ket{\Omega_2}\) the tests of \(\sigma_c\) on the two qubits of a pair give equal signs for \(c=1,3\) and opposite signs for \(c=2\), so that \(ss'=tt'\). A Bell measurement with the outcome \(j\) leaves the two qubits of the second party in the Bell state \(\bellp_j\), as in entanglement swapping, and in this state \(tt'=b_{j,c}\) with certainty. The proof of Lemma~\ref{lem:rigid} in \sref{sec:rigidity} derives both perfect correlations from the two-party table.

We now apply information causality (IC) to this table (Fig.~\ref{fig:ic}). Consider any outcome \(h\) of the arbitrary measurement \(M\) on the second party's two wires. Let the first party hold two bits. If they are equal, it obtains the sign \(ss'\) from its tests, and if they differ, the sign \(b_{j,c}\) from its Bell device. It sends the first bit, flipped if the sign is \(-1\). If the second party tests \(\sigma_c\) and flips the received bit when \(tt'=-1\), it recovers the first bit with certainty. By (IC), the message and the outcome of \(M\) together can therefore tell it nothing about the second bit, and this holds only if the two signs \(ss'\) and \(b_{j,c}\) of the first party have the same correlations with \(h\) (Lemma~\ref{lem:signs} in \sref{sec:rigidity}). This determines the probability \(p(j,h)\) that the Bell device records \(j\) and the second party obtains \(h\),
\[
 p(j,h)=\tfrac14\Bigl[p(h)+\sum_cb_{j,c}\sum_{s,s'}ss'\,p(s,s',h|c)\Bigr],
\]
where \(p(s,s',h|c)\) is the probability that the tests of \(\sigma_c\) of the first party record \(s,s'\) and the second party obtains \(h\) [see Eq.~\eqref{eq:further} in \sref{sec:rigidity}].
Given the outcome \(j\), every
measurement of the theory on the partner wires, even one that occurs in
no experiment of the network, has the same outcome probabilities as on
the encoded Bell state (see the proof of Lemma~\ref{lem:steer} in \sref{sec:transfer}).

\begin{figure}[t]
\centering
\begin{tikzpicture}[figpic,
  slab/.style={figlab,minimum width=8.5mm,minimum height=5.6mm,font=\footnotesize},
  meas/.style={slab,fill=figorange!22},
  shub/.style={fighub,minimum width=8.5mm,minimum height=5.6mm,font=\footnotesize},
  wl/.style={figmath,inner sep=1.5pt}]
\foreach \sx/\p/\sa/\sb/\sc in {0/a/meas/slab/slab,5.45/b/meas/meas/slab,10.9/c/meas/meas/meas}{
\begin{scope}[shift={(\sx,0)}]
  \node[figpan] at (-2.45,1.6) {\p};
  \node[shub] (H\p) at (0,-1.25) {\(\lab C\)};
  \node[\sa] (X1\p) at (-1.85,.12) {\(\lab X_1\)};
  \node[\sb] (X2\p) at (0,1.5) {\(\lab X_2\)};
  \node[\sc] (X3\p) at (1.85,.12) {\(\lab X_3\)};
  \draw[figwire] (H\p) -- node[wl,pos=.27,below left] {\(\rw_1\)} coordinate[pos=.5] (s1\p) node[wl,pos=.73,below left] {\(\bar\rw_1\)} (X1\p);
  \draw[figwire] (X1\p) -- node[wl,pos=.27,above left] {\(\rw_2\)} coordinate[pos=.5] (s2\p) node[wl,pos=.73,above left] {\(\bar\rw_2\)} (X2\p);
  \draw[figwire] (X2\p) -- node[wl,pos=.27,above right] {\(\rw_3\)} coordinate[pos=.5] (s3\p) node[wl,pos=.73,above right] {\(\bar\rw_3\)} (X3\p);
  \draw[figwire] (X3\p) -- node[wl,pos=.27,below right] {\(\rw_4\)} coordinate[pos=.5] (s4\p) node[wl,pos=.73,below right] {\(\bar\rw_4\)} (H\p);
\end{scope}}
\draw[figenc] (s1a) -- (Ha); \draw[figenc] (s2a) -- (X2a);
\draw[figlink] ($(s1a)!.33!(Ha)$) to[out=25,in=-25,looseness=1.15] ($(s2a)!.33!(X2a)$);
\draw[figenc] (s1b) -- (Hb); \draw[figenc] (s3b) -- (X3b);
\draw[figlink] ($(s1b)!.33!(Hb)$) to[out=60,in=195] ($(s3b)!.33!(X3b)$);
\draw[figenc] (s1c) -- (Hc); \draw[figenc] (s4c) -- (Hc);
\draw[figlink] ($(s1c)!.33!(Hc)$) to[out=62,in=118,looseness=1.5] ($(s4c)!.33!(Hc)$);
\foreach \p in {a,b,c}{\foreach \i in {1,2,3,4}{\node[figsrc] at (s\i\p) {};}}
\node[figmath] at (10.9,.02) {\(\lambda\)};
\end{tikzpicture}
\figcap{fig:ringswap}{Swapping around a ring.}{The three Bell measurements all give outcome \(0\) with joint probability \(1/64\). Dots mark sources and orange shading marks completed measurements. \textbf{a}, \(\lab X_1\) prepares an encoded Bell state (dashed line) on \(\rw_1\) and \(\bar\rw_2\). \textbf{b}, \(\lab X_2\) teleports the half on \(\bar\rw_2\) to \(\bar\rw_3\). \textbf{c}, \(\lab X_3\) teleports it to \(\bar\rw_4\), completing the link \(\lambda\) at the hub.}
\end{figure}

Since \(h\) is arbitrary and effects separate
states, these results fix the state that the Bell device leaves on the partner
wires (Fig.~\ref{fig:bellexp}b):
\[
 g_j\cdot\bigl(\omega_{\gw_1\bar\gw_1}\opt\omega_{\gw_2\bar\gw_2}\bigr)
 =\tfrac14\,(\enc_{\bar\gw_1}\otimes\enc_{\bar\gw_2})(\bellp_j),
\]
an encoded Bell state, as in entanglement swapping.
The identity concerns the state itself, and not only
probabilities that appear in the table. In quantum terms, the conditional state of the
partner wires is the encoded Bell state as a density operator, and not
merely a state with the same statistics under the Pauli tests. The
table alone cannot show this, because it lists probabilities only for
the measurements of the network. The arbitrary measurement \(M\),
together with (IC), covers all the others.
This is the only use of (IC) in our proof.

From here on the proof computes with qubit matrices. As long as
all vectors are encoded, a test or a device may be replaced by its effective operator, which is its
operator in the quantum strategy, the projector \(\Pi_j\) of Step~1.
This holds also when the device acts on a part of a larger encoded
system: the vector that it leaves on the other wires is the encoded
version of the conditional state that \(\Pi_j\) leaves in quantum
theory [see Eq.~\eqref{eq:picture} in \sref{sec:transfer}]. And a ring laboratory teleports (Fig.~\ref{fig:ringtel}a). An encoded input
on one of its wires is steered from the partner of that wire, so a Bell
measurement of the input together with one half of a fresh source is
entanglement swapping followed by steering (Fig.~\ref{fig:ringtel}b). The input reappears,
encoded, on the far half of the source, up to a recorded Pauli operator
[see Eq.~\eqref{eq:teleport} in \sref{sec:transfer}].

\begin{figure}[t]
\centering
\begin{tikzpicture}[figpic,
  hubdev/.style={fighub,minimum width=31mm,minimum height=6.4mm,font=\sffamily\footnotesize},
  wl/.style={figmath,inner sep=1.8pt,text height=7.2pt,text depth=1.7pt}]
\begin{scope}[shift={(0,0)}]
  \node[figpan] at (-2.3,1.55) {a};
  \node[hubdev] at (0,0) {hub, setting \(U\)};
  \draw[figdata,->] (0,.33) -- (0,.9) node[figmath,above] {\(j\)};
  \draw[figlink] (-1.3,-.33) -- (-1.3,-.7) to[out=-90,in=-90,looseness=1.5] (-.5,-.7) -- (-.5,-.33);
  \draw[figlink] (.5,-.33) -- (.5,-.7) to[out=-90,in=-90,looseness=1.5] (1.3,-.7) -- (1.3,-.33);
  \node[wl,anchor=east] at (-1.3,-.6) {\(\rw_1\)};
  \node[wl,anchor=east] at (-.5,-.6) {\(\bar\rw_4\)};
  \node[wl,anchor=west] at (.5,-.6) {\(\bar\rw_4'\)};
  \node[wl,anchor=west] at (1.3,-.6) {\(\rw_1'\)};
  \node[figmath,text height=7.2pt] at (-.9,-1.5) {\(\lambda\)};
  \node[figmath,text height=7.2pt] at (.9,-1.5) {\(\lambda'\)};
\end{scope}
\begin{scope}[shift={(7.0,0)}]
  \node[figpan] at (-3.0,1.55) {b};
  \node[hubdev] at (0,0) {hub, setting \(U\)};
  \draw[figdata,->] (0,.33) -- (0,.9) node[figmath,above] {\(j\)};
  \draw[figenc,->] (-.5,-1.25) -- (-.5,-.33);
  \draw[figenc,->] (.5,-1.25) -- (.5,-.33);
  \node[figtext,text height=7.2pt] at (0,-1.5) {input \(\rho\)};
  \draw[figlink] (-1.3,-.33) -- (-1.3,-.7) to[out=-90,in=-90,looseness=1.5] (-2.1,-.7);
  \draw[figenc,->] (-2.1,-.7) -- (-2.1,1.1) to[out=90,in=180] (-1.55,1.68);
  \draw[figlink] (1.3,-.33) -- (1.3,-.7) to[out=-90,in=-90,looseness=1.5] (2.1,-.7);
  \draw[figenc,->] (2.1,-.7) -- (2.1,1.1) to[out=90,in=0] (1.55,1.68);
  \node[wl,anchor=west] at (-1.3,-.6) {\(\rw_1\)};
  \node[wl,anchor=east] at (1.3,-.6) {\(\rw_1'\)};
  \node[wl,anchor=east] at (-2.1,.45) {\(\bar\rw_4\)};
  \node[wl,anchor=west] at (2.1,.45) {\(\bar\rw_4'\)};
  \node[figmath,text height=7.2pt] at (-1.7,-1.5) {\(\lambda\)};
  \node[figmath,text height=7.2pt] at (1.7,-1.5) {\(\lambda'\)};
  \node[figtext] at (0,1.68) {output \(\tau_jU\rho\,U^\dagger\tau_j\)};
\end{scope}
\end{tikzpicture}
\figcap{fig:station}{A hub device in the network and in a teleportation.}{\textbf{a}, Each ring supplies a link (dashed), \(\lambda\) on the hub wires \(\rw_1,\bar\rw_4\) and \(\lambda'\) on \(\rw_1',\bar\rw_4'\). In the network, the hub device of a setting \(U\) measures all four wires and records an outcome \(j\). \textbf{b}, In a teleportation, the device measures the near ends \(\rw_1,\rw_1'\) of a fresh pair of links and, in place of the far ends \(\bar\rw_4,\bar\rw_4'\), an input \(\rho\) of the same type. The far ends are not measured, and they carry the output: an encoded input \(\rho\) comes out as \(\tau_jU\rho\,U^\dagger\tau_j\). The output lies on systems of the same type as the input, so it can be the input of the next teleportation.}
\end{figure}

Around a ring, each of the three laboratories makes a Bell
measurement on one wire of each of two sources. In quantum terms the
three do the same thing: entanglement swapping, which is the same as
teleporting one half of an entangled pair. The proof treats the first
laboratory differently only because its inputs are halves of the
sources, which are not known to be encoded. Lemma~\ref{lem:steer} in \sref{sec:transfer} shows that
\(\lab X_1\) leaves the outer wires \(\rw_1\), at the hub, and
\(\bar\rw_2\), at \(\lab X_2\), in an encoded Bell state (Fig.~\ref{fig:ringswap}a). Then
\(\lab X_2\) and \(\lab X_3\) each measure one half of this encoded pair
together with one half of a fresh source. They teleport the encoded half from \(\bar\rw_2\) to \(\bar\rw_3\) and on to
\(\bar\rw_4\), at the hub (Fig.~\ref{fig:ringswap}b,~c). If all three record
the outcome \(0\), which happens with probability \(1/64\), the wires
\(\rw_1\) and \(\bar\rw_4\) that the ring sends to the hub are left
exactly in the encoded Bell state
\(\lambda=(\enc_{\rw_1}\otimes\enc_{\bar\rw_4})(\bellp)\), the link
(Lemma~\ref{lem:link} in \sref{sec:transfer}). Every other triple of outcomes leaves another
encoded Bell state, with the same probability.
With the effective operators \(E\) and \(F\) of Step~1, effects
\(e\) of \(\rw_1\) and \(f\) of \(\bar\rw_4\) give
\((e\opt f)(\lambda)=\Tr[(E\otimes F)\bellp]\): every pair of local
measurements sees the link as a Bell state, through effective operators
that at this stage are not known to be POVM elements.
A ring is needed because both ends of the link
must be hub wires: the output of one teleportation must arrive on a
wire that the hub accepts as input for the next round of teleportation.

\emph{Result of Step~2 (Sections~\ref{sec:rigidity} and~\ref{sec:transfer}).} Information causality allows us to infer from the Pauli test results what state a Bell measurement leaves on the two partner wires (Lemmas~\ref{lem:signs}--\ref{lem:steer}). For each outcome, these wires carry an encoded Bell pair. We can now follow the evolution of this pair using the usual rules of quantum theory. After the first laboratory makes its Bell measurement, one half of the pair is already at the hub. The other two laboratories teleport the second half to the hub in two steps. When all three outcomes are zero, the hub holds the link \(\lambda\) needed in Step~3 (Lemma~\ref{lem:link}).

\begin{figure}[t]
\centering
\begin{tikzpicture}[figpic,
  dev/.style={fighub,minimum width=17mm,minimum height=6.4mm,font=\sffamily\footnotesize},
  st/.style={figmath,inner sep=2.4pt}]
  \node[figmath] (in) at (0,0) {\(\rho\)};
  \node[dev] (a) at (1.45,0) {setting \(U\)};
  \node[dev] (b) at (5.75,0) {setting \(\one\)};
  \node[figmath] (dots) at (9.6,0) {\(\cdots\)};
  \node[dev] (c) at (11.5,0) {setting \(\one\)};
  \draw[figenc,->] (in) -- (a);
  \draw[figenc,->] (a) -- node[st,above] {\(\tau_jU\rho\,U^\dagger\tau_j\)} (b);
  \draw[figenc,->] (b) -- node[st,above] {\(\tau_wU\rho\,U^\dagger\tau_w\)} (dots);
  \draw[figenc,->] (dots) -- (c);
  \draw[figenc,->] (c) -- (14.0,0) node[st,above,pos=.5] {\(U\rho\,U^\dagger\)};
  \draw[figdata,->] (a) -- (1.45,-.84) node[figmath,below] {\(j\)};
  \draw[figdata,->] (b) -- (5.75,-.84) node[figmath,below] {\(i\)};
  \draw[figdata,->] (c) -- (11.5,-.84) node[figmath,below] {\(i\)};
  \node[fignote,anchor=north] at (1.45,-1.36) {applies \(U\) and \(\tau_j\),\\record \(w=j\)};
  \node[fignote,anchor=north] at (5.75,-1.36) {no gate, a random \(\tau_i\),\\record \(w\mapsto w\oplus i\)};
  \node[fignote,anchor=north] at (11.5,-1.36) {stop as soon\\as \(w=0\)};
\end{tikzpicture}
\figcap{fig:repeat}{Repeat until success.}{Each box is a teleportation through a fresh pair of links (Fig.~\ref{fig:station}b), and the input \(\rho\) is encoded. The first round uses the setting \(U\). It applies the gate together with a Pauli operator \(\tau_j\), and its outcome is recorded as \(w=j\). Every later round teleports the output again with the identity setting, without a gate. It applies a further, uniformly random Pauli operator \(\tau_i\) and adds \(i\) to the record. Since \(\tau_i\tau_w\propto\tau_{w\oplus i}\), the output is always \(\tau_wU\rho\,U^\dagger\tau_w\), and the gate \(U\) acts only once. The protocol stops as soon as \(w=0\), with the output \(U\rho\,U^\dagger\). Each round ends it with probability \(1/16\).}
\end{figure}

\newpage
\topic{Step 3: gates by teleportation, repeated until success (\sref{sec:hub})}
Each ring supplies a link on two hub wires, \(\rw_1\) and
\(\bar\rw_4\) for the first ring and \(\rw_1'\) and \(\bar\rw_4'\) for
the second. In the network the hub device of a setting \(U\) measures all
four wires, and thus both ends of each link (Fig.~\ref{fig:station}a). A
teleportation uses the same device in another way
(Fig.~\ref{fig:station}b). The rings supply a fresh pair of links, and
the device measures their near ends \(\rw_1\) and \(\rw_1'\). In place of
their far ends \(\bar\rw_4\) and \(\bar\rw_4'\), it measures the input, a
system of the same type as these two wires, for example the output of an
earlier teleportation. In the quantum strategy the measured basis is a Bell basis of
the pairs \((\bar\rw_4,\rw_1)\) and \((\bar\rw_4',\rw_1')\), rotated by \(U\). This is gate teleportation, with the gate built into the measurement, and the
output appears on the far ends of the fresh links, which the device
does not touch. In the encoded picture the pair of links is the state
\(\ket{\Omega_4}\), and the computation is analogous to that for gate teleportation in quantum theory. An encoded
input \(\rho\) comes out as \(\tau_jU\rho\,U^\dagger\tau_j\), and
each outcome \(j\) has probability \(1/16\) (Lemma~\ref{lem:station} in \sref{sec:hub}).
An arbitrary input, even one outside every code or correlated with other
systems, also comes out encoded. Whatever the device does to the input
and to the near ends, it leaves the far ends in the code, because the
links carry only encoded vectors.

\begin{figure}[t]
\centering
\begin{tikzpicture}[figpic,
  gate/.style={fighub,font=\footnotesize},
  rowlbl/.style={text height=7.2pt,text depth=2.3pt}]
  \draw[figenc] (0,.5) -- (3.2,.5);
  \draw[figenc] (0,-.5) -- (2.85,-.5);
  \node[figmath,rowlbl,anchor=east] at (-.05,.5) {\(\enc(\rho)\)};
  \node[figmath,rowlbl,anchor=east] at (-.05,-.5) {\(\enc_{\bar\rw_4'}(\proj0)\)};
  \node[figtext,rowlbl,anchor=east] at (-1.85,.5) {block on \(\bar\rw_4\)};
  \node[figtext,rowlbl,anchor=east] at (-1.85,-.5) {ancilla on \(\bar\rw_4'\)};
  \node[gate,minimum width=14mm,minimum height=17mm] at (1.6,0) {\(\Lambda_{W\otimes\one}\)};
  \draw[figwire] (2.85,-.68) -- (2.85,-.32);
  \draw[figwire] (2.93,-.62) -- (2.93,-.38);
  \draw[figwire] (3.01,-.56) -- (3.01,-.44);
  \node[figmath,rowlbl,anchor=west] at (3.25,.5) {\(\enc(W\rho\,W^\dagger)\)};
\end{tikzpicture}
\figcap{fig:circuit}{One qubit.}{Lines are systems, and the box is the channel \(\Lambda_{W\otimes\one}\) of repeated teleportation through the hub (Fig.~\ref{fig:repeat}), which acts on the block and the ancilla together. The block is the system on the hub wire \(\bar\rw_4\) of the first ring, and its code, the encoded density matrices \(\enc(\rho)\), is the qubit. The ancilla is the system on the hub wire \(\bar\rw_4'\) of the second ring, prepared in the encoded state \(\ket0\). The channel applies \(W\) to the block and leaves the ancilla in \(\ket0\). With the ancilla discarded, \(W=\one\) gives the selector, and \(W=\gH,\gT\) give the Hadamard and \(\pi/8\) gates.}
\end{figure}

No device of the network undoes \(\tau_j\).
Instead the output is teleported again, with the identity setting
of the hub (Fig.~\ref{fig:repeat}). The later rounds must be
teleportations without a gate, because the gate \(U\) is to act only
once. Such a round applies only a uniformly random Pauli operator
\(\tau_i\), and it records \(i\). Since
\(\tau_i\tau_w\propto\tau_{w\oplus i}\), the output after every round is
\(\tau_wU\rho\,U^\dagger\tau_w\), where \(w\) is the sum of the
recorded labels, taken with \(\oplus\). The rounds are repeated until \(w=0\), and the output
is then \(U\rho\,U^\dagger\).
\newpage
\noindent For an encoded input each round succeeds with probability \(1/16\) conditional on reaching it, so the probability of failure after \(t\) rounds is \((15/16)^t\). For an arbitrary input the first outcome need not be uniform, but the first round always leaves an encoded output. The remaining \(t-1\) rounds thus give a failure probability of at most \((15/16)^{t-1}\). By closure the limit of these protocols is an exact channel \(\Lambda_U\). It maps
every input into the code and acts on encoded inputs as \(U\)
(Lemma~\ref{lem:logical} in \sref{sec:hub}). These statements hold beside an arbitrary
reference system, which may be correlated with the input.
The reference is needed because local tomography is not assumed: how a
channel acts on a part of a larger system does not follow from how it
acts on that part alone.

\emph{Result of Step~3 (\sref{sec:hub}).} By Lemma~\ref{lem:station}, every branch of a hub setting \(U\) maps every input to an encoded vector, also beside a reference, and on encoded inputs the branch of the outcome \(j\) applies \(\tau_jU\) with the weight \(1/16\). By Lemma~\ref{lem:logical}, repeating the teleportation until success gives, for each hub setting \(U\), a deterministic channel \(\Lambda_U\) on the systems of the hub wires \(\bar\rw_4,\bar\rw_4'\) that maps every vector to an encoded one and acts on encoded vectors as \(U\), beside every reference.

\begin{figure}[t]
\centering
\begin{tikzpicture}[figpic,
  slab/.style={figlab,minimum width=7.5mm,minimum height=5.2mm,font=\footnotesize},
  gate/.style={fighub,font=\footnotesize},
  tag/.style={font=\scriptsize,text=black,inner sep=1.2pt,anchor=south},
  rowlbl/.style={text height=6.95pt,text depth=2.25pt},
  wl/.style={figmath,inner sep=1.8pt}]
\begin{scope}[shift={(0,0)}]
  \node[figpan] at (-.9,1.42) {a};
  \foreach \y/\near/\far/\st/\role in {.9/{\rw_4}/{\bar\rw_4}/{\enc(\proj0)}/{block 1},
                                      0/{\rw_4}/{\bar\rw_4}/{\enc(\proj0)}/{block 2},
                                      -.9/{\rw_4'}/{\bar\rw_4'}/{\enc_{\bar\rw_4'}(\proj0)}/{ancilla}}{
    \node[slab] (t) at (.45,\y) {\(\sigma_3\)};
    \draw[figdata,->] (t.west) -- (-.32,\y) node[figmath,rowlbl,left] {\(+1\)};
    \draw[figwire] (t.east) -- node[wl,above] {\(\near\)} (1.6,\y);
    \draw[figenc,->] (1.6,\y) -- node[wl,above] {\(\far\)} (2.85,\y);
    \node[figsrc] at (1.6,\y) {};
    \node[figmath,rowlbl,anchor=west] at (2.9,\y) {\(\st\)};
    \node[figtext,rowlbl,anchor=west] at (4.65,\y) {\role};
  }
\end{scope}
\begin{scope}[shift={(7.95,0)}]
  \node[figpan] at (-1.45,1.42) {b};
  \draw[figenc] (0,.8) -- (5.35,.8);
  \draw[figenc] (0,0) -- (5.2,0);
  \draw[figenc] (0,-.8) -- (5.35,-.8);
  \node[figtext,anchor=east] at (-.05,.8) {block 1};
  \node[figtext,anchor=east] at (-.05,0) {ancilla};
  \node[figtext,anchor=east] at (-.05,-.8) {block 2};
  \node[gate,minimum width=10mm,minimum height=11mm] (g1) at (1.05,-.4) {\(\Lambda_{\SWAP}\)};
  \node[gate,minimum width=10mm,minimum height=11mm] (g2) at (2.6,.4) {\(\Lambda_{\CZ}\)};
  \node[gate,minimum width=10mm,minimum height=11mm] (g3) at (4.15,-.4) {\(\Lambda_{\SWAP}\)};
  \node[tag] at (.3,.8) {\(q_1\)}; \node[tag] at (5.05,.8) {\(q_1\)};
  \node[tag] at (.3,0) {\(\ket0\)}; \node[tag] at (1.825,0) {\(q_2\)}; \node[tag] at (3.375,0) {\(q_2\)};
  \node[tag] at (4.925,0) {\(\ket0\)};
  \node[tag] at (.3,-.8) {\(q_2\)}; \node[tag] at (2.6,-.8) {\(\ket0\)}; \node[tag] at (5.05,-.8) {\(q_2\)};
  \draw[figwire] (5.2,-.18) -- (5.2,.18);
  \draw[figwire] (5.28,-.12) -- (5.28,.12);
  \draw[figwire] (5.36,-.06) -- (5.36,.06);
  \node[figmath] at (5.8,0) {\(=\)};
  \draw[figenc] (6.13,.8) -- (6.88,.8);
  \draw[figenc] (6.13,-.8) -- (6.88,-.8);
  \draw[figwire] (6.505,.8) -- (6.505,-.8);
  \fill[figline] (6.505,.8) circle (1.9pt);
  \fill[figline] (6.505,-.8) circle (1.9pt);
\end{scope}
\end{tikzpicture}
\figcap{fig:copies}{Two interacting qubits.}{\textbf{a}, In this example, three \(\sigma_3\) tests with outcome \(+1\) prepare both blocks and the ancilla in the encoded state \(\ket0\). \textbf{b}, \(\SWAP\) moves qubit~2 onto the ancilla, \(\CZ\) acts on qubit~1 and the ancilla, and a second \(\SWAP\) moves qubit~2 back. For any encoded input, the three gates together apply a controlled-\(Z\) gate to the two blocks.}
\end{figure}

\topic{Step 4: the circuit model on the code (\sref{sec:selector})}
The qubit of the theorem is carried by the block, the system that
the realization places on the hub wire \(\bar\rw_4\) of the first ring
(Fig.~\ref{fig:circuit}). This wire is the far end of the link of the
first ring, where every teleportation leaves its output
(Fig.~\ref{fig:station}b). The block consists of \(k\) elementary
systems and may have more states than a qubit. The qubit is the code
inside it, the encoded density matrices \(\enc(\rho)\) with
\(\enc=\enc_{\bar\rw_4}\).
The system on the hub wire \(\bar\rw_4'\) of the second ring carries a
second encoded qubit. It serves as an ancilla, prepared in the encoded
state \(\ket0\), one of the six steered states.
\newpage
\noindent Every hub setting acts on both
rings at once, so every operation is built with the ancilla alongside.
The selector is the identity setting, repeated until success, followed
by discarding the ancilla. It leaves the code unchanged and maps every
state of the block into it. The settings \(\gH\otimes\one\) and
\(\gT\otimes\one\) give the Hadamard and \(\pi/8\) gates on the block,
with the ancilla idle (Fig.~\ref{fig:circuit}).
The ancilla is needed even for these one-qubit operations because we cannot assume that the hub measurement is a product of two measurements, one on each ring.

\begin{figure}[t]
\centering
\begin{tikzpicture}[figpic,
  gate/.style={fighub,font=\footnotesize},
  slink/.style={figenc,line width=.8pt,dash pattern=on 1.9pt off 1.3pt}]
  \draw[figenc] (0,.35) -- (6.0,.35);
  \draw[figenc] (0,-.35) -- (6.0,-.35);
  \node[figtext,anchor=east] at (-.05,.35) {block};
  \node[figtext,anchor=east] at (-.05,-.35) {ancilla};
  \foreach \x/\r in {1.0/1,2.55/2,4.95/t}{
    \node[gate,font=\sffamily\footnotesize,minimum width=8.5mm,minimum height=12.5mm] at (\x,0) {hub};
    \node[figmath,text height=6.95pt] at (\x,.95) {\(\r\)};
    \draw[slink] (\x-.42,-1.1) -- (\x-.42,-1.26) to[out=-90,in=-90,looseness=1.7] (\x-.1,-1.26) -- (\x-.1,-1.1);
    \draw[slink] (\x+.1,-1.1) -- (\x+.1,-1.26) to[out=-90,in=-90,looseness=1.7] (\x+.42,-1.26) -- (\x+.42,-1.1);
    \draw[figenc,->] (\x,-1.02) -- (\x,-.66);
  }
  \node[fill=white,inner sep=1.5pt,font=\footnotesize,text=black] at (3.75,0) {\(\cdots\)};
  \node[figtext,text height=6.95pt,anchor=east] at (.55,.95) {round};
  \node[fignote,anchor=north] at (3.0,-1.66) {a fresh pair of links \(\hat\lambda\) for every round};
\end{tikzpicture}
\figcap{fig:freshlinks}{Fresh links for a single gate.}{Each gate in Fig.~\ref{fig:copies}b uses repeated teleportation through the hub (Fig.~\ref{fig:repeat}). The dashed lines below each box show the two links prepared for that round, one by each ring.}
\end{figure}

Two qubits that are to interact are held by two blocks
(Fig.~\ref{fig:copies}a). The network has only one wire \(\bar\rw_4\), but this does not limit the
number of blocks. By (F5) and (F6), we can use the devices certified by the
table as often as needed in new circuits. To prepare two blocks, we use
two independent copies of the source that feeds \(\bar\rw_4\) in parallel.
In the simplest case, shown in Fig.~\ref{fig:copies}a, a
test of \(\sigma_3\) on the partner wire \(\rw_4\) with the outcome
\(+1\) leaves \(\enc(\proj0)\) on \(\bar\rw_4\). This is only an example. The other test outcomes leave the other five steered states, and the gates below act on blocks in every encoded state, entangled ones and outputs of earlier gates included. Starting from \(\ket0\) suffices. Once all unitaries are available, they turn \(\ket{0\cdots0}\) into every pure state of the blocks (Step~5, \sref{sec:inside}).
Both qubits are on wires of the type of \(\bar\rw_4\), and a copy of the source of \(\bar\rw_4'\) supplies the ancilla, prepared in \(\ket0\) in the same way.

In a teleportation the hub device takes one input of the type of
\(\bar\rw_4\) and one of the type of \(\bar\rw_4'\), and its action is
known only for vectors encoded with \(\enc_{\bar\rw_4}\) on the
first and with \(\enc_{\bar\rw_4'}\) on the second. The two wires
may even carry different numbers of elementary systems. A block can take
the first place and the ancilla the second, but a second block cannot
take the second place.
Two blocks therefore interact through the
ancilla, which serves as a bus (Fig.~\ref{fig:copies}b): \(\SWAP\) moves the qubit of the second
block onto the ancilla, \(\CZ\) acts on the first block and the ancilla,
and a second \(\SWAP\) moves the qubit back. The result is
\(\CZ\) on the two blocks, and the ancilla returns to \(\ket0\). This is the role of the
second ring. It supplies the system through which two blocks interact,
and with it the entangling gates.

With \(\CZ\) and the one-qubit gates on each block, every
two-qubit unitary is available. The controlled-NOT gate is \(\CZ\)
between two Hadamard gates on the target, and
the Hadamard, \(\pi/8\) and controlled-NOT gates generate a dense
subgroup of the two-qubit unitaries up to phases. Closure makes the
limits of their products exact.

\newpage
Each of these gates is the repeat-until-success teleportation of Step~3 (Fig.~\ref{fig:repeat}), applied to a block and the ancilla together, since every hub setting takes one input of the type of \(\bar\rw_4\) and one of the type of \(\bar\rw_4'\). A gate on a single block, and the selector, also teleport the ancilla along with the block. All these gates use many further copies
of the network (Fig.~\ref{fig:freshlinks}). Each round of a teleportation
applies the hub device once, to its current inputs and to the near ends
of a fresh pair of links, which a new run of both rings prepares when all
six ring laboratories record the outcome \(0\). A gate takes \(16\)
rounds on average, so the \(\CZ\) of two blocks, made of three gates,
uses about \(48\) pairs of links, and it is exact only in the limit of
many rounds. Each round moves the qubits onto the far ends of the new
links.

For two blocks the selector needs one more step. The gates above act as unitaries on the encoded vectors of the two blocks, the combinations of products \(\enc(X_1)\opt\enc(X_2)\), which are the encoded vectors of two-qubit matrices. A state of two blocks need not be of this form. Since local tomography is not assumed, it need not even be a combination of products of vectors of the single blocks, and the action of the selector on one block does not show directly what it does to such a state. The selector is therefore applied to one block at a time, with the other block as the reference. On the first block it leaves a combination of products \(\enc(X_1)\opt y\), with vectors \(y\) of the second block, because the selector teleports the block, and the output of a teleportation is encoded whatever the input, also beside a reference (Step~3). On the second block, with the first block as the reference, it replaces each \(y\) by an encoded vector and leaves \(\enc(X_1)\) as it is. The result is a combination of products \(\enc(X_1)\opt\enc(X_2)\). The selector leaves every encoded vector of a block unchanged, also beside a reference, so it leaves these combinations unchanged. Applied to both blocks, it thus maps every state of the two blocks into the span of the products \(\enc(X_1)\opt\enc(X_2)\), the tensor product of the codes of the two blocks, and does not change the vectors in this span.

The same constructions give \(n\) qubits, held by \(n\) blocks
side by side, for example \(n\) copies of the steered state
\(\enc(\proj0)\), or the outputs of \(n\) teleportations. Each gate uses
an ancilla, prepared in \(\ket0\) and discarded afterwards. The one-qubit
gates act on each block, and \(\CZ\) acts on each pair of blocks through
the bus. The Hadamard, \(\pi/8\) and
controlled-NOT gates are universal, and closure makes every unitary on \(n\)
blocks a channel of the theory (Lemma~\ref{lem:unitaries} in \sref{sec:selector}). On \(n\)
blocks the selector is applied to each block in turn, with the others
as the reference. This shows that the code of \(n\) blocks is the
tensor product of \(n\) codes of one block (part (i) of
Theorem~\ref{thm:code}).

\newpage
\emph{Result of Step~4 (\sref{sec:selector}).} Each block can carry one encoded qubit. We obtain the selector by repeating teleportation with the identity setting until it succeeds and then discarding the ancilla. Applied to each block in turn, the selector brings any input into the joint code. If the input is already encoded, the selector preserves both its state and its correlations with other systems (part~(i) of Theorem~\ref{thm:code}). By combining gates and taking limits, we can apply any unitary to any number of encoded qubits with certainty (Lemma~\ref{lem:unitaries}).

\topic{Step 5: dilations and positivity (\sref{sec:inside})}
With all unitaries available, we can apply standard constructions from quantum theory to the encoded qubits. Unitaries applied to the encoded state \(\ket{0\cdots0}\)
give every pure state of \(n\) qubits, and mixtures give every density
matrix. Naimark's dilation, a unitary on the system and on ancilla
blocks followed by the tests of \(\sigma_3\) on the ancillas, gives
every POVM, and Stinespring's dilation gives every instrument.
Conversely, the code contains nothing else. The matrix of every code
state is positive, because its expectation value in each pure state is
the probability of an outcome of a projective measurement that is now
available. Every effect acts on the code as a POVM element, because it
assigns probabilities to the encoded pure states. Every transformation,
followed by the selector, acts on the code as a completely positive map:
applied to one half of an encoded maximally entangled state of \(2m\)
blocks, it yields its Choi matrix as the matrix of a state.

\emph{Result of Step~5 (\sref{sec:inside}).} Parts~(ii) and~(iii) of Theorem~\ref{thm:code}: the code states of \(n\) blocks are exactly the encoded density matrices of \(n\) qubits, the observations of \(n\) blocks act on them exactly as the POVMs, and the instruments, followed by the selector, act on them exactly as the quantum instruments.

\topic{Completion of the proof}
Theorem~\ref{thm:code} asserts that there are a number \(k\), a selector \(\Sel\) on \(A_k\) and an injective linear map \(\enc:\Herm_2\to V_k\) with the properties (i)--(iii). Premise (R) supplies a realization of \(P^\star\), and Steps~1--5 construct the three objects from its devices: \(k\) is the number of elementary systems on the hub wire \(\bar\rw_4\), \(\enc=\enc_{\bar\rw_4}\) is the encoder of this wire (Step~1), and \(\Sel\) is the selector of Step~4. This proves Theorem~\ref{thm:code}.

\clearpage
\endgroup
\newsection{Notation}{out:notation}
Sections~\ref{sec:tests}--\ref{sec:inside} follow the five steps of the proof of Theorem~\ref{thm:code} in \sref{out:proof} and refer to Figs.~\ref{fig:bellexp}--\ref{fig:freshlinks}.
Sections~\ref{sec:tests} and~\ref{sec:encoders} prove the results of Step~1, and Sections~\ref{sec:rigidity} and~\ref{sec:transfer} prove those of Step~2.
Sections~\ref{sec:hub}, \ref{sec:selector} and~\ref{sec:inside} cover Steps~3, 4 and~5, respectively. The proofs use the
operational language of \sref{sec:rules}, which
states each notion together with its counterpart in quantum theory. The
following tables collect the notation. Theorems, lemmas and
equations are numbered through the whole manuscript.

\newcommand{\notationtable}[2]{\par\addvspace{5pt}{\footnotesize\renewcommand{\arraystretch}{1.0}\setlength{\tabcolsep}{4pt}\setlength{\LTpre}{0pt}\setlength{\LTpost}{0pt}\renewcommand{\theHtable}{notation.\arabic{LT@tables}}\begin{longtable}{@{}>{\raggedright\arraybackslash}p{29mm}
                >{\raggedright\arraybackslash}p{110mm}
                >{\raggedright\arraybackslash}p{15mm}@{}}
\noalign{{\color{black}\hrule height .6pt}\vskip 2pt}
\emph{#1} & Meaning & Defined in\\
\noalign{\vskip 1pt{\color{black}\hrule height .3pt}\vskip 2pt}
\endhead
\noalign{\vskip 1pt{\color{black}\hrule height .3pt}}
\endfoot
\noalign{\vskip 1pt{\color{black}\hrule height .6pt}}
\endlastfoot
#2
\end{longtable}\addtocounter{table}{-1}}\par}

\notationtable{Framework}{\(A\), \(A_n\), \(A_0\) & The carrier, that is, the elementary system; \(n\) copies of it; the empty wire. In quantum theory with a \(d\)-level carrier, \(A_n\) has the Hilbert space \((\C^d)^{\otimes n}\). & F1\\
\(\Omega_n\), \(V_n\) & The normalized states of \(A_n\) and their real span. In quantum theory: density matrices and Hermitian matrices. & F2\\
\(e\), \((e_b)_b\), \(u_n\) & An effect; an observation, that is, effects with \(\sum_be_b=u_n\); the discard effect. In quantum theory: POVM element, POVM, trace. & F3, F4\\
\(v\opt w\), \(e\opt f\), \(V_m\opt V_n\) & Products of independent states and of effects; the span of the products \(v\opt w\) in \(V_{m+n}\), a copy of the tensor product \(V_m\otimes V_n\). In quantum theory: tensor products. & F5, \ref{sec:tests}\\
\(e\cdot\mu\) & The vector \((e\opt\id)\mu\) that the effect \(e\) leaves on the other part of \(\mu\). In quantum theory: \(\Tr_1[(E\otimes\one)\rho]\). & F5\\
\((T_o)_o\) & An instrument. Its branches \(T_o\) sum to a deterministic channel. In quantum theory: completely positive maps whose sum is a CPTP map. & F6\\
\(A_s\) & A reference: a further power, left untouched. A map \(\Lambda\) acts beside it as \(\Lambda\opt\id\). & F6\\
\(\T\), \(G\), \(\PQ(D;G)\) & The theory; a menu of preparation labels, settings and outcomes; the set of prepare-and-measure tables that quantum theory attains on \(\C^D\). & \eqref{eq:table}\\
\(\Herm_D\), \(\Den(\Hil)\) & Hermitian \(D\times D\) matrices; density matrices on \(\Hil\). Also \(\Ad_W(X)=WXW^\dagger\). & \ref{sec:rules}\\
\(\ket{\Omega_D}\), \(\bellp\), \(\bellp_j\) & \(\ket{\Omega_D}=D^{-1/2}\sum_i\ket i\otimes\ket i\); \(\bellp=\proj{\Omega_2}\) and \(\bellp_j=(\sigma_j\otimes\one)\bellp(\sigma_j\otimes\one)\). & \ref{sec:rules}, \ref{sec:rings}\\
\(\sigma_j\), \(\tau_j\), \(i\oplus j\), \(\pi_{a|c}\) & Pauli matrices of one qubit, with \(\sigma_0=\one\); the Pauli matrices \(\tau_j=\sigma_{j_1}\otimes\sigma_{j_2}\) of two qubits, for pairs \(j\) of labels; the sum of labels, binary digit by digit modulo~2; \(\pi_{a|c}=(\one+a\sigma_c)/2\). & \ref{sec:rings}\\
}

\notationtable{Network and tests}{\(P^\star\) & The table of the network of two rings, which the theory attains by premise (R). & \ref{sec:rings}\\
\(\lab C\), \(\lab X_i\), \(\lab X_i'\) & The hub and the six ring laboratories, \(i=1,2,3\). & \ref{sec:rings}\\
\(\rw_i,\bar\rw_i\), \(\gw,\bar\gw\) & The two wires of the \(i\)th source of the first ring, with primes for the second ring; any wire and its partner. & \ref{sec:rings}\\
\(\omega_{\gw\bar\gw}\), \(g^{\lab X}_{j|y}\), \(\Pi_j\) & The devices that realize \(P^\star\): the state of a source, and the observation of laboratory \(\lab X\) for its setting \(y\); the ideal projectors, that is, the projectors of the quantum strategy for this setting. & \ref{sec:tests}\\
\(e^{\gw}_{a|c}\) & The effect of the test of \(\sigma_c\) on the single wire \(\gw\), with outcome \(a=\pm1\). & \ref{sec:tests}\\
\(\obs_\gw\) & The linear map \(\Herm_2\to V_\gw^*\) with \(\obs_\gw(\one)=u_\gw\) and \(\obs_\gw(\sigma_c)=e^\gw_{+|c}-e^\gw_{-|c}\). & \ref{sec:encoders}\\
\(\enc_\gw\), \(\enc_{\gw_1\cdots\gw_r}\) & The encoder \(\Herm_2\to V_\gw\), \(\enc_\gw(X)=2\,\obs_{\bar\gw}(X^{\mathsf T})\cdot\omega_{\gw\bar\gw}\), and its products on several wires. & \ref{sec:encoders}\\
\(f\), \(F\) & A real combination \(f\) of effects of wires \(\gw_1,\ldots,\gw_r\) and its effective operator, the matrix \(F\in\Herm_{2^r}\) with \(f(\enc_{\gw_1\cdots\gw_r}(X))=\Tr(FX)\). The effective operator of \(g^{\lab X}_{j|y}\) is \(\Pi_j\). & \ref{sec:encoders}\\
\(z_0,\ldots,z_{N-1}\), \(i\), \(\ell\), \(\hat z\), \(\mathcal I_i\) & The task of information causality: the bits given to the first party, the index given to the second, the number of transmitted bits, the guess of \(z_i\), and the mutual information between \(z_i\) and the guess. & \ref{sec:code}, \ref{sec:rigidity}\\
\(q_0,q_1\), \(r_0,r_1\) & Signs \(\pm1\) that the two parties of a Bell table compute from their outcomes, each in two settings; \(\langle q_kr_1\rangle\) is the mean value of the product of two of them. & \ref{sec:rigidity}\\
\(b_{j,c}\), \(a_c\) & The signs \(\Tr[\bellp_j(\sigma_c\otimes\sigma_c)]\); the combination \(\obs_{\gw_1}(\sigma_c)\opt\obs_{\gw_2}(\sigma_c)\) of effects of a ring laboratory. & \ref{sec:rigidity}, \ref{sec:transfer}\\
}

\notationtable{Links and code}{\(\lambda\), \(\lambda'\), \(\hat\lambda\) & The links: the encoded Bell pairs \((\enc_{\rw_1}\otimes\enc_{\bar\rw_4})(\bellp)\) of the two rings, and \(\hat\lambda=\lambda\opt\lambda'\). & \ref{sec:transfer}, \ref{sec:hub}\\
\(\ket{B^U_j}\), \((T^U_j)_j\) & The basis \((U^\dagger\tau_j\otimes\one)\ket{\Omega_4}\) of the hub setting \(U\), and the teleportation station that uses it. & \ref{sec:rings}, \ref{sec:hub}\\
\(\Lambda_U\) & The deterministic channel on \(A_{k+k'}\) that acts as \(\Ad_U\) on encoded vectors. & \ref{sec:hub}\\
\(k\), \(A_k\), \(\enc\), \(\enc_n\) & The block size and the block, which is the system on the hub wire \(\bar\rw_4\); the encoder \(\enc=\enc_{\bar\rw_4}\) and its product \(\enc_n\) on \(n\) blocks. & \ref{sec:selector}\\
\(\Sel\), \(\PS(A_{kn};G)\) & The selector, a deterministic channel with \(\Sel^2=\Sel\) whose outputs form the code; the tables of \(n\) blocks after the selector. & \ref{sec:code}\\
\(\Gamma_W\) & \((\enc_n\Ad_W\enc_n^{-1}\opt\id)\circ\Sel^{\opt n}\): select the code, then apply the unitary \(W\). & \ref{sec:selector}\\
}
\newsection{Tests on a single wire}{sec:tests}
This section and the next carry out Step~1 of the proof of Theorem~\ref{thm:code}: coordinates from steering. The present section extracts from the table three binary tests for every wire. On the two wires of a source they have the statistics of the Pauli measurements on \(\ket{\Omega_2}\), and every device of the network, together with the tests of the partner wires, has the statistics of the quantum strategy (Lemma~\ref{lem:tests}). \sref{sec:encoders} turns the states that these tests steer into the encoder.

\topic{A realization}
By (R) fix a realization of \(P^\star\) in \(\T\). It assigns a power of
\(A\) to each wire, a normalized preparation \(\omega_{\gw\bar\gw}\) to
the source of each pair of partners, and to each laboratory \(\lab X\)
and each of its settings \(y\) one observation \((g^{\lab X}_{j|y})_j\)
of the wires held there. Write \(V_\gw\) and \(u_\gw\) for the state
span and the discard of the wire \(\gw\) (that is, \(V_n\) and \(u_n\) if \(\gw\) carries \(A_n\)), and \(\omega_\gw\) for the
marginal of \(\omega_{\gw\bar\gw}\). Everything below is built from
these devices.
The order in which wires are written is a matter of notation. A
product such as \(\omega_{\rw_1\bar\rw_1}\opt\omega_{\rw_2\bar\rw_2}\) lists
the wires by sources, whereas the devices of \(\lab X_1\) act on
\(\bar\rw_1\) and \(\rw_2\), the second and the third of these wires (Fig.~\ref{fig:ringswap} shows the wires of the first ring). The
swaps of (F5), which bring the wires into the order that a formula
requires, are not written. Every state and every effect acts on the wires
named in its subscripts, as in the quantum expression
\(\Tr[(E_1\otimes F_{23}\otimes G_4)(\rho_{12}\otimes\rho_{34})]\) for
entanglement swapping.

\topic{Vectors left by an effect}
Besides effects, the proofs use their real combinations, such as the difference of the two effects of a binary test with outcomes \(\pm1\), whose value on a state is the mean value of the outcome. Such a combination is a linear functional on the state span, but in general not itself an effect.
For a real combination \(e\) of effects of \(A_m\) and
\(v\in V_{m+n}\) write
\begin{equation}
 e\cdot v=(e\opt\id)v\in V_n .
 \label{eq:dot}
\end{equation}
For an effect
this is the substate left on the other \(n\) carriers. In quantum theory
\(e\) is given by a Hermitian operator \(E\), with \(e(\rho)=\Tr(E\rho)\),
and \(e\cdot v=\Tr_1[(E\otimes\one)v]\) is a partial trace. For a POVM
element \(E\) and a density operator \(v\) it is the unnormalized
conditional state of (F5). Composition in parallel
gives
\begin{equation}
 (e\opt f)\cdot(v\opt v')=(e\cdot v)\opt(f\cdot v'),
 \label{eq:product}
\end{equation}
as
\[
 \Tr_{13}[(E_1\otimes F_3)(\rho_{12}\otimes\rho'_{34})]
 =\Tr_1(E_1\rho_{12})\otimes\Tr_3(F_3\rho'_{34})
\]
in quantum theory. The
products \(v\opt v'\) span a subspace \(V_m\opt V_n\) of \(V_{m+n}\). The product is bilinear. For fixed \(\omega\in\Omega_n\), adjoining \(\omega\) is a channel, so \(v\mapsto v\opt\omega\) is linear by (F6). The same holds in the other argument by the swap, and the states span their respective spaces.
The product subspace should not be confused with the tensor product \(V_m\otimes V_n\) of linear algebra, which is built from \(V_m\) and \(V_n\) alone. The two are nevertheless copies of each other: the linear map that takes \(v\otimes v'\) to \(v\opt v'\) is onto \(V_m\opt V_n\), and it is injective, because products of effects take the values \((e\opt f)(v\opt v')=e(v)f(v')\) by (F5), and the functionals \(e\otimes f\) separate the vectors of \(V_m\otimes V_n\), as effects separate those of each factor. What distinguishes \(V_m\opt V_n\) is its place in the state span of the joint system, and it can be a proper subspace of \(V_{m+n}\), since local tomography
is not available here. In quantum theory the products
\(\rho\otimes\rho'\) span all Hermitian matrices of the joint system, so
\(V_m\opt V_n=V_{m+n}\). This is local tomography. In quantum theory over the real numbers it fails: for two rebits the real symmetric matrix
\(\sigma_2\otimes\sigma_2\) is not a combination of products of real
symmetric matrices. Finally
\begin{equation}
 u_{m+n}=u_m\opt u_n ,
 \label{eq:discard}
\end{equation}
as both sum the
effects of a product of two observations. In quantum theory the discard effect takes the value \(1\) on every density matrix, so it is the trace, \(u(\rho)=\Tr(\one\rho)\), and its operator is the identity. Equation \eqref{eq:discard} then reads \(\one_{12}=\one_1\otimes\one_2\). Summing a table over the
outcomes of a laboratory therefore discards the wires held there,
as in quantum theory, where the POVM elements of a laboratory sum to
\(\one\) and the sum over its outcomes is the partial trace over its
systems.

\topic{From joint tests to tests of one wire}
The test devices of the realization act on all wires of a laboratory.
For a wire \(\gw\) of \(\lab X\), \(c\in\{1,2,3\}\) and \(a=\pm1\) let
\(e^{\gw}_{a|c}\) be the following effect of \(\gw\). Prepare the other
wires of \(\lab X\) independently in their marginal states, apply the
device of the setting \((\gw,c)\), and keep the sign recorded for \(\gw\).
Preparing the other wires adjoins independently prepared auxiliaries, and keeping only the sign recorded for \(\gw\) joins the outcomes that differ in the other signs. Both are operations of the theory (F6). Hence \(e^{\gw}_{a|c}\) is an effect of \(\T\), an outcome of a physical measurement of the wire \(\gw\) alone, and not merely a linear functional on \(V_\gw\). This is needed below: an outcome on one wire leaves a substate on its partner (F5), which gives the steered states of \sref{sec:encoders}, and the tests of single wires can enter the Bell experiments of Lemma~\ref{lem:steer}, to which (IC) applies.

The lemma compares probabilities of the realization with those of the quantum strategy of \sref{sec:rings}. On the left sides, \(\omega_{\gw\bar\gw}\) is the state of the source of the wire \(\gw\) and its partner \(\bar\gw\), \(e^{\gw}_{a|c}\) is the test just defined, with \(c,c'\in\{1,2,3\}\) and \(a,b=\pm1\), and \(g^{\lab X}_{j|y}\) is the effect of the outcome \(j\) of the device of \(\lab X\) for the setting \(y\). On the right sides, each source emits \(\ket{\Omega_2}\), with \(\bellp=\proj{\Omega_2}\), the test of \(\sigma_c\) with the outcome \(a\) is the projector \(\pi_{a|c}=(\one+a\sigma_c)/2\), and \(\Pi_j\) is the projector of the outcome \(j\) of the setting \(y\), on the \(r\) qubits of \(\lab X\). The \(\Pi_j\) are called the ideal projectors of the setting.

\begin{lemma}[Single-wire tests]\label{lem:tests}
Let \(\lab X\) hold the wires \(\gw_1,\ldots,\gw_r\). For every wire
\(\gw\),
\begin{equation}
 (e^{\gw}_{a|c}\opt e^{\bar\gw}_{b|c'})(\omega_{\gw\bar\gw})
 =\Tr[\bellp\,(\pi_{a|c}\otimes\pi_{b|c'})].
 \label{eq:pair}
\end{equation}
For each setting \(y\) of
\(\lab X\), with ideal projectors \((\Pi_j)_j\) on its \(r\) qubits,
\begin{equation}
 \bigl(g^{\lab X}_{j|y}\opt e^{\bar\gw_1}_{b_1|c_1}\opt\cdots\opt
        e^{\bar\gw_r}_{b_r|c_r}\bigr)
 \bigl(\omega_{\gw_1\bar\gw_1}\opt\cdots\opt\omega_{\gw_r\bar\gw_r}\bigr)
 =\Tr\bigl[\bellp^{\otimes r}\bigl(\Pi_j\otimes\pi_{b_1|c_1}\otimes
        \cdots\otimes\pi_{b_r|c_r}\bigr)\bigr],
 \label{eq:tests}
\end{equation}
where the \(2r\) qubits are ordered as in the operator, first the wires \(\gw_1,\ldots,\gw_r\) of \(\lab X\) and then their partners \(\bar\gw_1,\ldots,\bar\gw_r\). The state \(\bellp^{\otimes r}\) is that of the \(r\) sources of \(\lab X\) in the quantum strategy, one Bell pair for each source. It entangles the \(i\)th qubit, the wire \(\gw_i\), with the \((r+i)\)th, its partner \(\bar\gw_i\).
\end{lemma}
\begin{proof}
Let \(\lab Y_i\) be the neighbour of \(\lab X\) that holds
\(\bar\gw_i\). Take the entry of \(P^\star\) in which \(\lab X\) uses
\(y\) and each \(\lab Y_i\) uses \((\bar\gw_i,c_i)\). Sum it over the
outcomes of all other laboratories and over the signs which the
\(\lab Y_i\) record for their other wires. In the realization the first
sum discards every wire outside \(\lab X,\lab Y_1,\ldots,\lab Y_r\). The
neighbours are distinct, each shares one source with \(\lab X\), and no
source joins two of them. So each wire of \(\lab Y_i\) other than
\(\bar\gw_i\) has a discarded partner. It is left in its marginal state,
independently of the rest. The summed entry is therefore the left side
of \eqref{eq:tests}. In the quantum strategy it is the right side. For
the first claim let \(\lab X\) and one neighbour test the two wires of
their common source, and sum over everything else. Their other wires
have discarded partners, because the two laboratories share no second
source.
\end{proof}

No device of the realization is assumed to act on one wire at a time.
The lemma extracts such tests from the table. It uses the two
properties of the network stated in \sref{sec:rings}, and it describes
the tests only on the states of the sources. By causality the summed
entries do not depend on the settings of the laboratories that are
summed over.

\newsection{Qubit coordinates from Pauli tests}{sec:encoders}
This section completes Step~1 of the proof. A test outcome on one wire of a source steers the partner wire (Fig.~\ref{fig:proof}a), and the steered states define the encoder of the partner wire. The table then determines the effective operators of the tests \eqref{eq:E1} and of all devices of the network \eqref{eq:E2}.

\topic{Logical observables and encoders}
For a wire \(\gw\) define linear maps \(\obs_\gw:\Herm_2\to V_\gw^*\) and
\(\enc_\gw:\Herm_2\to V_\gw\), the encoder of the wire, by
\begin{equation}
 \obs_\gw(\one)=u_\gw,\qquad
 \obs_\gw(\sigma_c)=e^{\gw}_{+|c}-e^{\gw}_{-|c},\qquad
 \enc_\gw(X)=2\,\obs_{\bar\gw}(X^{\mathsf T})\cdot\omega_{\gw\bar\gw}.
 \label{eq:encdef}
\end{equation}
Then \(\obs_\gw(\pi_{a|c})=e^{\gw}_{a|c}\), since
\(\pi_{a|c}=(\one+a\sigma_c)/2\) and \(e^{\gw}_{+|c}+e^{\gw}_{-|c}=u_\gw\). By linearity the first claim of
Lemma~\ref{lem:tests} reads
\begin{equation}
 \bigl(\obs_\gw(Y)\opt\obs_{\bar\gw}(Y')\bigr)(\omega_{\gw\bar\gw})
 =\Tr[\bellp\,(Y\otimes Y')]=\tfrac12\Tr(Y^{\mathsf T}Y')
 \qquad(Y,Y'\in\Herm_2).
 \label{eq:bilinear}
\end{equation}
Indeed the first two expressions are linear in \(Y\)
and in \(Y'\). For \(Y=\pi_{a|c}\) and \(Y'=\pi_{b|c'}\) the left side is
\((e^{\gw}_{a|c}\opt e^{\bar\gw}_{b|c'})(\omega_{\gw\bar\gw})\), and they
are equal by the first claim of Lemma~\ref{lem:tests}. The six projectors
\(\pi_{a|c}\) span \(\Herm_2\), because \(\one=\pi_{+|c}+\pi_{-|c}\) and
\(\sigma_c=\pi_{+|c}-\pi_{-|c}\), so the two expressions agree for all
\(Y\) and \(Y'\). The last equality follows from
\begin{equation}
 (Y\otimes\one)\ket{\Omega_2}=(\one\otimes Y^{\mathsf T})\ket{\Omega_2},\qquad
 \bra{\Omega_2}\one\otimes Z\ket{\Omega_2}=\tfrac12\Tr Z .
 \label{eq:transpose}
\end{equation}
Now put
\(Y'=X^{\mathsf T}\) in \eqref{eq:bilinear}. Two rules evaluate its
left side.
First, by the definition \eqref{eq:encdef} of the encoder,
\begin{equation}
 \obs_{\bar\gw}(X^{\mathsf T})\cdot\omega_{\gw\bar\gw}=\tfrac12\enc_\gw(X).
 \label{eq:encsteer}
\end{equation}
In words, the combination \(\obs_{\bar\gw}(X^{\mathsf T})\) of effects, applied to the
wire \(\bar\gw\) of the source, leaves the vector \(\tfrac12\enc_\gw(X)\) on
the wire \(\gw\). For the Bell pair \(\ket{\Omega_2}\), an outcome with POVM element
\(X^{\mathsf T}\) on one qubit leaves the other in the unnormalized state \(X/2\)
(Step~1). Here we extend this steering rule by linearity to define the
encoded vector \(\enc_\gw(X)\) for every Hermitian \(2\times2\) matrix \(X\). Second, applying a functional \(e\) to one part of a vector
\(\mu\), and then a functional \(f\) to the vector \(e\cdot\mu\) that is
left on the other part, is the same as applying the product \(e\opt f\) to
\(\mu\):
\begin{equation}
 f(e\cdot\mu)=(e\opt f)(\mu).
 \label{eq:rule}
\end{equation}
In quantum theory this is
\[
 \Tr\{F\,\Tr_1[(E\otimes\one)\rho]\}=\Tr[(E\otimes F)\rho].
\]
With
\(e=\obs_{\bar\gw}(X^{\mathsf T})\) and \(f=\obs_\gw(Y)\),
the two rules and \eqref{eq:bilinear} give
\[
 \tfrac12\obs_\gw(Y)\bigl(\enc_\gw(X)\bigr)
 =\obs_\gw(Y)\bigl(\obs_{\bar\gw}(X^{\mathsf T})\cdot\omega_{\gw\bar\gw}\bigr)
 =\bigl(\obs_\gw(Y)\opt\obs_{\bar\gw}(X^{\mathsf T})\bigr)(\omega_{\gw\bar\gw})
 =\tfrac12\Tr(Y^{\mathsf T}X^{\mathsf T}).
\]
Since \(\Tr(Y^{\mathsf T}X^{\mathsf T})=\Tr(XY)\), this means
\begin{equation}
 \obs_\gw(Y)\bigl(\enc_\gw(X)\bigr)=\Tr(XY)\qquad(X,Y\in\Herm_2).
 \label{eq:E1}
\end{equation}
Thus \(\enc_\gw\) is injective, \(u_\gw\circ\enc_\gw=\Tr\), and each
test acts on \(\enc_\gw(\Herm_2)\) as the measurement of \(\sigma_c\).
Indeed, if \(\enc_\gw(X)=0\), then \(\Tr(XY)=0\) for all
\(Y\in\Herm_2\) by \eqref{eq:E1}, and hence \(X=0\).
The choices \(Y=\one\) and \(Y=\pi_{a|c}\) give, because
\(\obs_\gw(\one)=u_\gw\) and \(\obs_\gw(\pi_{a|c})=e^{\gw}_{a|c}\),
\[
 u_\gw\bigl(\enc_\gw(X)\bigr)=\Tr X,\qquad
 e^{\gw}_{a|c}\bigl(\enc_\gw(X)\bigr)=\Tr(\pi_{a|c}X).
\]
The encoder thus turns the trace into the discard effect, and the test
of \(\sigma_c\) on the wire assigns to an encoded vector the value that
the projector \(\pi_{a|c}\) assigns to its matrix, as for a measurement
of \(\sigma_c\) on a qubit.
The six vectors \(\enc_\gw(\pi_{a|c})\) are normalized states, the steered states of Step~1. Each is
twice the substate left on \(\gw\) by a test outcome on its partner,
which has weight \(1/2\): by \eqref{eq:encsteer}, the outcome \(a\) of the test of \(\sigma_c\) on \(\bar\gw\) leaves \(\tfrac12\enc_\gw(\pi_{a|c}^{\mathsf T})\), and the transpose only exchanges the two outcomes of \(\sigma_2\) (Fig.~\ref{fig:proof}a). Nothing so far shows that \(\enc_\gw\) maps
the remaining density matrices to states. For the hub wire \(\bar\rw_4\) this follows in \sref{sec:inside}.

\topic{Devices on encoded vectors}
For wires \(\gw_1,\ldots,\gw_r\) let
\(\enc_{\gw_1\cdots\gw_r}:\Herm_{2^r}\to V_{\gw_1}\opt\cdots\opt V_{\gw_r}\)
be the linear map with
\begin{equation}
 \enc_{\gw_1\cdots\gw_r}(X_1\otimes\cdots\otimes X_r)
 =\enc_{\gw_1}(X_1)\opt\cdots\opt\enc_{\gw_r}(X_r).
 \label{eq:encprod}
\end{equation}
It is injective.
As in Step~1, \(\enc_{\gw_1\cdots\gw_r}(X)\) is the encoded vector of \(X\) on these wires, and the effective operator of a real combination \(f\) of effects of these wires is the matrix \(F\in\Herm_{2^r}\) with
\begin{equation}
 f\bigl(\enc_{\gw_1\cdots\gw_r}(X)\bigr)=\Tr(FX)\qquad(X\in\Herm_{2^r}).
 \label{eq:effop}
\end{equation}
It exists and is unique, because the left side is a real linear functional of \(X\). By \eqref{eq:E1}, the effective operator of \(\obs_\gw(Y)\) is \(Y\), and that of the test \(e^{\gw}_{a|c}\) is \(\pi_{a|c}\). For a general effect the effective operator is not yet known to be a POVM element. \sref{sec:inside} shows this for the effects of blocks.

Now let \(\gw_1,\ldots,\gw_r\) be the wires that a laboratory
\(\lab X\) holds, as in Lemma~\ref{lem:tests}. A ring laboratory
\(\lab X_i\) holds the \(r=2\) wires \(\bar\rw_i\) and \(\rw_{i+1}\),
and \(\lab X_i'\) holds \(\bar\rw_i'\) and \(\rw_{i+1}'\). The hub holds
the \(r=4\) wires \(\bar\rw_4,\bar\rw_4',\rw_1,\rw_1'\)
(\sref{sec:rings}, Fig.~\ref{fig:experiments}). The partners \(\bar\gw_1,\ldots,\bar\gw_r\) are held
by the \(r\) neighbours of \(\lab X\), whose tests appear in
\eqref{eq:tests}. We show that,
for every setting \(y\)
of \(\lab X\), with ideal projectors \((\Pi_j)_j\),
\begin{equation}
 g^{\lab X}_{j|y}\bigl(\enc_{\gw_1\cdots\gw_r}(X)\bigr)=\Tr(\Pi_jX)
 \qquad(X\in\Herm_{2^r}). \label{eq:E2}
\end{equation}
The proof is that of \eqref{eq:E1}, with \eqref{eq:tests} in
place of the first claim of Lemma~\ref{lem:tests}. Both sides of
\eqref{eq:E2} are linear in \(X\), and the products
\(X_1\otimes\cdots\otimes X_r\) with \(X_i\in\Herm_2\) span
\(\Herm_{2^r}\). So let
\(X=X_1\otimes\cdots\otimes X_r\), and put
\(\kappa_i=\obs_{\bar\gw_i}(X_i^{\mathsf T})\), a combination of effects
of the partner wire \(\bar\gw_i\). Let
\(\mu=\omega_{\gw_1\bar\gw_1}\opt\cdots\opt\omega_{\gw_r\bar\gw_r}\) be
the product of the \(r\) sources of \(\lab X\). By \eqref{eq:encsteer}, \(\enc_{\gw_i}(X_i)=2\,\kappa_i\cdot\omega_{\gw_i\bar\gw_i}\).
The rule \eqref{eq:product} then gives
\[
 \enc_{\gw_1\cdots\gw_r}(X)
 =2^r\,(\kappa_1\cdot\omega_{\gw_1\bar\gw_1})\opt\cdots\opt
   (\kappa_r\cdot\omega_{\gw_r\bar\gw_r})
 =2^r\,(\kappa_1\opt\cdots\opt\kappa_r)\cdot\mu .
\]
The encoded vector is thus what \(\kappa_1\opt\cdots\opt\kappa_r\),
applied to the partner wires, leaves on the wires of \(\lab X\). With
\(g=g^{\lab X}_{j|y}\), the rule \eqref{eq:rule} gives
\[
 g\bigl(\enc_{\gw_1\cdots\gw_r}(X)\bigr)
 =2^r\,(g\opt\kappa_1\opt\cdots\opt\kappa_r)(\mu).
\]
To evaluate it,
note that \eqref{eq:tests} extends by linearity from the tests on the
partner wires to their real combinations:
\[
 \bigl(g\opt\obs_{\bar\gw_1}(Y_1)\opt\cdots\opt\obs_{\bar\gw_r}(Y_r)\bigr)(\mu)
 =\Tr\bigl[\bellp^{\otimes r}(\Pi_j\otimes Y_1\otimes\cdots\otimes Y_r)\bigr]
 \qquad(Y_1,\ldots,Y_r\in\Herm_2).
\]
Indeed both sides are linear in each \(Y_i\). For
\(Y_i=\pi_{b_i|c_i}\) they are the two sides of \eqref{eq:tests}, since
\(\obs_{\bar\gw_i}(\pi_{b_i|c_i})=e^{\bar\gw_i}_{b_i|c_i}\), and the six
projectors \(\pi_{b|c}\) span \(\Herm_2\). For \(Y_i=X_i^{\mathsf T}\)
the left side is \((g\opt\kappa_1\opt\cdots\opt\kappa_r)(\mu)\), and the
right side is \(\Tr[\bellp^{\otimes r}(\Pi_j\otimes X^{\mathsf T})]\),
since \(X^{\mathsf T}=X_1^{\mathsf T}\otimes\cdots\otimes X_r^{\mathsf T}\).
Finally, \(\bellp^{\otimes r}=\proj{\Omega_{2^r}}\), because
\(\bellp^{\otimes r}\) pairs the \(i\)th qubit with the \((r+i)\)th. So
the argument given for the last equality in \eqref{eq:bilinear}, with
\(\Omega_{2^r}\) in place of \(\Omega_2\), gives
\[
 \Tr[\bellp^{\otimes r}(Z\otimes Z')]=2^{-r}\Tr(Z^{\mathsf T}Z')
 \qquad(Z,Z'\in\Herm_{2^r}).
\]
Altogether,
\[
 g\bigl(\enc_{\gw_1\cdots\gw_r}(X)\bigr)
 =2^r\,(g\opt\kappa_1\opt\cdots\opt\kappa_r)(\mu)
 =2^r\,\Tr\bigl[\bellp^{\otimes r}(\Pi_j\otimes X^{\mathsf T})\bigr]
 =\Tr(\Pi_j^{\mathsf T}X^{\mathsf T})=\Tr(\Pi_jX).
\]
This proves \eqref{eq:E2}.
Each
device thus acts on encoded vectors as its ideal operator: the effective operator of its outcome \(j\) is the ideal projector \(\Pi_j\). Up to this
point only the table has been used. The table does not show what a
device leaves on the wires that it does not measure.

\newsection{A Bell measurement expressed through the tests}{sec:rigidity}
This section and the next carry out Step~2 of the proof: from probabilities to states. They determine what the Bell measurement of a
ring laboratory leaves on the partners of its two wires (Fig.~\ref{fig:bellexp}). The table alone
does not show this, and principle (IC) concerns only the probabilities
of Bell experiments. The present section is about two-party tables and
information causality. No theory enters. The section has two lemmas. Lemma~\ref{lem:signs} is where information causality is used: two signs of one party that both agree with certainty with one sign of the other party are interchangeable for the other party. Lemma~\ref{lem:rigid} applies this to a Bell measurement.

In a two-party table \(p(a,b|x,y)\) the first party has the settings \(x\) and the outcomes \(a\), and the second has the settings \(y\) and the outcomes \(b\). We call the parties Alice and Bob. The table is \emph{no-signalling} if the outcome probabilities of each party do not depend on the setting of the other:
\[
 \sum_bp(a,b|x,y)=p(a|x),\qquad\sum_ap(a,b|x,y)=p(b|y) .
\]
The table of every Bell experiment of \(\T\) is no-signalling, by causality (F4).

Information causality concerns the task of \sref{sec:code}. Alice is given bits \(z_0,\ldots,z_{N-1}\), which are independent and take each of the values \(0\) and \(1\) with probability \(1/2\), and Bob is given an index \(i\in\{0,\ldots,N-1\}\). In a \emph{protocol}, Alice chooses her setting \(x\) as a function of her bits and sends a message of \(\ell\) bits, which is a function of her bits and of her outcome \(a\). Bob chooses his setting \(y\) as a function of \(i\) and of the message, and he computes a guess \(\hat z\in\{0,1\}\) of the bit \(z_i\) from \(i\), the message and his outcome \(b\). For fixed data \(z=(z_0,\ldots,z_{N-1})\) and request \(i\), the probability of outcomes \(a,b\) is \(p(a,b|x(z),y(i,m(z,a)))\), where \(m(z,a)\) is Alice's message. Let \(P_i(z,\hat z)\) be the probability that \(z_i=z\) and that the guess is \(\hat z\) when Bob is given the index \(i\), and let \(P_i(z)\) and \(P_i(\hat z)\) be the probabilities of \(z_i=z\) alone and of the guess \(\hat z\) alone. The mutual information between the bit \(z_i\) and the guess is
\[
 \mathcal I_i=\sum_{z,\hat z}P_i(z,\hat z)\log_2\frac{P_i(z,\hat z)}{P_i(z)\,P_i(\hat z)} ,
\]
where the sum runs over the pairs with \(P_i(z,\hat z)>0\). The table \emph{satisfies information causality} if
\begin{equation}
 \mathcal I_0+\mathcal I_1+\cdots+\mathcal I_{N-1}\le\ell
 \label{eq:ic}
\end{equation}
for every protocol, with any \(N\) and \(\ell\). Principle (IC) states that the table of every Bell experiment of \(\T\) satisfies information causality. Two properties of the mutual information are used below:
\begin{subequations}
\begin{align}
 \mathcal I_i&\ge0,\quad\text{and }\mathcal I_i=0\text{ only if }P_i(z,\hat z)=P_i(z)\,P_i(\hat z)\text{ for all }z\text{ and }\hat z,\label{eq:mi0}\\
 \mathcal I_i&=1\quad\text{if the guess equals the bit with certainty.}\label{eq:mi1}
\end{align}
\end{subequations}
The first says that the mutual information is never negative, and that it vanishes only if the bit and the guess are independent. The second holds because a guess that equals the bit with certainty has \(P_i(z,\hat z)=\tfrac12\) if \(\hat z=z\) and \(P_i(z,\hat z)=0\) otherwise, so that \(P_i(z)=P_i(\hat z)=\tfrac12\), and each of the two terms of \(\mathcal I_i\) is \(\tfrac12\log_22=\tfrac12\).

\begin{lemma}[Interchangeable signs]\label{lem:signs}
Let a two-party table satisfy information causality. Let \(x_0\) and \(x_1\) be two settings of Alice. In each of them she computes a sign from her outcome: the sign \(q_0=\pm1\) in the setting \(x_0\), and the sign \(q_1=\pm1\) in the setting \(x_1\). Let \(y_0\) and \(y_1\) be settings of Bob, in which he computes the signs \(r_0=\pm1\) and \(r_1=\pm1\) from his outcome. Suppose that both signs of Alice agree with the sign \(r_0\) of Bob with certainty: \(q_0=r_0\) when the settings are \(x_0\) and \(y_0\), and \(q_1=r_0\) when they are \(x_1\) and \(y_0\). Then both have the same correlation with the sign \(r_1\) of Bob,
\[
 \langle q_0r_1\rangle=\langle q_1r_1\rangle .
\]
Here \(\langle q_kr_1\rangle\) is the mean value of the product \(q_kr_1\) when the settings are \(x_k\) and \(y_1\). Moreover, every outcome \(h\) of every setting of Bob satisfies
\[
 \sum_aq_0(a)\,p(a,h|x_0)=\sum_aq_1(a)\,p(a,h|x_1),
\]
where \(q_k(a)\) is the sign that Alice computes from the outcome \(a\) of her setting \(x_k\), and \(p(a,h|x_k)\) is the entry of the table for this outcome together with \(h\).
\end{lemma}
\begin{proof}
\emph{The idea.} A table that satisfies information causality satisfies the inequality \eqref{eq:ic} for every protocol. The proof applies it to the protocol described next, which is built from the settings and the signs of the lemma. In this protocol Alice holds two bits and sends one bit, and Bob is asked for one of her two bits. The perfect correlations let Bob recover the first bit with certainty. Computed from the table, the probability that his guess of the second bit is correct is \(\tfrac12+\tfrac14(\langle q_0r_1\rangle-\langle q_1r_1\rangle)\) (see also Eq.~(4) of ref.~\cite{allcock}). Since he recovers the first bit with certainty, information causality implies that he learns nothing about the second bit, so that the same probability is \(1/2\). The two correlations are therefore equal. The protocol serves only the proof: its probabilities are sums of entries of the table, and the lemma is a statement about the table alone.

\emph{The protocol.} Consider the following protocol with \(N=2\) and \(\ell=1\), which is due to van Dam~\cite{vandam} (see also Wolf and Wullschleger~\cite{wolf}). Alice is given the bits \(z_0\) and \(z_1\). If \(z_0=z_1\), she uses the setting \(x_0\) and computes the sign \(q_0\). If \(z_0\ne z_1\), she uses the setting \(x_1\) and computes the sign \(q_1\). She sends the bit \(z_0\) if her sign is \(1\), and the flipped bit if her sign is \(-1\). Bob is given the index \(i\). If \(i=0\), he uses the setting \(y_0\) and computes the sign \(r_0\). If \(i=1\), he uses the setting \(y_1\) and computes the sign \(r_1\). His guess \(\hat z\) is the received bit if his sign is \(1\), and the received bit flipped if his sign is \(-1\). This is a protocol in the sense of \sref{sec:code}: Alice's setting depends only on her bits, her message only on her bits and her outcome, Bob's setting only on his index, and his guess only on his index, the message and his outcome. So information causality applies to it. On its way to Bob's guess, the bit \(z_0\) is flipped once by Alice if her sign is \(-1\), and once by Bob if his sign is \(-1\). If the two signs agree, it is flipped twice or not at all, and \(\hat z=z_0\). If they differ, it is flipped once, and \(\hat z\ne z_0\).

\emph{When the guess is correct.} The sign that Alice uses depends on her bits, and the sign that Bob uses depends on his index: Alice uses the sign \(q_0\) if \(z_0=z_1\) and the sign \(q_1\) if \(z_0\ne z_1\), and Bob uses the sign \(r_0\) if \(i=0\) and the sign \(r_1\) if \(i=1\). If Bob is given \(i=0\), he has to guess \(z_0\), and his guess is correct if the sign of Alice agrees with his sign \(r_0\), that is, if \(q_0=r_0\) when \(z_0=z_1\), and if \(q_1=r_0\) when \(z_0\ne z_1\). If he is given \(i=1\), he has to guess \(z_1\). If \(z_0=z_1\), his guess is then correct if \(\hat z=z_0\), that is, if \(q_0=r_1\). If \(z_0\ne z_1\), it is correct if \(\hat z\ne z_0\), that is, if \(q_1\ne r_1\). Table~\ref{tab:cases} lists the four cases, with the setting and the sign that each party uses. Alice's bits select her setting and Bob's index selects his, and the devices receive only the settings, not the bits. Once the settings are fixed, the outcomes of Alice and Bob have the probabilities of the table, whatever the bits are.

\begin{table}[t]
\tabcap{tab:cases}{The four cases of the protocol in the proof of Lemma~\ref{lem:signs}.}{Alice's bits select her setting and her sign, and Bob's index selects his. Bob's guess equals \(z_0\) if the two signs agree and differs from \(z_0\) if they differ, so that it is correct under the condition in the last column. In the first two rows the condition holds with certainty, by the assumptions of the lemma.}
\vspace{3pt}
{\small\centering\begin{tabular}{@{}ccccc@{}}
\noalign{{\color{black}\hrule height .6pt}\vskip 2pt}
bits & Alice uses & index & Bob uses & the guess is correct if\\
\noalign{\vskip 1pt{\color{black}\hrule height .3pt}\vskip 2pt}
\(z_0=z_1\) & \(x_0\), \(q_0\) & \(i=0\) & \(y_0\), \(r_0\) & \(q_0=r_0\)\\
\(z_0\ne z_1\) & \(x_1\), \(q_1\) & \(i=0\) & \(y_0\), \(r_0\) & \(q_1=r_0\)\\
\(z_0=z_1\) & \(x_0\), \(q_0\) & \(i=1\) & \(y_1\), \(r_1\) & \(q_0=r_1\)\\
\(z_0\ne z_1\) & \(x_1\), \(q_1\) & \(i=1\) & \(y_1\), \(r_1\) & \(q_1\ne r_1\)\\
\noalign{\vskip 1pt{\color{black}\hrule height .6pt}}
\end{tabular}\par}
\end{table}

\emph{The first bit.} Let Bob be given \(i=0\). As the protocol prescribes for \(i=0\), he uses the setting \(y_0\). If \(z_0=z_1\), Alice uses \(x_0\), and \(q_0=r_0\) with certainty, which is the first assumption of the lemma. If \(z_0\ne z_1\), she uses \(x_1\), and \(q_1=r_0\) with certainty, which is the second assumption of the lemma. These are the first two rows of Table~\ref{tab:cases}. So \(\hat z=z_0\) with certainty, and \(\mathcal I_0=1\) by \eqref{eq:mi1}.

\emph{The second bit.} Let Bob be given \(i=1\). As the protocol prescribes for \(i=1\), he uses the setting \(y_1\) and the sign \(r_1\). His guess equals \(z_1\) in two cases, the last two rows of Table~\ref{tab:cases}. If \(z_0=z_1\), Alice uses the setting \(x_0\) and the sign \(q_0\), and the guess is correct if \(q_0=r_1\), because then \(\hat z=z_0=z_1\). If \(z_0\ne z_1\), she uses the setting \(x_1\) and the sign \(q_1\), and the guess is correct if \(q_1\ne r_1\), because then \(\hat z\ne z_0\), that is, \(\hat z=z_1\). When the settings are \(x_k\) and \(y_1\), the product \(q_kr_1\) is \(1\) if the two signs agree and \(-1\) if they differ. Let \(P^{\mathrm{agree}}_k\) and \(P^{\mathrm{differ}}_k\) be the probabilities that they agree and that they differ, for \(k=0,1\). The product \(q_kr_1\) thus takes the value \(1\) with the probability \(P^{\mathrm{agree}}_k\) and the value \(-1\) with the probability \(P^{\mathrm{differ}}_k\), and its mean value is
\[
 \langle q_kr_1\rangle=P^{\mathrm{agree}}_k-P^{\mathrm{differ}}_k .
\]
The two signs either agree or differ, so that \(P^{\mathrm{agree}}_k+P^{\mathrm{differ}}_k=1\). Adding and subtracting the two equations gives
\[
 P^{\mathrm{agree}}_k=\tfrac12\bigl(1+\langle q_kr_1\rangle\bigr),\qquad P^{\mathrm{differ}}_k=\tfrac12\bigl(1-\langle q_kr_1\rangle\bigr).
\]
It remains to combine the two cases. In the first case, \(z_0=z_1\), Alice uses the setting \(x_0\) and Bob the setting \(y_1\), and the guess is correct if \(q_0=r_1\). Alice's bits \(z_0\) and \(z_1\) decide which setting she uses, \(x_0\) or \(x_1\), and Bob's index \(i\) decides which setting he uses, \(y_0\) or \(y_1\). The devices receive only these settings and not the bits, so that for given settings \(x\) and \(y\) the outcomes have the probabilities \(p(a,b|x,y)\) of the table, whatever the values of the bits are. Once the settings are \(x_0\) and \(y_1\), the signs \(q_0\) and \(r_1\) therefore agree with the probability \(P^{\mathrm{agree}}_0\), whether \(z_0=z_1=0\) or \(z_0=z_1=1\), so that the guess is correct with the probability \(P^{\mathrm{agree}}_0\). In the second case, \(z_0\ne z_1\), the settings are \(x_1\) and \(y_1\), and the guess is correct if \(q_1\ne r_1\), which in the same way has the probability \(P^{\mathrm{differ}}_1\). The bits \(z_0\) and \(z_1\) are independent, and each takes the values \(0\) and \(1\) with probability \(1/2\). Each of the four combinations of their values, \(z_0=z_1=0\), \(z_0=0\) and \(z_1=1\), \(z_0=1\) and \(z_1=0\), and \(z_0=z_1=1\), therefore occurs with probability \(\tfrac12\cdot\tfrac12=\tfrac14\). The first case consists of the first and the last combination, and the second case of the other two, so that each case occurs with probability \(\tfrac14+\tfrac14=\tfrac12\). By the law of total probability, the probability that the guess is correct, \(P_1(0,0)+P_1(1,1)\) in the notation introduced before the lemma, is the sum, over the four combinations, of the probability \(1/4\) of the combination times the conditional probability that the guess is correct, given this combination. The latter is \(P^{\mathrm{agree}}_0\) for the combinations of the first case and \(P^{\mathrm{differ}}_1\) for those of the second, so that
\[
 P_1(0,0)+P_1(1,1)=\tfrac12\,P^{\mathrm{agree}}_0+\tfrac12\,P^{\mathrm{differ}}_1 .
\]
Inserting the expressions for \(P^{\mathrm{agree}}_0\) and \(P^{\mathrm{differ}}_1\) found above gives
\[
 \tfrac12\cdot\tfrac12\bigl(1+\langle q_0r_1\rangle\bigr)+\tfrac12\cdot\tfrac12\bigl(1-\langle q_1r_1\rangle\bigr)
 =\tfrac12+\tfrac14\bigl(\langle q_0r_1\rangle-\langle q_1r_1\rangle\bigr).
\]

\emph{Information causality.} We now evaluate the same probability, that of a correct guess of the second bit, from information causality. By \eqref{eq:ic}, applied to this protocol with \(N=2\) and \(\ell=1\), \(\mathcal I_0+\mathcal I_1\le1\). Here \(\mathcal I_0=1\), as shown for the first bit, and \(\mathcal I_1\) is not negative, by \eqref{eq:mi0}. Hence \(\mathcal I_1=0\): given \(i=1\), the guess is independent of the bit \(z_1\), again by \eqref{eq:mi0}, so that \(P_1(z,\hat z)=P_1(z)P_1(\hat z)=\tfrac12P_1(\hat z)\), since \(z_1\) takes each value with probability \(1/2\). The guess then equals \(z_1\) with the probability
\[
 P_1(0,0)+P_1(1,1)=\tfrac12\,P_1(\hat z=0)+\tfrac12\,P_1(\hat z=1)=\tfrac12 ,
\]
whatever the probabilities \(P_1(\hat z=0)\) and \(P_1(\hat z=1)\) of the two values of the guess are, because they sum to one. A guess that is independent of a fair bit is correct half of the time.

\emph{The first claim.} The last two paragraphs compute the probability of a correct guess of the second bit in two ways. The table gives \(\tfrac12+\tfrac14(\langle q_0r_1\rangle-\langle q_1r_1\rangle)\), and information causality gives \(1/2\). Hence \(\langle q_0r_1\rangle=\langle q_1r_1\rangle\). If the two correlations were different, the guess of the second bit would be correct with a probability other than \(1/2\). It would then depend on \(z_1\), so that \(\mathcal I_1>0\) by \eqref{eq:mi0} and \(\mathcal I_0+\mathcal I_1>1\): Bob would obtain more than one bit of information from a message of one bit, and the table would violate information causality.

\emph{The second claim.} Let \(h\) be an outcome of a setting of Bob. The proof of the second claim uses the first claim, \(\langle q_0r_1\rangle=\langle q_1r_1\rangle\), twice, with two different signs in place of \(r_1\). This is possible because the first claim holds for every setting \(y_1\) of Bob and for every sign \(r_1\) that he computes from his outcome in this setting. Indeed, the assumptions of the lemma concern only the settings \(x_0\), \(x_1\) and \(y_0\) and the signs \(q_0\), \(q_1\) and \(r_0\). With any choice of \(y_1\) and \(r_1\), the protocol above is a protocol in the sense of \sref{sec:code}, information causality applies to it, and the argument above gives \(\langle q_0r_1\rangle=\langle q_1r_1\rangle\).

Take as \(y_1\) the setting of Bob to which the outcome \(h\) belongs. The first claim is applied twice, and in both applications the signs are obtained as follows. When Alice uses the setting \(x_k\), with \(k=0\) or \(k=1\), she obtains an outcome \(a\) and computes her sign \(q_k(a)\), as in the lemma. When Bob uses the setting \(y_1\), he obtains an outcome \(b\) and computes from it a sign \(r_1(b)\). The two applications differ only in the rule by which Bob computes this sign. In the protocol that proves the first claim, Bob uses the setting \(y_1\) and this sign when he is given \(i=1\), and the setting \(y_0\) and the sign \(r_0\) when he is given \(i=0\).

In the first application, Bob's sign is \(r_1(b)=1\) if \(b=h\) and \(r_1(b)=-1\) if \(b\ne h\): it tells whether his outcome is \(h\). The first claim states that \(\langle q_0r_1\rangle=\langle q_1r_1\rangle\), where
\[
 \langle q_kr_1\rangle=\sum_{a,b}q_k(a)\,r_1(b)\,p(a,b|x_k,y_1)
\]
is the mean value of the product of the two signs when Alice uses the setting \(x_k\) and Bob the setting \(y_1\). In the second application, Bob's sign is \(1\) for every outcome \(b\), so that in the protocol his guess is always the received bit. The product of the two signs is then Alice's sign \(q_k(a)\) itself, and the first claim states that \(\langle q_0\rangle=\langle q_1\rangle\), where
\[
 \langle q_k\rangle=\sum_{a,b}q_k(a)\,p(a,b|x_k,y_1)
\]
is the mean value of Alice's sign \(q_k\) when Alice uses the setting \(x_k\) and Bob the setting \(y_1\). In the rest of the proof, \(r_1\) is the sign of the first application.

It remains to express the sums in the second claim by these mean values. For an outcome \(b\) of Bob in the setting \(y_1\), let \(\delta_h(b)\) be \(1\) if \(b=h\) and \(0\) otherwise. The entry \(p(a,h|x_k)\) of the table is the probability that Alice, with the setting \(x_k\), obtains the outcome \(a\) and that Bob, with the setting \(y_1\), obtains \(h\). The mean value of the product \(q_k\delta_h\) is therefore
\[
 \langle q_k\delta_h\rangle=\sum_{a,b}q_k(a)\,\delta_h(b)\,p(a,b|x_k,y_1)=\sum_aq_k(a)\,p(a,h|x_k),
\]
where \(a\) runs over the outcomes of Alice and \(b\) over those of Bob. Only the terms with \(b=h\) remain, because \(\delta_h(b)=0\) for every other outcome \(b\). Moreover \(\delta_h=\tfrac12(1+r_1)\): for the outcome \(h\) both sides are \(1\), since \(r_1=1\), and for every other outcome both are \(0\), since \(r_1=-1\). Hence \(q_k\delta_h=\tfrac12(q_k+q_kr_1)\), and, since the mean value of a sum is the sum of the mean values,
\[
 \sum_aq_k(a)\,p(a,h|x_k)=\langle q_k\delta_h\rangle=\tfrac12\bigl(\langle q_k\rangle+\langle q_kr_1\rangle\bigr)\qquad(k=0,1).
\]
Since \(\langle q_0\rangle=\langle q_1\rangle\) and \(\langle q_0r_1\rangle=\langle q_1r_1\rangle\), the right side is the same for \(k=0\) and \(k=1\). Hence so is the left side: \(\sum_aq_0(a)\,p(a,h|x_0)=\sum_aq_1(a)\,p(a,h|x_1)\), which is the second claim.
\end{proof}

The absence of signalling alone does not give the lemma. A Popescu--Rohrlich box~\cite{pr} is an example. Each of its two parties has the settings \(0\) and \(1\) and records a bit, and the two bits differ exactly if both settings are \(1\). The bits of both settings of Alice agree with the bit of the setting \(0\) of Bob. With the bit of his setting \(1\), however, one of them always agrees and the other never does. With a sign in place of each bit, \(\langle q_0r_1\rangle=1\) and \(\langle q_1r_1\rangle=-1\). The protocol then gives Bob either bit with certainty, and ref.~\cite{ic} uses it to show that such a box violates information causality.

The next lemma concerns the following ideal strategy. Two parties
share two pairs in the state \(\ket{\Omega_2}\), with one qubit of each
pair for each party. Setting \(c\) of a party measures \(\sigma_c\) on
both of its qubits and records the two signs. A further setting of the
first party is the Bell measurement of its two qubits, with the
projectors \(\bellp_j\) of \sref{sec:rings}. The lemma concerns every no-signalling table that contains the statistics of this strategy and satisfies information causality.

\begin{lemma}[A Bell measurement under information causality]\label{lem:rigid}
In a two-party table let the first party have the test settings
\(c\in\{1,2,3\}\) with outcomes \((s,s')\in\{\pm1\}^2\) and one further
setting, the Bell setting, with outcomes \(j\in\{0,1,2,3\}\). Let the second party have the
test settings \(c'\in\{1,2,3\}\) with outcomes \((t,t')\in\{\pm1\}^2\) and possibly other settings, with any outcomes. We write \(h\) for an outcome of any setting of the second party, a test setting or another one. Suppose that for all arguments
\begin{subequations}\label{eq:stat}
\begin{align}
 p(s,s',t,t'|c,c')&=\Tr\bigl[\bellp^{\otimes2}\bigl(\pi_{s|c}\otimes\pi_{s'|c}
      \otimes\pi_{t|c'}\otimes\pi_{t'|c'}\bigr)\bigr],\label{eq:stat1}\\
 p(j,t,t'|c')&=\Tr\bigl[\bellp^{\otimes2}\bigl(\bellp_j\otimes\pi_{t|c'}
      \otimes\pi_{t'|c'}\bigr)\bigr],\label{eq:stat2}
\end{align}
\end{subequations}
where \(\bellp^{\otimes2}\) pairs the first qubit with the third and the
second with the fourth. The other settings of the second party do not enter \eqref{eq:stat}. Let
\[
 b_{j,c}=\Tr[\bellp_j(\sigma_c\otimes\sigma_c)].
\]
These numbers are
signs, and
\begin{equation}
 \bellp_j=\tfrac14\Bigl(\one+\sum_cb_{j,c}\,\sigma_c\otimes\sigma_c\Bigr).
 \label{eq:betaj}
\end{equation}
If the table is no-signalling and satisfies information causality, then every outcome \(h\) of the second party
satisfies
\begin{equation}
 p(j,h)=\tfrac14\Bigl[p(h)+\sum_{c=1}^3b_{j,c}\sum_{s,s'}ss'\,p(s,s',h|c)\Bigr].
 \label{eq:further}
\end{equation}
Here \(p(j,h)\) and \(p(s,s',h|c)\) are the entries of the table for
\(h\) together with an outcome of the first party, and \(p(h)\) is the
probability of \(h\) alone.
\end{lemma}
\begin{proof}
As above, Alice is the first party and Bob the second.

\emph{The perfect correlations.} Recall that
\begin{subequations}\label{eq:recall}
\begin{align}
 \Tr[\bellp^{\otimes2}(X\otimes Y)]&=\tfrac14\Tr(X^{\mathsf T}Y)\qquad(X,Y\in\Herm_4),\label{eq:trace2}\\
 \sum_{s,s'}ss'\,\pi_{s|c}\otimes\pi_{s'|c}&=\sigma_c\otimes\sigma_c,\label{eq:signsum}
\end{align}
\end{subequations}
a matrix that equals its transpose. Here \eqref{eq:trace2} is the case \(r=2\) of the identity for \(\bellp^{\otimes r}\) in the derivation of \eqref{eq:E2}, and \eqref{eq:signsum} holds because \(\sum_ss\,\pi_{s|c}=\sigma_c\). Fix \(c\in\{1,2,3\}\). Both parties have a test setting with the label \(c\): Alice's test setting \(c\) and Bob's test setting \(c'=c\). In the ideal strategy both measure \(\sigma_c\), Alice on her two qubits and Bob on his. Let Alice and Bob both use these test settings. Alice records the signs \(s,s'\) and Bob the signs \(t,t'\), each \(\pm1\), so that their product \(ss'tt'\) is \(\pm1\) as well. Its mean value is the sum, over all values of the four signs, of \(ss'tt'\) times the probability \(p(s,s',t,t'|c,c)\) that Alice records \(s,s'\) and Bob \(t,t'\):
\begin{align*}
 \sum_{s,s',t,t'}ss'tt'\,p(s,s',t,t'|c,c)
 &=\Tr\Bigl[\bellp^{\otimes2}\sum_{s,s',t,t'}ss'tt'\,\pi_{s|c}\otimes\pi_{s'|c}\otimes\pi_{t|c}\otimes\pi_{t'|c}\Bigr]\\
 &=\Tr[\bellp^{\otimes2}(\sigma_c\otimes\sigma_c\otimes\sigma_c\otimes\sigma_c)]
 =\tfrac14\Tr[(\sigma_c\otimes\sigma_c)^2]=\tfrac14\Tr(\one\otimes\one)=1 .
\end{align*}
The first equality is \eqref{eq:stat1} with \(c'=c\), multiplied by \(ss'tt'\) and summed. The second is \eqref{eq:signsum}, applied to the signs \(s,s'\) of Alice and to the signs \(t,t'\) of Bob. The third is \eqref{eq:trace2}, because \(\sigma_c\otimes\sigma_c\) equals its transpose, and the square of \(\sigma_c\otimes\sigma_c\) is \(\one\otimes\one\), whose trace is \(4\). Since \(ss'tt'\) takes only the values \(\pm1\), its mean value \(1\) means that \(ss'tt'=1\), that is, \(ss'=tt'\) with certainty.

Now let Alice use the Bell setting and Bob again his test setting \(c'=c\). Her outcome \(j\in\{0,1,2,3\}\) gives her a sign by a fixed rule: she assigns to \(j\) the sign \(b_{j,c}\) of the lemma, which depends only on \(j\) and \(c\). These signs are
\[
 \begin{array}{c|ccc}
  b_{j,c} & c=1 & c=2 & c=3\\
  \hline
  j=0 & \phantom{-}1 & -1 & \phantom{-}1\\
  j=1 & \phantom{-}1 & \phantom{-}1 & -1\\
  j=2 & -1 & -1 & -1\\
  j=3 & -1 & \phantom{-}1 & \phantom{-}1
 \end{array}
\]
In quantum theory \(b_{j,c}\) is the eigenvalue of \(\sigma_c\otimes\sigma_c\) for the Bell state \(\bellp_j\), so that \(\sigma_c\otimes\sigma_c=\sum_jb_{j,c}\bellp_j\), because the four Bell states form a basis. The Bell measurement, with the sign \(b_{j,c}\) assigned to each outcome \(j\), is therefore a measurement of \(\sigma_c\otimes\sigma_c\), as is the test setting \(c\) with the product \(ss'\) of its two signs \eqref{eq:signsum}. The mean value of the product \(b_{j,c}tt'\) of the sign \(b_{j,c}\) assigned to Alice's outcome \(j\) and of the two signs of Bob is the sum, over all outcomes \(j\) of Alice and all signs \(t,t'\) of Bob, of \(b_{j,c}tt'\) times the probability \(p(j,t,t'|c)\) that Alice records \(j\) and Bob \(t,t'\):
\begin{align*}
 \sum_{j,t,t'}b_{j,c}\,tt'\,p(j,t,t'|c)
 &=\Tr\Bigl[\bellp^{\otimes2}\sum_{j,t,t'}b_{j,c}\,tt'\,\bellp_j\otimes\pi_{t|c}\otimes\pi_{t'|c}\Bigr]\\
 &=\sum_jb_{j,c}\Tr[\bellp^{\otimes2}(\bellp_j\otimes\sigma_c\otimes\sigma_c)]
 =\tfrac14\sum_jb_{j,c}\Tr[\bellp_j^{\mathsf T}(\sigma_c\otimes\sigma_c)]
 =\tfrac14\sum_jb_{j,c}^2=1 .
\end{align*}
The first equality is \eqref{eq:stat2} with \(c'=c\), multiplied by \(b_{j,c}\,tt'\) and summed. The second is \eqref{eq:signsum} for the signs \(t,t'\) of Bob, and the third is \eqref{eq:trace2}. The fourth holds because \(\Tr[\bellp_j^{\mathsf T}(\sigma_c\otimes\sigma_c)]=\Tr[\bellp_j(\sigma_c\otimes\sigma_c)]=b_{j,c}\): a matrix and its transpose have the same trace, and \(\sigma_c\otimes\sigma_c\) equals its transpose. The last holds because \(b_{j,c}^2=1\) for each of the four outcomes \(j\). Since \(b_{j,c}tt'\) also takes only the values \(\pm1\), \(b_{j,c}=tt'\) with certainty. Both signs of Alice thus agree with the product \(tt'\) of Bob with certainty when Bob uses his test setting \(c'=c\).

\emph{Information causality.} This is the situation of Lemma~\ref{lem:signs}. The test setting \(c\) of Alice is the setting \(x_0\) of that lemma, with the sign \(q_0=ss'\), and her Bell setting is the setting \(x_1\), with the sign \(q_1=b_{j,c}\). The test setting \(c'=c\) of Bob is the setting \(y_0\), with the sign \(r_0=tt'\). By the lemma, every outcome \(h\) of Bob satisfies
\begin{equation}
 \sum_jb_{j,c}\,p(j,h)=\sum_{s,s'}ss'\,p(s,s',h|c)\qquad(c=1,2,3).
 \label{eq:signs}
\end{equation}
For everything that Bob can observe, the sign \(b_{j,c}\) of the Bell setting and the product \(ss'\) of the test setting \(c\) are interchangeable.

\emph{The signs.} By \eqref{eq:betaj},
\[
 \Tr(\bellp_j\bellp_{j'})=\tfrac14\Bigl(1+\sum_cb_{j,c}\,b_{j',c}\Bigr),
\]
because \(\Tr(\sigma_c\otimes\sigma_c)=0\) and \(\Tr[(\sigma_c\otimes\sigma_c)(\sigma_{c'}\otimes\sigma_{c'})]=4\delta_{cc'}\). The \(\bellp_j\) are the projectors of an orthonormal basis, so that \(\Tr(\bellp_j\bellp_{j'})=\delta_{jj'}\). Thus
\begin{equation}
 \tfrac14\Bigl(1+\sum_cb_{j,c}\,b_{j',c}\Bigr)=\delta_{jj'} .
 \label{eq:ortho}
\end{equation}
Therefore
\begin{align*}
 p(j,h)&=\sum_{j'}\tfrac14\Bigl(1+\sum_cb_{j,c}\,b_{j',c}\Bigr)p(j',h)\\
 &=\tfrac14\Bigl[\sum_{j'}p(j',h)+\sum_cb_{j,c}\sum_{j'}b_{j',c}\,p(j',h)\Bigr].
\end{align*}
The first sum is \(p(h)\), because the table is no-signalling. By \eqref{eq:signs}, the sum over \(j'\) in the second term is \(\sum_{s,s'}ss'\,p(s,s',h|c)\). This is \eqref{eq:further}.
\end{proof}

For \(j=0\) the signs \(b_{j,c}\) are \(1,-1,1\), and \eqref{eq:further} reads
\[
 p(0,h)=\tfrac14\Bigl[p(h)+\sum_{s,s'}ss'\,\bigl(p(s,s',h|1)-p(s,s',h|2)+p(s,s',h|3)\bigr)\Bigr].
\]
This mirrors the expansion \eqref{eq:betaj} of the ideal projector \(\bellp_0=\bellp\),
\[
 \bellp=\tfrac14(\one+\sigma_1\otimes\sigma_1-\sigma_2\otimes\sigma_2+\sigma_3\otimes\sigma_3).
\]
Term by term, \eqref{eq:further} has the probability of the outcome of the Bell setting together with \(h\) where this expansion has \(\bellp\), the probability of \(h\) alone where it has \(\one\), and the mean value of the product \(ss'\) of the two signs of the test setting \(c\), taken together with \(h\), where it has \(\sigma_c\otimes\sigma_c\). In the ideal strategy \(\sigma_c\otimes\sigma_c=\sum_{s,s'}ss'\,\pi_{s|c}\otimes\pi_{s'|c}\) is the observable of this product. For everything that the second party can observe, the Bell setting thus acts as the combination of tests that represents it in quantum theory. No Hilbert space, state or operator is assigned to the table.

The reason is \eqref{eq:signs}. The sign \(b_{j,c}\) of the Bell setting and the product \(ss'\) of the test setting \(c\) are quantities of two different settings of the first party. Each of them agrees with certainty with the same quantity \(tt'\) of the second party, and information causality then makes them interchangeable for the second party (Lemma~\ref{lem:signs}). The absence of signalling alone does not. It relates \(p(j,h)\) to the entries \(p(s,s',h|c)\) only through their marginals.

In \sref{sec:transfer}, in the proof of Lemma~\ref{lem:steer}, the first party is a ring laboratory with its two wires and the second party holds their partners (Fig.~\ref{fig:bellexp}a), the tests are products of single-wire tests, and
the device is its Bell device. There the second party has one other setting, an arbitrary measurement of the theory with an outcome \(h\). By itself the lemma certifies no
qubit.

The Pauli tests and the Bell measurements without a gate do not certify
a qubit. Each source draws two independent fair signs \(s_1,s_2\) and sends the same pair down both wires. Let a wire answer the tests of \(\sigma_1\) and \(\sigma_3\) by
\(s_1\) and \(s_2\) and the test of \(\sigma_2\) by \(+s_1s_2\) on unbarred wires and \(-s_1s_2\) on barred wires in both rings. The two wires of each source therefore use opposite conventions for \(\sigma_2\). So do the two inputs of every Bell measurement, including the two Bell measurements at the hub for \(U=\one\). Let a Bell measurement report the products
of the first signs and of the second signs of its two wires. These products give \(b_{j,1}\) and \(b_{j,3}\), and the product of the two \(\sigma_2\) answers is then \(-b_{j,1}b_{j,3}=b_{j,2}\). This
local model of the network reproduces the corresponding part of
\(P^\star\), and Lemma~\ref{lem:rigid} is consistent with it. The hub
setting \(\gH\otimes\one\) excludes every such model. Together with
the setting \(\one\) and the tests of two neighbours it gives the six
perfect correlations of the Peres--Mermin square~\cite{peres,mermin}, which
no assignment of signs satisfies.
\newsection{From Bell tables to steered states}{sec:transfer}
This section completes Step~2 of the proof. The swapping identity shows that the Bell device of a ring laboratory leaves the partners of its wires in an encoded Bell state (Lemma~\ref{lem:steer}, Fig.~\ref{fig:bellexp}). From then on the proof computes with qubit matrices: in the encoded picture \eqref{eq:picture}, tests and devices are replaced by their effective operators. By \eqref{eq:teleport}, a ring laboratory teleports an encoded input (Fig.~\ref{fig:ringtel}). When the three laboratories of a ring all record the outcome \(0\), they leave an encoded Bell state, the link, on the two hub wires of the ring (Lemma~\ref{lem:link}, Fig.~\ref{fig:ringswap}).

Let \(\lab X\) be one of the six ring laboratories, with the wires
\(\gw_1,\gw_2\), and let \((g_j)_j\) be its Bell device. Its ideal
projectors are the \(\bellp_j\) of \sref{sec:rings}. Let
\(\mu=\omega_{\gw_1\bar\gw_1}\opt\omega_{\gw_2\bar\gw_2}\) be the product
of the two sources of \(\lab X\), and let \(u=u_{\gw_1}\opt u_{\gw_2}\).
For \(c\in\{1,2,3\}\) put
\[
 a_c=\obs_{\gw_1}(\sigma_c)\opt\obs_{\gw_2}(\sigma_c)
    =\Bigl(\sum_ss\,e^{\gw_1}_{s|c}\Bigr)\opt\Bigl(\sum_{s'}s'\,e^{\gw_2}_{s'|c}\Bigr)
    =\sum_{s,s'}ss'\,e^{\gw_1}_{s|c}\opt e^{\gw_2}_{s'|c}.
\]
Here \(s\) and \(s'\) run over the signs \(\pm1\). The first equality is the definition \eqref{eq:encdef}, \(\obs_\gw(\sigma_c)=e^{\gw}_{+|c}-e^{\gw}_{-|c}\), written as a sum over the two outcomes of the test of \(\sigma_c\), each weighted with its sign. The second multiplies out the product, which is bilinear in real combinations of effects: each of the four products \(e^{\gw_1}_{s|c}\opt e^{\gw_2}_{s'|c}\), the effect of the outcome \(s\) on \(\gw_1\) together with the outcome \(s'\) on \(\gw_2\), receives the product \(ss'\) of the two signs.
This combination of effects thus tests \(\sigma_c\) on both wires of
\(\lab X\) and multiplies the two signs. On a normalized state of the two wires its value is the mean value of \(ss'\). In the proof of Lemma~\ref{lem:steer} it stands for the product \(ss'\) of the two signs of the test setting \(c\) in Lemma~\ref{lem:rigid}.

\begin{lemma}[Swapping identity]\label{lem:steer}
Assume (IC).
Then, with the signs \(b_{j,c}\) of Lemma~\ref{lem:rigid},
\begin{equation}
 g_j\cdot\mu=\tfrac14\bigl(u+b_{j,1}a_1+b_{j,2}a_2+b_{j,3}a_3\bigr)\cdot\mu
   =\tfrac14\,(\enc_{\bar\gw_1}\otimes\enc_{\bar\gw_2})(\bellp_j),
 \label{eq:steer}
\end{equation}
where \(\enc_{\bar\gw_1}\otimes\enc_{\bar\gw_2}\) denotes the map
\(\enc_{\bar\gw_1\bar\gw_2}\) of \sref{sec:encoders}. In particular the
steered vector lies in the product subspace
\(V_{\bar\gw_1}\opt V_{\bar\gw_2}\).
\end{lemma}
\begin{proof}
Let \(h\) be an effect of the two partner wires
\(\bar\gw_1,\bar\gw_2\). Consider the Bell experiment on \(\mu\), with
the wires \(\gw_1,\gw_2\) in the first laboratory and their partners in
the second (Fig.~\ref{fig:bellexp}a). The first laboratory has the Bell device and, for
\(c\in\{1,2,3\}\), the observation
\[
 (e^{\gw_1}_{s|c}\opt e^{\gw_2}_{s'|c})_{s,s'}.
\]
The second has the observations
\[
 (e^{\bar\gw_1}_{t|c}\opt e^{\bar\gw_2}_{t'|c})_{t,t'}
\]
and the observation \((h,\bar u-h)\), where \(\bar u=u_{\bar\gw_1}\opt u_{\bar\gw_2}\) discards the partner wires. This observation is obtained by joining all outcomes other than \(h\) in a measurement containing it (F6). All of them are observations of \(\T\).
The table of this experiment satisfies \eqref{eq:stat}. Equation \eqref{eq:stat1}
is the product of the first claim of Lemma~\ref{lem:tests} for the two
sources, and \eqref{eq:stat2} is \eqref{eq:tests} for the Bell setting.
The table is no-signalling by causality (F4), and by (IC) it satisfies information causality. So Lemma~\ref{lem:rigid} gives
\eqref{eq:further} for the outcome \(h\). In this table
\begin{align*}
 p(j,h)&=(g_j\opt h)(\mu)=h(g_j\cdot\mu),\\
 p(h)&=(u\opt h)(\mu)=h(u\cdot\mu),\\
 \sum_{s,s'}ss'\,p(s,s',h|c)&=(a_c\opt h)(\mu)=h(a_c\cdot\mu).
\end{align*}
So \eqref{eq:further} reads
\[
 h(g_j\cdot\mu)
 =h\bigl(\tfrac14(u+b_{j,1}a_1+b_{j,2}a_2+b_{j,3}a_3)\cdot\mu\bigr).
\]
The effect \(h\) is arbitrary, and a vector on which every effect
vanishes is zero (F4). This proves the first equality in
\eqref{eq:steer}. For the second, recall that
\[
 \obs_\gw(Y)\cdot\omega_{\gw\bar\gw}=\tfrac12\enc_{\bar\gw}(Y^{\mathsf T})
\]
by the definition of the encoder. Hence
\[
 a_c\cdot\mu=(\obs_{\gw_1}(\sigma_c)\cdot\omega_{\gw_1\bar\gw_1})\opt
 (\obs_{\gw_2}(\sigma_c)\cdot\omega_{\gw_2\bar\gw_2})
 =\tfrac14\,\enc_{\bar\gw_1}(\sigma_c)\opt\enc_{\bar\gw_2}(\sigma_c),
\]
since the two transposes contribute the same sign, and likewise
\[
 u\cdot\mu=\tfrac14\,\enc_{\bar\gw_1}(\one)\opt\enc_{\bar\gw_2}(\one).
\]
With the expansion \eqref{eq:betaj} of \(\bellp_j\)
this gives the second equality.
\end{proof}

A source need not have this property by itself. An arbitrary effect on
one of its wires can steer the partner outside the image of the
encoder. The identity concerns the devices of the table.
The lemma is the only use of (IC). The principle is applied to the Bell experiment of its proof through the protocol in the proof of Lemma~\ref{lem:signs}: two bits for the first laboratory, one transmitted bit, and two settings for each laboratory, namely the Bell device and one product of tests for the first, and the corresponding product of tests and the added observation for the second. Principle (IC) is needed for these protocols only.

The effect \(h\) in the proof is arbitrary and need not occur in
any table considered so far. This is why the conclusion is an identity
in the state span of the partner wires, and not only a relation between
tested probabilities. Given the outcome \(j\), which has probability \(1/4\), the partner wires carry the encoded Bell state \((\enc_{\bar\gw_1}\otimes\enc_{\bar\gw_2})(\bellp_j)\), as in entanglement swapping (Fig.~\ref{fig:bellexp}b).

\topic{The encoded picture}
From here on the proof computes with qubit matrices, and it
follows known protocols: entanglement swapping around a ring (below),
gate teleportation with repetition until success (Step~3, \sref{sec:hub}), a
universal set of gates (Step~4, \sref{sec:selector}), and dilations and the
Choi matrix (Step~5, \sref{sec:inside}). Two rules make this possible. The
first concerns a real combination \(f\) of effects of wires
\(\gw_1,\ldots,\gw_r\) with the effective operator
\(F\in\Herm_{2^r}\) of \sref{sec:encoders}:
\[
 f\bigl(\enc_{\gw_1\cdots\gw_r}(X)\bigr)=\Tr(FX)\qquad(X\in\Herm_{2^r}).
\]
By \eqref{eq:E1} this holds for \(f=\obs_\gw(Y)\) with \(F=Y\), hence
for a test \(e^{\gw}_{a|c}\) with \(F=\pi_{a|c}\), and for products of
such functionals on several wires. By \eqref{eq:E2} it holds for every
device \(g^{\lab X}_{j|y}\) on the wires of its laboratory, with
\(F=\Pi_j\). Such a functional may be replaced by its effective operator also when
it acts on a part of an encoded vector. For further wires
\(\gw_1',\ldots,\gw_m'\), a matrix \(Z\in\Herm_{2^{r+m}}\) and a vector
\(y\) of any further system,
\begin{equation}
 f\cdot\bigl(\enc_{\gw_1\cdots\gw_r\gw_1'\cdots\gw_m'}(Z)\opt y\bigr)
 =\enc_{\gw_1'\cdots\gw_m'}\bigl(\Tr_{1\cdots r}[(F\otimes\one)Z]\bigr)\opt y,
 \label{eq:picture}
\end{equation}
where \(\Tr_{1\cdots r}\) is the partial trace over the first \(r\)
qubits. Indeed, both sides are linear in \(Z\). For \(Z=X\otimes X'\)
the left side is
\[
 \Tr(FX)\,\enc_{\gw_1'\cdots\gw_m'}(X')\opt y,
\]
because a functional that is applied to the first factor of a product
multiplies the other factors by its value. This is the right side,
since
\[
 \Tr_{1\cdots r}[(F\otimes\one)(X\otimes X')]=\Tr(FX)\,X'.
\]

In quantum theory \eqref{eq:picture} is the rule for
conditional states: an outcome with the operator \(F\) on the first
\(r\) of \(r+m\) qubits in the state \(Z\) leaves
\(\Tr_{1\cdots r}[(F\otimes\one)Z]\) on the others. We call
\eqref{eq:picture} the encoded picture. As long as all vectors are
encoded, tests and devices are replaced by their effective operators, the encoders
only name the wires, and every computation is one of quantum theory for
qubits. A wire may occur several times in \eqref{eq:picture}. It then
stands for independent copies of its system, each with the encoder of
that wire.

The rule requires an encoded vector on all wires on which \(f\)
acts. It does not apply to a device that measures halves of the
sources, because the sources are not known to prepare encoded vectors.
For the Bell devices of the ring laboratories,
Lemma~\ref{lem:steer} fills this gap.

\topic{A ring laboratory teleports}
The second rule is teleportation through a ring laboratory. Let
\(\lab X\), its wires \(\gw_1,\gw_2\), its Bell device \((g_j)_j\) and
\(\mu\) be as in Lemma~\ref{lem:steer}. Let \(\gw_1\) carry an encoded
vector \(\enc_{\gw_1}(X)\), while \(\gw_2\) still comes from its
source. Under (IC),
\begin{equation}
 g_j\cdot\bigl(\enc_{\gw_1}(X)\opt\omega_{\gw_2\bar\gw_2}\bigr)
 =\tfrac14\,\enc_{\bar\gw_2}(\sigma_jX\sigma_j)\qquad(X\in\Herm_2).
 \label{eq:teleport}
\end{equation}
In quantum theory this is teleportation: a Bell
measurement of an input qubit and of one half of an entangled pair
obtains each outcome \(j\) with probability \(1/4\) and leaves the
input on the other half, up to the Pauli matrix \(\sigma_j\). In
\eqref{eq:teleport} the input is encoded on \(\gw_1\), the pair is the
source of \(\gw_2\), and the output is encoded on the partner
\(\bar\gw_2\), a wire of a neighbouring laboratory (Fig.~\ref{fig:ringtel}a).

For the proof recall from \eqref{eq:encsteer} that
\[
 \enc_{\gw_1}(X)=2\,\obs_{\bar\gw_1}(X^{\mathsf T})\cdot\omega_{\gw_1\bar\gw_1}{:}
\]
the input is steered from the partner wire \(\bar\gw_1\) (Fig.~\ref{fig:ringtel}b). Hence
\[
 \enc_{\gw_1}(X)\opt\omega_{\gw_2\bar\gw_2}
 =2\,\obs_{\bar\gw_1}(X^{\mathsf T})\cdot\mu .
\]
The functionals \(g_j\)
and \(\obs_{\bar\gw_1}(X^{\mathsf T})\) act on different wires, so they
may be applied to \(\mu\) in either order. Therefore
\begin{align*}
 g_j\cdot\bigl(\enc_{\gw_1}(X)\opt\omega_{\gw_2\bar\gw_2}\bigr)
 &=2\,\obs_{\bar\gw_1}(X^{\mathsf T})\cdot(g_j\cdot\mu)\\
 &=\tfrac12\,\obs_{\bar\gw_1}(X^{\mathsf T})\cdot
    (\enc_{\bar\gw_1}\otimes\enc_{\bar\gw_2})(\bellp_j)\\
 &=\tfrac12\,\enc_{\bar\gw_2}\bigl(\Tr_1[(X^{\mathsf T}\otimes\one)\bellp_j]\bigr).
\end{align*}
The second line is the swapping identity \eqref{eq:steer}. The third is
the encoded picture \eqref{eq:picture} for
\(f=\obs_{\bar\gw_1}(X^{\mathsf T})\), with the effective operator \(F=X^{\mathsf T}\) by
\eqref{eq:E1}. Finally
\[
 \Tr_1[(Y\otimes\one)\bellp]=\tfrac12Y^{\mathsf T}
\]
for all \(Y\), by \eqref{eq:transpose}. Since
\(\bellp_j=(\sigma_j\otimes\one)\bellp(\sigma_j\otimes\one)\) and
\(\sigma_j^{\mathsf T}=\pm\sigma_j\), this gives
\[
 \Tr_1[(X^{\mathsf T}\otimes\one)\bellp_j]=\tfrac12\,\sigma_jX\sigma_j,
\]
and \eqref{eq:teleport} follows.

The proof reads teleportation as entanglement
swapping~\cite{swapping}: the input was steered from \(\bar\gw_1\), the
device swaps, and the steering functional then acts on one half of the
swapped pair. Equation \eqref{eq:teleport} is linear in \(X\). It
therefore holds also when \(\gw_1\) carries one half of an encoded
vector of two wires. For a further wire \(\gw'\) and \(Z\in\Herm_4\),
\[
 g_j\cdot\bigl(\enc_{\gw'\gw_1}(Z)\opt\omega_{\gw_2\bar\gw_2}\bigr)
 =\tfrac14\,\enc_{\gw'\bar\gw_2}\bigl((\one\otimes\sigma_j)Z(\one\otimes\sigma_j)\bigr).
\]
The laboratory teleports that half, and the other half is not
touched.

\topic{Swapping around a ring}
The two rules give the link of a ring. Its first laboratory swaps,
and the other two teleport one half of the swapped pair on to the hub.

\begin{lemma}[Clean link]\label{lem:link}
Assume (IC). In each ring,
the link \(\lambda=(\enc_{\rw_1}\otimes\enc_{\bar\rw_4})(\bellp)\) is a normalized
preparation of the two hub wires \(\rw_1,\bar\rw_4\).
\end{lemma}
\begin{proof}
Let \(g^i\) be the Bell device of \(\lab X_i\) and
\(\omega_i=\omega_{\rw_i\bar\rw_i}\). Let
\[
 \xi_t=(g^1_0\opt\cdots\opt g^t_0)\cdot(\omega_1\opt\cdots\opt\omega_{t+1})
\]
be the branch in which
\(\lab X_1,\ldots,\lab X_t\) all obtain the outcome \(0\). We claim
\[
 \xi_t=4^{-t}(\enc_{\rw_1}\otimes\enc_{\bar\rw_{t+1}})(\bellp)\qquad(t\le3).
\]
For \(t=1\) this is \eqref{eq:steer} for \(\lab X_1\) and \(j=0\): the
first laboratory swaps (Fig.~\ref{fig:ringswap}a).
For \(t=2,3\) the laboratory \(\lab X_t\) teleports (Fig.~\ref{fig:ringswap}b,~c). It holds
\(\bar\rw_t\) and \(\rw_{t+1}\). The wire \(\bar\rw_t\) carries one half
of \(\xi_{t-1}\), an encoded vector of the wires \(\rw_1\) and
\(\bar\rw_t\), and \(\rw_{t+1}\) comes from the source
\(\omega_{t+1}\). So \eqref{eq:teleport} with \(j=0\), in its form for
one half of an encoded vector, gives
\[
 \xi_t=g^t_0\cdot(\xi_{t-1}\opt\omega_{t+1})
 =\tfrac14\cdot4^{-(t-1)}\,(\enc_{\rw_1}\otimes\enc_{\bar\rw_{t+1}})(\bellp).
\]
The half on \(\bar\rw_t\) has moved to \(\bar\rw_{t+1}\), and the half
on \(\rw_1\) is not touched. The branch
\(\xi_3\) has weight \(u(\xi_3)=4^{-3}\), so \(\lambda=4^3\xi_3\) is a
normalized preparation.
\end{proof}

In quantum terms the proof is entanglement swapping along a
chain of three stations. The first Bell measurement entangles the outer
halves of two pairs. Each further one extends this entanglement by one
source, since teleporting one half of an entangled pair is again
entanglement swapping. The other outcomes give the other encoded Bell
states. Since
\((\one\otimes\sigma_j)\bellp_i(\one\otimes\sigma_j)=\bellp_{i\oplus j}\),
the outcomes \(j_1,j_2,j_3\) of the three laboratories leave
\[
 4^{-3}(\enc_{\rw_1}\otimes\enc_{\bar\rw_4})(\bellp_{j_1\oplus j_2\oplus j_3}),
\]
by \eqref{eq:steer} and \eqref{eq:teleport}. Only the outcome \(0\) of
each laboratory is used below.

The link \(\lambda\) lies in the product of two encoder images.
Indeed,
\[
 \bellp=\tfrac14\sum_{p=0}^3\sigma_p\otimes\sigma_p^{\mathsf T}
 \qquad\text{gives}\qquad
 \lambda=\tfrac14\sum_{p=0}^3\enc_{\rw_1}(\sigma_p)\opt
   \enc_{\bar\rw_4}(\sigma_p^{\mathsf T}).
\]
If an effect \(h\) acts on the wire \(\rw_1\), the vector left on
\(\bar\rw_4\) is therefore
\[
 h\cdot\lambda=\enc_{\bar\rw_4}(Y),\qquad
 Y=\tfrac14\sum_{p=0}^3h\bigl(\enc_{\rw_1}(\sigma_p)\bigr)\,
   \sigma_p^{\mathsf T}\in\Herm_2,
\]
and likewise with the two wires exchanged. So any
effect on one of its wires steers the other wire into
\(\enc_{\bar\rw_4}(\Herm_2)\) or \(\enc_{\rw_1}(\Herm_2)\). In
quantum terms, \(\lambda\) is a maximally entangled state of two encoded
qubits: whatever is done to one half, the other half stays in the code
of its wire. With the effective operator \(H\) of \(h\), the matrix above is \(Y=\tfrac12H^{\mathsf T}\), as for a Bell pair. Hence, by \eqref{eq:rule}, effects \(e\) of \(\rw_1\) and \(f\) of \(\bar\rw_4\) with the effective operators \(E\) and \(F\) give
\[
 (e\opt f)(\lambda)=\tfrac12\Tr(E^{\mathsf T}F)=\Tr[(E\otimes F)\bellp],
\]
as stated in Step~2.

Both wires
end at the hub, whose devices satisfy \eqref{eq:E2} on exactly these
images. Equation \eqref{eq:E2} describes a hub device only on the
encoded vectors \(\enc_{\bar\rw_4\bar\rw_4'\rw_1\rw_1'}(X)\) of the four
hub wires. In a teleportation (\sref{sec:hub}) the device receives an
encoded input on \(\bar\rw_4,\bar\rw_4'\) together with the near ends
\(\rw_1,\rw_1'\) of the links of the two rings (Fig.~\ref{fig:station}b), and by the expansion of
\(\lambda\) above these ends carry encoded vectors as well. So
\eqref{eq:E2} applies, and with it the encoded picture
\eqref{eq:picture}.

A chain of laboratories of any length gives a link of the same
form. Teleportation through such a link, however, ends on a wire which
the teleporting device does not accept as an input, so it cannot be
repeated. Indeed, in the proof of Lemma~\ref{lem:link} the swaps of
\(\lab X_1,\ldots,\lab X_t\) with \(t<3\) give the link
\(4^t\xi_t=(\enc_{\rw_1}\otimes\enc_{\bar\rw_{t+1}})(\bellp)\) between
the hub wire \(\rw_1\) and the wire \(\bar\rw_{t+1}\) of
\(\lab X_{t+1}\). A hub device that teleports through it receives the
input on \(\bar\rw_4\) and the end \(\rw_1\) of the link, and the output
appears on the far end \(\bar\rw_{t+1}\), as a vector of
\(\enc_{\bar\rw_{t+1}}(\Herm_2)\). The hub does not hold this wire, which
may carry another power of \(A\) and has its own encoder, and
\eqref{eq:E2} does not describe the hub devices on it. Repetition is
needed: a teleportation applies the gate only up to the recorded Pauli
operator \(\sigma_j\), and Lemma~\ref{lem:logical} removes this operator
by teleporting the output again until the recorded operators cancel.
The ring closes this loop. After the third swap the far end of the
link is \(\bar\rw_4\), again a hub wire, with the encoder
\(\enc_{\bar\rw_4}\) that describes the inputs of the hub. The output of
one teleportation is therefore an admissible input of the next. In
quantum terms, gate teleportation can be repeated only if the second
half of the entangled pair is a system of the same kind as the input,
at the same place.

\newsection{Teleportation through a clean link}{sec:hub}
This section carries out Step~3 of the proof: gates by teleportation, repeated until success. A hub device is applied to an input and to the near ends of a fresh pair of links, and the output appears on their far ends (Fig.~\ref{fig:station}). On an encoded input this is gate teleportation: the device applies the gate of its setting and a recorded Pauli operator (Lemma~\ref{lem:station}). Repeating the teleportation without a gate until the recorded operators cancel gives, by closure, an exact channel \(\Lambda_U\) for each of the five gates (Lemma~\ref{lem:logical}, Fig.~\ref{fig:repeat}).

In the realization the hub wire \(\bar\rw_4\) carries \(k\) carriers and the hub wire \(\bar\rw_4'\) carries \(k'\) carriers. Their systems are therefore \(A_k\) and \(A_{k'}\), and together they form \(A_{k+k'}\) (F1). Each ring supplies a link by
Lemma~\ref{lem:link}. Their product \(\hat\lambda=\lambda\opt\lambda'\)
is a normalized preparation of the four hub wires (Fig.~\ref{fig:station}a), and
\begin{equation}
 \hat\lambda=(\enc_{\rw_1\rw_1'}\otimes\enc_{\bar\rw_4\bar\rw_4'})(\proj{\Omega_4})
   =\tfrac1{16}\sum_p\enc_{\rw_1\rw_1'}(\tau_p)\opt\enc_{\bar\rw_4\bar\rw_4'}(\tau_p^{\mathsf T}),
 \label{eq:link}
\end{equation}
where \(p\) runs over the sixteen pairs of labels. In the encoded picture
\(\hat\lambda\) is the state \(\ket{\Omega_4}\) of two Bell pairs, with
one qubit of each pair on \(\rw_1,\rw_1'\) and the other on
\(\bar\rw_4,\bar\rw_4'\). For a hub setting \(U\) write
\(g^U_j=g^{\lab C}_{j|U}\). Beside a reference \(A_s\) define
\[
 T^U_j:V_{k+k'+s}\to V_{k+k'+s},\qquad
 T^U_j(x)=(g^U_j\opt\id)(x\opt\hat\lambda).
\]
The device acts on the input system \(A_{k+k'}\) of \(x\) and on the
wires \(\rw_1,\rw_1'\) of a fresh copy of \(\hat\lambda\), the near ends of the two links. The output is
the pair \(\bar\rw_4,\bar\rw_4'\) of that copy, their far ends (Fig.~\ref{fig:station}b). Thus \((T^U_j)_j\) is an
instrument on \(A_{k+k'}\), with sixteen outcomes, the teleportation station of the setting \(U\). This is the
circuit of gate teleportation~\cite{gateteleportation} in Leung's formulation~\cite{leung}, in which the choice of measurement basis implements the gate. The input
and the near half of an entangled state are measured jointly, and the
output appears on the far half.

In quantum theory, complete positivity examines a map \(\Lambda\) as \(\Lambda\otimes\id\) on states that are entangled with an auxiliary system, and the action of \(\Lambda\otimes\id\) follows from that of \(\Lambda\), by local tomography. The reference \(A_s\) plays the role of this auxiliary system. Without local tomography the action of \(\Lambda\opt\id_{A_s}\) need not follow from that of \(\Lambda\), and this is why every statement below is proved beside every reference.

\begin{lemma}[Teleportation station]\label{lem:station}
For every hub setting \(U\), outcome \(j\) and reference \(A_s\), the
branch \(T^U_j\) maps \(V_{k+k'+s}\) into \(\enc_{\bar\rw_4\bar\rw_4'}(\Herm_4)\opt V_s\),
and
\[
 T^U_j\bigl(\enc_{\bar\rw_4\bar\rw_4'}(X)\opt v\bigr)
 =\tfrac1{16}\,\enc_{\bar\rw_4\bar\rw_4'}(\tau_jUXU^\dagger\tau_j)\opt v
 \qquad(X\in\Herm_4,\ v\in V_s).
\]
\end{lemma}
\begin{proof}
By \eqref{eq:link}, the vector \(x\opt\hat\lambda\) is the sum
\[
 x\opt\hat\lambda=\tfrac1{16}\sum_p x\opt\enc_{\rw_1\rw_1'}(\tau_p)\opt\enc_{\bar\rw_4\bar\rw_4'}(\tau_p^{\mathsf T})
\]
of products of three factors: \(x\) on the input system \(A_{k+k'}\) and the reference, \(\enc_{\rw_1\rw_1'}(\tau_p)\) on the near ends \(\rw_1,\rw_1'\), and \(\enc_{\bar\rw_4\bar\rw_4'}(\tau_p^{\mathsf T})\) on the far ends \(\bar\rw_4,\bar\rw_4'\). The device \(g^U_j\) acts on the input system and on the near ends, but not on the reference or the far ends. Applied to one of these products, it therefore acts on the first two factors, except for the reference, and leaves the third factor as it is. By linearity, with the far ends written first,
\[
 T^U_j(x)=\tfrac1{16}\sum_p\enc_{\bar\rw_4\bar\rw_4'}(\tau_p^{\mathsf T})\opt
 \bigl[g^U_j\cdot(x\opt\enc_{\rw_1\rw_1'}(\tau_p))\bigr],
\]
where each bracket is the vector of \eqref{eq:dot} that \(g^U_j\) leaves on the reference, a
vector of \(V_s\). Each term therefore lies in \(\enc_{\bar\rw_4\bar\rw_4'}(\Herm_4)\opt V_s\), since \(\tau_p^{\mathsf T}\in\Herm_4\), and so does the sum. This proves the first claim.
For the second claim let \(x=\enc_{\bar\rw_4\bar\rw_4'}(X)\opt v\). By
\eqref{eq:link}, \(x\opt\hat\lambda\) is the encoded vector of
\(X\otimes\proj{\Omega_4}\) beside \(v\), on the input pair and on the
two halves of the link. Indeed, by \eqref{eq:encprod},
\[
 x\opt\hat\lambda=\enc_{\bar\rw_4\bar\rw_4'}(X)\opt(\enc_{\rw_1\rw_1'}\otimes\enc_{\bar\rw_4\bar\rw_4'})(\proj{\Omega_4})\opt v
 =\enc_{\bar\rw_4\bar\rw_4'\rw_1\rw_1'\bar\rw_4\bar\rw_4'}\bigl(X\otimes\proj{\Omega_4}\bigr)\opt v ,
\]
where the six qubits of \(X\otimes\proj{\Omega_4}\) are, in this order, the input pair, the near ends and the far ends. The wires \(\bar\rw_4\) and \(\bar\rw_4'\) occur twice, for the input pair and for the far ends, as \eqref{eq:picture} allows. The device acts on the input pair and on the
near half. These are the four hub wires, in the order \((\bar\rw_4,\bar\rw_4';\rw_1,\rw_1')\) of \sref{sec:rings}, on which its effective operator is
\(\proj{B^U_j}\) by \eqref{eq:E2}. In the notation \eqref{eq:dot}, \(T^U_j(x)=g^U_j\cdot(x\opt\hat\lambda)\). The encoded picture \eqref{eq:picture} computes this vector. It applies with \(f=g^U_j\) and its effective operator \(F=\proj{B^U_j}\) on the first \(r=4\) qubits, with the \(m=2\) further wires \(\bar\rw_4,\bar\rw_4'\) of the far ends, and with \(Z=X\otimes\proj{\Omega_4}\) and \(y=v\). It gives \(T^U_j(x)=\enc_{\bar\rw_4\bar\rw_4'}(M)\opt v\), where
\[
 M=\Tr_{1\cdots4}\bigl[(\proj{B^U_j}\otimes\one)(X\otimes\proj{\Omega_4})\bigr].
\]
This is the matrix that the partial trace over the input pair and the near ends leaves on the far ends, the unnormalized output of ideal gate teleportation. For
\(X=\proj\psi\) it equals \(\proj\phi\) with the vector
\(\ket\phi=\tfrac14\,\tau_jU\ket\psi\) of \eqref{eq:hub}, because the partial trace over the first four qubits of \((\proj{B^U_j}\otimes\one)\proj\chi\) is \((\bra{B^U_j}\otimes\one)\proj\chi(\ket{B^U_j}\otimes\one)\) for every vector \(\chi\), here \(\chi=\psi\otimes\Omega_4\), and \((\bra{B^U_j}\otimes\one)(\ket\psi\otimes\ket{\Omega_4})=\ket\phi\) by \eqref{eq:hub}. By
linearity \(M=\tfrac1{16}\tau_jUXU^\dagger\tau_j\) for all
\(X\in\Herm_4\).
\end{proof}

The first claim holds for arbitrary inputs, including states outside
every code and states correlated with the reference. The reason
is that of quantum teleportation: the output is carried by the far half
of the entangled state, which the device does not touch. Whatever the
input and the outcome, the output is a vector that the device leaves on
that half, and by \eqref{eq:link} every such vector is encoded.

\topic{Repeat until success}
On encoded inputs the station applies its gate up to the
recorded Pauli operator \(\tau_j\). In quantum teleportation the
receiver undoes this operator. The network has no device for that.
Instead the output is teleported again, without a gate. By
Lemma~\ref{lem:station} for \(U=\one\), such a round applies one of the
sixteen Pauli operators to an encoded vector, each with probability
\(1/16\), and records which. The rounds are repeated until the recorded
operators cancel the first one. This repeat-until-success protocol (Fig.~\ref{fig:repeat}) uses the idea of correcting the output by further teleportation~\cite{nielsen}. Each round succeeds with probability \(1/16\), and closure
(F7) makes the limit of many rounds an exact channel.

\begin{lemma}[Logical channels]\label{lem:logical}
For each hub setting \(U\) there is a deterministic channel
\(\Lambda_U\) on \(A_{k+k'}\) which, beside every reference \(A_s\),
maps \(V_{k+k'+s}\) into \(\enc_{\bar\rw_4\bar\rw_4'}(\Herm_4)\opt V_s\) and satisfies
\[
 \Lambda_U\bigl(\enc_{\bar\rw_4\bar\rw_4'}(X)\opt v\bigr)=\enc_{\bar\rw_4\bar\rw_4'}(UXU^\dagger)\opt v.
\]
\end{lemma}
\begin{proof}
The encoded vectors beside the reference form a copy of a tensor product. Let
\[
 \iota_s:\Herm_4\otimes V_s\to V_{k+k'+s},\qquad\iota_s(X\otimes v)=\enc_{\bar\rw_4\bar\rw_4'}(X)\opt v ,
\]
be the linear map that takes \(X\otimes v\) to the encoded vector of \(X\) beside \(v\). It is injective, because \(\enc_{\bar\rw_4\bar\rw_4'}\) is injective and the products of \sref{sec:tests} form a copy of the tensor product. Its image is the subspace \(\enc_{\bar\rw_4\bar\rw_4'}(\Herm_4)\opt V_s\) of the vectors that are encoded beside the reference, spanned by the products \(\enc_{\bar\rw_4\bar\rw_4'}(X)\opt v\). The whole state span \(V_{k+k'+s}\) can be larger, because without local tomography it need not be spanned by products. For a unitary \(W\) on two qubits define the linear map \([W]\) on this subspace by
\[
 [W]=\iota_s\,(\Ad_W\otimes\id)\,\iota_s^{-1},
\]
where \(\Ad_W(X)=WXW^\dagger\) is the conjugation by \(W\) (\sref{sec:rules}). Thus \([W]\) is the map \(\Ad_W\otimes\id\) of \(\Herm_4\otimes V_s\), carried over to the subspace by \(\iota_s\), and it is defined only there. On products it gives
\[
 [W]\bigl(\enc_{\bar\rw_4\bar\rw_4'}(X)\opt v\bigr)=\enc_{\bar\rw_4\bar\rw_4'}(WXW^\dagger)\opt v\qquad(X\in\Herm_4,\ v\in V_s),
\]
and on a sum of products it acts term by term,
\[
 [W]\Bigl(\sum_l\enc_{\bar\rw_4\bar\rw_4'}(X_l)\opt v_l\Bigr)=\sum_l\enc_{\bar\rw_4\bar\rw_4'}(WX_lW^\dagger)\opt v_l .
\]
This is the gate \(W\) in the encoded picture. It preserves the discard, since
\(u_{k+k'}\circ\enc_{\bar\rw_4\bar\rw_4'}=\Tr\). Indeed, the discard of the two wires is the product \(u_{k+k'}=u_k\opt u_{k'}\) by \eqref{eq:discard}, so that
\[
 u_{k+k'}\bigl(\enc_{\bar\rw_4}(X_1)\opt\enc_{\bar\rw_4'}(X_2)\bigr)=\Tr X_1\,\Tr X_2=\Tr(X_1\otimes X_2)
\]
by \eqref{eq:E1} with \(Y=\one\), and these products span \(\enc_{\bar\rw_4\bar\rw_4'}(\Herm_4)\). Beside the reference the discard is \(u_{k+k'}\opt u_s\), and it takes the same value \(\Tr(WXW^\dagger)\,u_s(v)=\Tr(X)\,u_s(v)\) on \([W](\enc_{\bar\rw_4\bar\rw_4'}(X)\opt v)\) as on \(\enc_{\bar\rw_4\bar\rw_4'}(X)\opt v\).

Products of such maps follow the
matrices:
\[
 [W'][W]=[W'W]
\]
for unitaries \(W\) and \(W'\), because \(\Ad_{W'}\Ad_W=\Ad_{W'W}\). Moreover \([W]\) does not change when \(W\) is multiplied by a phase, since \(\Ad_{e^{i\theta}W}=\Ad_W\). Hence
\[
 [\tau_i][\tau_j]=[\tau_{i\oplus j}],
\]
because \(\tau_i\tau_j\) is \(\tau_{i\oplus j}\) up to a phase. By Lemma~\ref{lem:station},
\[
 T^U_j\bigl(\enc_{\bar\rw_4\bar\rw_4'}(X)\opt v\bigr)=\tfrac1{16}\,\enc_{\bar\rw_4\bar\rw_4'}(\tau_jUXU^\dagger\tau_j)\opt v
 =\tfrac1{16}\,[\tau_jU]\bigl(\enc_{\bar\rw_4\bar\rw_4'}(X)\opt v\bigr),
\]
since \(\tau_jUXU^\dagger\tau_j=\Ad_{\tau_jU}(X)\) for the Hermitian unitary \(\tau_j\). Both sides are linear, and the products \(\enc_{\bar\rw_4\bar\rw_4'}(X)\opt v\) span \(\enc_{\bar\rw_4\bar\rw_4'}(\Herm_4)\opt V_s\). Hence
\[
 T^U_j=\tfrac1{16}[\tau_jU]\qquad\text{on }\enc_{\bar\rw_4\bar\rw_4'}(\Herm_4)\opt V_s.
\]
In particular \(T^{\one}_j=\tfrac1{16}[\tau_j]\): on an encoded vector a station
without a gate obtains each of its sixteen outcomes with probability
\(1/16\), whatever the vector, and applies \(\tau_j\).

Define a protocol \(\Lambda_{U,t}\), for \(t=1,2,\ldots\), as follows (Fig.~\ref{fig:repeat}). In the first round apply the station \((T^U_j)_j\) and record \(w=j\). In each of the rounds \(2,\ldots,t\), if \(w\ne0\), apply the station without a gate, \((T^{\one}_i)_i\), and replace \(w\) by \(w\oplus i\), where \(i\) is the recorded outcome; if \(w=0\), do nothing. The outcomes are pairs of labels, added with \(\oplus\) label by label (\sref{sec:rings}). Every pair is its own inverse, \(w\oplus w=0\), so a round turns a record \(w\ne0\) into \(0\) exactly when it records \(i=w\). Every round uses a fresh copy of \(\hat\lambda\) (Fig.~\ref{fig:freshlinks}). The protocol uses only operations of (F6): it appends prepared links, applies instruments and chooses each round according to the recorded outcomes. Summing over all records gives a deterministic channel \(\Lambda_{U,t}\) on \(A_{k+k'}\).

Applied to a vector, the protocol splits it into branches (F2), one for each sequence \(j,i_2,\ldots,i_r\) of recorded outcomes, where \(r\le t\) is the number of rounds that have been made. The record of this branch is \(w=j\oplus i_2\oplus\cdots\oplus i_r\). The branch is still running if \(w\ne0\): while \(r<t\), the protocol applies a further round to it. A branch with \(w=0\) has stopped, and the protocol leaves it unchanged. The output \(\Lambda_{U,t}(x)\) is the sum of all branches after \(t\) rounds, those that have stopped and those that are still running.

Let \(x\) be a normalized state beside the reference, and let \(y_j=T^U_j(x)\) be the branch of the first round with the outcome \(j\). By the first claim of Lemma~\ref{lem:station}, \(y_j\) lies in \(\enc_{\bar\rw_4\bar\rw_4'}(\Herm_4)\opt V_s\), also when \(x\) is not encoded, and \(\sum_ju(y_j)=u(x)=1\), because the station is an instrument. On this subspace every later round acts by \(T^{\one}_i=\tfrac1{16}[\tau_i]\), and \([\tau_i]\) maps the subspace into itself. The branch with the outcomes \(j,i_2,\ldots,i_r\) is therefore
\[
 16^{-(r-1)}\,[\tau_{i_r}]\cdots[\tau_{i_2}]\,y_j
 =16^{-(r-1)}\,[\tau_{i_2\oplus\cdots\oplus i_r}]\,y_j
 =16^{-(r-1)}\,[\tau_{w\oplus j}]\,y_j ,
\]
since \([\tau_i][\tau_{i'}]=[\tau_{i\oplus i'}]\) and \(i_2\oplus\cdots\oplus i_r=w\oplus j\). Its weight is \(16^{-(r-1)}u(y_j)\), because \([\tau_{w\oplus j}]\) preserves the discard.

If the first round records \(j=0\), then \(w=0\) at once, and the branch \(y_0\) stops. Let now \(j\ne0\). A branch stops in round \(r\), with \(2\le r\le t\), if its record becomes \(0\) in this round for the first time. Then \(w=0\), and its vector is \(16^{-(r-1)}[\tau_j]\,y_j\), the same for all such branches. In each of the rounds \(2,\ldots,r-1\) a running branch continues with the \(15\) outcomes \(i\ne w\), and in round \(r\) exactly one outcome, \(i=w\), stops it. So \(15^{r-2}\) branches stop in round \(r\), and together they give
\[
 15^{r-2}\,16^{-(r-1)}[\tau_j]\,y_j=\tfrac1{16}\Bigl(\tfrac{15}{16}\Bigr)^{r-2}[\tau_j]\,y_j.
\]
Since
\[
 \sum_{r=2}^t\tfrac1{16}\Bigl(\tfrac{15}{16}\Bigr)^{r-2}=1-\Bigl(\tfrac{15}{16}\Bigr)^{t-1},
\]
all branches that stop give together \((1-(15/16)^{t-1})\,[\tau_j]\,y_j\). The branches that are still running after \(t\) rounds are the \(15^{t-1}\) branches whose outcomes in the rounds \(2,\ldots,t\) all differ from the current record. Each of them has the weight \(16^{-(t-1)}u(y_j)\), so together they carry the weight \((15/16)^{t-1}u(y_j)\). For an encoded input \(x=\enc_{\bar\rw_4\bar\rw_4'}(X)\opt v\) the branches that stop carry the gate without the Pauli operator:
\[
 y_j=\tfrac1{16}[\tau_jU]\,x=\tfrac1{16}[\tau_j][U]\,x,
\]
and \([\tau_j][\tau_j]=[\tau_0]\) is the identity, so
\[
 [\tau_j]\,y_j=\tfrac1{16}[U]\,x.
\]
Adding the branches over all first outcomes \(j\) gives
\[
 \Lambda_{U,t}(x)=y_0+(1-q_t)\sum_{j\ne0}[\tau_j]\,y_j+z_t,
 \qquad q_t=(15/16)^{t-1},
\]
where \(z_t\) is
the sum of the branches that are still running after \(t\) rounds. Its weight is
\[
 u(z_t)=q_t\sum_{j\ne0}u(y_j)\le q_t.
\]

Put
\[
 \Lambda_U=\sum_j[\tau_j]\,T^U_j,
\]
the station followed by the
correction. It is defined on all of \(V_{k+k'+s}\), because each \(T^U_j\) maps into \(\enc_{\bar\rw_4\bar\rw_4'}(\Herm_4)\opt V_s\), and
\[
 \Lambda_U(x)=\sum_j[\tau_j]\,y_j=y_0+\sum_{j\ne0}[\tau_j]\,y_j,
\]
since \([\tau_0]\) is the identity. Then
\[
 \Lambda_{U,t}(x)-\Lambda_U(x)=z_t-q_t\sum_{j\ne0}[\tau_j]\,y_j.
\]
Both terms are unnormalized states of weight
\(q_t\sum_{j\ne0}u(y_j)\le q_t\), because
\([\tau_j]\,y=16\,T^{\one}_j(y)\) is a multiple of a branch of the station, with the weight \(u(y)\), and \(\sum_ju(y_j)=1\). Every effect therefore assigns to
\(\Lambda_{U,t}(x)\) and \(\Lambda_U(x)\) values that differ by at most
\(q_t\), since its value on an unnormalized state lies between \(0\) and the weight. So \(\Lambda_{U,t}\to\Lambda_U\) operationally, beside every
reference, and \(\Lambda_U\) is a deterministic channel by closure. Its
image lies in \(\enc_{\bar\rw_4\bar\rw_4'}(\Herm_4)\opt V_s\) by Lemma~\ref{lem:station}.
On that subspace
\[
 \Lambda_U=\tfrac1{16}\sum_j[\tau_j][\tau_jU]=[U],
\]
because \([\tau_j][\tau_jU]=[\tau_j\tau_jU]=[U]\) for each of the sixteen labels \(j\).
\end{proof}

In quantum theory \(\Lambda_U\) is gate teleportation with the
correction applied, and the protocol replaces the correction by
repetition. After \(t\) rounds it has not succeeded with probability at
most \(q_t=(15/16)^{t-1}\), the bound stated in the main text. No finite
number of rounds succeeds with certainty, which is why closure under
limits is needed.

\newsection{The selector and its powers}{sec:selector}

This section is the circuit model in the encoded picture, Step~4 of the proof (Figs.~\ref{fig:circuit}--\ref{fig:freshlinks}). The
channels \(\Lambda_U\) of Lemma~\ref{lem:logical} are five gates on two
encoded qubits, one on a hub wire of each ring. They yield a universal
set of gates on the blocks of the first ring, and with it every
unitary. On one block, the settings \(\one\), \(\gH\otimes\one\) and \(\gT\otimes\one\), with an ancilla from the second ring, give the selector and the Hadamard and \(\pi/8\) gates. On two blocks, the settings \(\SWAP\) and \(\CZ\) give the gate \(\CZ\). On several blocks, the selector proves part~(i) of Theorem~\ref{thm:code}, and products and limits of the gates give every unitary (Lemma~\ref{lem:unitaries}).

\topic{One block}
The block of Theorem~\ref{thm:code} is \(A_k\), the system on the hub
wire \(\bar\rw_4\), with \(\enc=\enc_{\bar\rw_4}\). The second ring
supplies an ancilla. Let
\[
 \alpha=\enc_{\bar\rw_4'}(\proj0),
\]
a normalized state
of \(A_{k'}\). It is one of the six steered states of
\sref{sec:encoders} (Fig.~\ref{fig:copies}a), because \(\proj0=\pi_{+|3}\) is the projector of the outcome \(+1\) of \(\sigma_3\), and it serves as an ancilla qubit in the state
\(\ket0\). For a channel \(\Lambda\) on \(A_{k+k'}\) let
\[
 \Lambda^\flat=(\id\opt u_{k'})\circ\Lambda\circ(\,\cdot\opt\alpha).
\]
This deterministic channel on \(A_k\) adjoins \(\alpha\), applies
\(\Lambda\) and discards the ancilla (Fig.~\ref{fig:circuit}). Adjoining an independently prepared system, applying a channel and discarding a wire are operations of the theory (F6). Their composition preserves the discard, because \(u_{k+k'}=u_k\opt u_{k'}\) by \eqref{eq:discard}, \(\Lambda\) preserves \(u_{k+k'}\) and \(u_{k'}(\alpha)=1\): for \(x\in V_k\),
\[
 u_k\bigl(\Lambda^\flat(x)\bigr)=u_{k+k'}\bigl(\Lambda(x\opt\alpha)\bigr)=u_{k+k'}(x\opt\alpha)=u_k(x)\,u_{k'}(\alpha)=u_k(x).
\]
Beside a reference the ancilla is adjoined next to the block, the reference is left untouched, and the same computation applies. In quantum theory \(\Lambda^\flat(\rho)=\Tr_{\mathrm{anc}}[\Lambda(\rho\otimes\proj0)]\), with the partial trace over the ancilla. The ancilla is needed even for one block, because a hub device acts on the wires of both rings at once: every teleportation takes an input on the side of the second ring as well. Put
\[
 \Sel=\Lambda_{\one}^\flat,\qquad
 \Delta_{\gH}=\Lambda_{\gH\otimes\one}^\flat,\qquad
 \Delta_{\gT}=\Lambda_{\gT\otimes\one}^\flat .
\]
Since \(u_{k'}\circ\enc_{\bar\rw_4'}=\Tr\), Lemma~\ref{lem:logical} gives the
following three properties beside every reference \(A_s\). In them \(W\) is \(\one\), \(\gH\) or \(\gT\), and \(U=W\otimes\one\), so that the three channels are \(\Lambda_U^\flat\).

\emph{(a)}~The three channels map
\(V_{k+s}\) into \(\enc(\Herm_2)\opt V_s\). Indeed, let \(x\in V_{k+s}\). By Lemma~\ref{lem:logical}, with \(A_s\) as the reference, \(\Lambda_U\) maps every vector into
\(\enc_{\bar\rw_4\bar\rw_4'}(\Herm_4)\opt V_s\), in particular \(x\opt\alpha\). By \eqref{eq:encprod} this subspace is spanned by the products
\[
 \enc_{\bar\rw_4\bar\rw_4'}(X\otimes X')\opt v=\enc(X)\opt\enc_{\bar\rw_4'}(X')\opt v\qquad(X,X'\in\Herm_2,\ v\in V_s),
\]
since the matrices \(X\otimes X'\) span \(\Herm_4\), and discarding the ancilla takes
\(\enc(X)\opt\enc_{\bar\rw_4'}(X')\) to \(\Tr(X')\,\enc(X)\). Beside the reference,
\[
 (\id\opt u_{k'}\opt\id)\bigl(\enc(X)\opt\enc_{\bar\rw_4'}(X')\opt v\bigr)=\Tr(X')\,\enc(X)\opt v,
\]
a vector of \(\enc(\Herm_2)\opt V_s\). Hence \(\Lambda_U^\flat(x)\), a linear combination of such vectors, lies in \(\enc(\Herm_2)\opt V_s\).

\emph{(b)}~The channel \(\Sel\) is the identity on \(\enc(\Herm_2)\opt V_s\), and
\[
 \Delta_W\bigl(\enc(X)\opt v\bigr)=\enc(WXW^\dagger)\opt v\qquad(W=\gH,\gT,\ X\in\Herm_2,\ v\in V_s).
\]
Indeed, adjoining the ancilla to \(\enc(X)\opt v\) gives, by \eqref{eq:encprod},
\[
 \enc(X)\opt\alpha\opt v=\enc_{\bar\rw_4\bar\rw_4'}(X\otimes\proj0)\opt v,
\]
the encoded vector of \(X\otimes\proj0\) beside \(v\). On
\(\enc(X)\opt\alpha\opt v\) the channel \(\Lambda_{W\otimes\one}\) acts
as the matrix \(W\otimes\one\) on \(X\otimes\proj0\), and it returns
\(\enc(WXW^\dagger)\opt\alpha\opt v\). Explicitly, by Lemma~\ref{lem:logical},
\[
 \Lambda_{W\otimes\one}\bigl(\enc_{\bar\rw_4\bar\rw_4'}(X\otimes\proj0)\opt v\bigr)=\enc_{\bar\rw_4\bar\rw_4'}\bigl((W\otimes\one)(X\otimes\proj0)(W\otimes\one)^\dagger\bigr)\opt v=\enc_{\bar\rw_4\bar\rw_4'}\bigl(WXW^\dagger\otimes\proj0\bigr)\opt v,
\]
and this is \(\enc(WXW^\dagger)\opt\alpha\opt v\) by \eqref{eq:encprod}. The ancilla is thus again in the state \(\alpha\). Discarding it multiplies by \(u_{k'}(\alpha)=\Tr\proj0=1\) and leaves \(\enc(WXW^\dagger)\opt v\). For \(W=\one\) this is \(\enc(X)\opt v\) itself. Since \(\Sel\) is linear and the products \(\enc(X)\opt v\) span \(\enc(\Herm_2)\opt V_s\), \(\Sel\) is the identity on this subspace.

\emph{(c)}~In particular \(\Sel^2=\Sel\), so \(\Sel\) is a
selector. Indeed, for every \(x\in V_{k+s}\) the vector \(\Sel(x)\) lies in \(\enc(\Herm_2)\opt V_s\) by~(a), and \(\Sel\) is the identity there by~(b), so that \(\Sel(\Sel(x))=\Sel(x)\). This holds beside every reference, as the definition of a selector in \sref{sec:code} requires.

The selector teleports a block through the hub without a gate,
until the Pauli operators cancel, and discards the ancilla. It leaves
every encoded vector unchanged and maps \(V_k\) onto the linear span of the code, \(\enc(\Herm_2)\). On normalized states its range is the code itself.

Theorem~\ref{thm:code} also states that the block consists of at least one carrier, \(k\ge1\). This needs an argument, because a realization may place any power of \(A\) on a wire, also the empty wire \(A_0\) of (F1), which carries nothing. The empty wire has a single state, the trivial preparation, so its state span \(V_0\) is one-dimensional. In quantum theory it is the trivial system with Hilbert space \(\C\), whose only density matrix is the number \(1\). The state span \(V_k\) of the block, by contrast, contains the encoded vectors \(\enc(X)\) with \(X\in\Herm_2\). They form a subspace of dimension \(4\), because \(\enc\) is an injective linear map and \(\Herm_2\) has dimension \(4\). So \(V_k\) has dimension at least \(4\), the block is not the empty wire, and \(k\ge1\).

\topic{Two blocks}

On two blocks define \(\Delta_{\CZ}\) as follows. Adjoin \(\alpha\).
Apply \(\Lambda_{\SWAP}\) to the second block and the ancilla, then
\(\Lambda_{\CZ}\) to the first block and the ancilla, then
\(\Lambda_{\SWAP}\) to the second block and the ancilla. Discard the
ancilla. Each channel \(\Lambda_U\) acts on a block and the ancilla, the system \(A_{k+k'}\) of Lemma~\ref{lem:logical}, while the other block is carried along untouched. So \(\Delta_{\CZ}\) is composed of operations of (F6), and it is a deterministic channel on \(A_{2k}\), as \(\Lambda^\flat\) above. The ancilla serves as a bus between the two blocks (Fig.~\ref{fig:copies}b).
The first swap moves the second qubit to the ancilla and \(\ket0\) to
the second block. The gate \(\CZ\) then acts on the first qubit and the
ancilla, and the second swap moves the qubit back.

To follow these steps in the encoded picture, number the qubits of the first block, the second block and the ancilla \(1\), \(2\) and~\(3\). Their encoder is \(\tilde\enc=\enc_{\bar\rw_4\bar\rw_4\bar\rw_4'}\) of \eqref{eq:encprod}, with
\[
 \tilde\enc(X_1\otimes X_2\otimes X_3)=\enc(X_1)\opt\enc(X_2)\opt\enc_{\bar\rw_4'}(X_3).
\]
For a two-qubit unitary \(U\) and \(i=1,2\) write \(U_{i3}\) for \(U\) on the qubits \(i\) and~\(3\), in this order. Then \(\Lambda_U\), applied to block~\(i\) and the ancilla, satisfies
\[
 \Lambda_U\bigl(\tilde\enc(Z)\opt v\bigr)=\tilde\enc\bigl(U_{i3}ZU_{i3}^\dagger\bigr)\opt v\qquad(Z\in\Herm_8,\ v\in V_s).
\]
Both sides are linear in \(Z\), so it suffices to take \(Z=X_1\otimes X_2\otimes X_3\). For \(i=2\) the vector is \(\enc_{\bar\rw_4\bar\rw_4'}(X_2\otimes X_3)\opt\enc(X_1)\opt v\), up to the order of the factors, and Lemma~\ref{lem:logical}, with the first block and \(A_s\) as the reference, replaces \(X_2\otimes X_3\) by \(U(X_2\otimes X_3)U^\dagger\). For \(i=1\) the second block belongs to the reference. Here Lemma~\ref{lem:logical} is used beside a reference that contains another block, which is why it is proved beside every reference.

On \(\enc_2(X)\opt\alpha\opt v\), which is \(\tilde\enc(X\otimes\proj0)\opt v\), these steps act as the
matrices \(\SWAP\cdot\CZ\cdot\SWAP\), that is, as the conjugation of \(X\otimes\proj0\) by
\[
 \SWAP_{23}\,\CZ_{13}\,\SWAP_{23}=\CZ_{12}
\]
on the three qubits. Their product is \(\CZ\) on the two
blocks (conjugating a gate on the qubits \(1\) and~\(3\) with the swap of the qubits \(2\) and~\(3\) moves it to the qubits \(1\) and~\(2\)), and the ancilla returns to \(\alpha\), since \(\CZ_{12}\) does not act on qubit~\(3\):
\[
 \tilde\enc\bigl(\CZ_{12}(X\otimes\proj0)\CZ_{12}\bigr)\opt v=\enc_2(\CZ\,X\,\CZ)\opt\alpha\opt v.
\]
Discarding the ancilla multiplies by \(u_{k'}(\alpha)=1\). Hence
\[
 \Delta_{\CZ}\bigl(\enc_2(X)\opt v\bigr)=\enc_2(\CZ\,X\,\CZ)\opt v\qquad(X\in\Herm_4).
\]

\topic{Several blocks}
\emph{Proof of Theorem~\ref{thm:code}(i).} Part~(i) states that beside every reference \(A_s\) the channel \(\Sel^{\opt n}\) is idempotent with range \(\enc_n(\Herm_{2^n})\opt V_s\). Apply the factors of
\(\Sel^{\opt n}\) one after another, each with the other blocks and
\(A_s\) as its reference, that is, write
\[
 \Sel^{\opt n}=\Sel^{(n)}\circ\cdots\circ\Sel^{(1)},
\]
where \(\Sel^{(i)}\) is \(\Sel\) on block~\(i\) and leaves the other blocks and \(A_s\) untouched. After a factor has acted, the vector is a sum
of products whose component on that block lies in \(\enc(\Herm_2)\).
Later factors act on the remaining component of each product and keep
this form. In detail, let \(x\in V_{kn+s}\), and suppose that the factors \(\Sel^{(1)},\ldots,\Sel^{(i-1)}\) have turned \(x\) into a sum of products \(\enc(X_1)\opt\cdots\opt\enc(X_{i-1})\opt y\), where \(y\) is a vector of the blocks \(i,\ldots,n\) and of \(A_s\); for \(i=1\) this is \(x\) itself. The factor \(\Sel^{(i)}\) does not act on the first \(i-1\) blocks. It replaces each \(y\) by its image under \(\Sel\) on block~\(i\), with the blocks \(i+1,\ldots,n\) and \(A_s\) as the reference. By property~(a) this image is a sum of products \(\enc(X_i)\opt y'\), where \(y'\) is a vector of the blocks \(i+1,\ldots,n\) and of \(A_s\). After all \(n\) factors
\[
 \Sel^{\opt n}x=\sum_l\enc(X_{1l})\opt\cdots\opt\enc(X_{nl})\opt v_l
\]
with \(X_{il}\in\Herm_2\) and \(v_l\in V_s\). The image of
\(\Sel^{\opt n}\) is therefore contained in the span
\(\enc_n(\Herm_{2^n})\opt V_s\) of the products
\(\enc(X_1)\opt\cdots\opt\enc(X_n)\opt v\), because \(\enc_n(X_1\otimes\cdots\otimes X_n)=\enc(X_1)\opt\cdots\opt\enc(X_n)\) and the matrices \(X_1\otimes\cdots\otimes X_n\) span \(\Herm_{2^n}\). Each factor fixes these
products, by property~(b) with the other blocks and \(A_s\) as the reference. So \(\Sel^{\opt n}\) is the identity on \(\enc_n(\Herm_{2^n})\opt V_s\), and its range is exactly this subspace. Since \(\Sel^{\opt n}\) maps every vector into the subspace on which it is the identity, \((\Sel^{\opt n})^2=\Sel^{\opt n}\). \qed

In quantum theory the image of \(\Sel^{\otimes n}\) is the
tensor power of the image of \(\Sel\), by local tomography. Here this
is the content of the proof, which uses the selector beside a
reference. Without local tomography the action of a channel on one block does not determine its action on the vectors of several blocks, which need not be sums of products. The properties of \(\Sel\) on \(V_k\) alone would therefore not suffice, and the proof uses properties (a) and~(b) with the other blocks in the reference.

\topic{All unitaries}
For a unitary \(W\) on \(n\) qubits put
\[
 \Gamma_W=(\enc_n\Ad_W\enc_n^{-1}\opt\id)\circ\Sel^{\opt n}\qquad\text{on }V_{kn+s}.
\]
This map first selects the code and then applies \(W\)
in the coordinates \(\enc_n\). Here \(\enc_n^{-1}\) is defined on the image of \(\enc_n\), because \(\enc_n\) is injective, as the maps of \eqref{eq:encprod} are, and \(\enc_n\Ad_W\enc_n^{-1}\opt\id\) is the linear map on \(\enc_n(\Herm_{2^n})\opt V_s\) with
\[
 (\enc_n\Ad_W\enc_n^{-1}\opt\id)\bigl(\enc_n(X)\opt v\bigr)=\enc_n(WXW^\dagger)\opt v\qquad(X\in\Herm_{2^n},\ v\in V_s).
\]
It is well defined, because the products \(\enc_n(X)\opt v\) form a copy of the tensor product \(\Herm_{2^n}\otimes V_s\), as in the proof of Lemma~\ref{lem:logical}. By part~(i), \(\Sel^{\opt n}\) maps \(V_{kn+s}\) into this subspace and fixes its vectors. Hence \(\Gamma_W\) is a linear map on all of \(V_{kn+s}\), and
\[
 \Gamma_W\bigl(\enc_n(X)\opt v\bigr)=\enc_n(WXW^\dagger)\opt v.
\]
On the encoded vectors \(\Gamma_W\) thus acts as \(\Ad_W\) acts on the matrices. The next lemma is the circuit model
on the code: \(\Delta_{\gH}\), \(\Delta_{\gT}\) and \(\Delta_{\CZ}\)
are a universal set of gates, a product of gates is a circuit, and
closure adds the limits of circuits.

\begin{lemma}[Logical unitaries]\label{lem:unitaries}
For every \(n\ge1\) and every unitary \(W\) on \(n\) qubits,
\(\Gamma_W\) is a deterministic channel on \(A_{kn}\).
\end{lemma}
\begin{proof}
Fix \(n\). Let \(\mathcal W\) be the set of such \(W\), that is, of the unitaries on \(n\) qubits for which \(\Gamma_W\) is a deterministic channel of the theory. Five steps show that \(\mathcal W\) contains every unitary.

\emph{Generators.} \(\mathcal W\) contains \(\gH\) and
\(\gT\) on each qubit and \(\CZ\) on each pair: apply
\(\Delta_{\gH}\), \(\Delta_{\gT}\) or \(\Delta_{\CZ}\) to the
corresponding blocks after \(\Sel^{\opt n}\). Let, for instance, \(W=\one\otimes\cdots\otimes\gH\otimes\cdots\otimes\one\) be \(\gH\) on qubit~\(i\), and let \(\Delta_{\gH}^{(i)}\) be \(\Delta_{\gH}\) on block~\(i\), with the other blocks and \(A_s\) as the reference. The composition \(\Delta_{\gH}^{(i)}\Sel^{\opt n}\) of two deterministic channels is a deterministic channel. By part~(i), the range of \(\Sel^{\opt n}\) is spanned by the products \(\enc(X_1)\opt\cdots\opt\enc(X_n)\opt v\). On such a product \(\Delta_{\gH}^{(i)}\) replaces \(X_i\) by \(\gH X_i\gH^\dagger\), by property~(b), and so does \(\enc_n\Ad_W\enc_n^{-1}\opt\id\). The two linear maps thus agree on the range of \(\Sel^{\opt n}\), and
\[
 \Delta_{\gH}^{(i)}\Sel^{\opt n}=(\enc_n\Ad_W\enc_n^{-1}\opt\id)\circ\Sel^{\opt n}=\Gamma_W.
\]
The same argument applies to \(\gT\), and to \(\CZ\) on the qubits \(i\) and~\(j\), with \(\Delta_{\CZ}\) on the blocks \(i\) and~\(j\).

\emph{Products.} \(\mathcal W\) is closed under
products, since \(\Gamma_{W'}\Gamma_W=\Gamma_{W'W}\) and a composition of deterministic channels is a deterministic channel. Indeed, \(\Gamma_W\) maps into the range of \(\Sel^{\opt n}\), on which \(\Sel^{\opt n}\) is the identity, so that
\[
 \Gamma_{W'}\Gamma_W=(\enc_n\Ad_{W'}\enc_n^{-1}\opt\id)(\enc_n\Ad_W\enc_n^{-1}\opt\id)\Sel^{\opt n}=(\enc_n\Ad_{W'W}\enc_n^{-1}\opt\id)\Sel^{\opt n}=\Gamma_{W'W},
\]
because \(\Ad_{W'}\Ad_W=\Ad_{W'W}\).

\emph{Limits.} \(\mathcal W\) is closed under
limits, since \(W\mapsto\Gamma_W\) is continuous on each \(V_{kn+s}\)
and deterministic channels are closed under operational limits~(F7). Indeed, let \(W_l\in\mathcal W\) with \(W_l\to W\). Then \(\Ad_{W_l}\to\Ad_W\) as linear maps on \(\Herm_{2^n}\). Since \(\Gamma_W\) depends linearly on \(\Ad_W\), \(\Gamma_{W_l}\to\Gamma_W\) as linear maps on each of the finite-dimensional spaces \(V_{kn+s}\). The outcome probabilities of a test, also beside a reference, depend linearly on these maps, so they converge, and \(\Gamma_W\) is a deterministic channel by closure.

\emph{The generated group.} Each available generator has finite order, \(\gH^2=\one\), \(\gT^8=\one\) and \(\CZ^2=\one\), so every inverse is a power of the corresponding generator, and \(\mathcal W\) contains the group they
generate: every element of this group is a product of the gates and their inverses, and \(\mathcal W\) is closed under products.

\emph{Density.} For \(n=1\), \(\gH\) and \(\gT\) alone generate a dense subgroup up to phases~\cite{universal}. For \(n\ge2\) the group generated by \(\gH,\gT\) and \(\CZ\) contains the controlled-NOT gate
\((\one\otimes\gH)\CZ(\one\otimes\gH)\), and it is dense in the unitary
group up to phases~\cite{universal}. This is the universality of
the Hadamard, \(\pi/8\) and controlled-NOT gates in the circuit model. Thus for every unitary \(W\) on \(n\) qubits there are elements \(G_l\) of the group and phases \(c_l\) with \(c_lG_l\to W\).
A phase of \(W\) does not change
\(\Gamma_W\), since \(\Ad_{cG}=\Ad_G\) for \(|c|=1\). So \(\Gamma_{c_lG_l}=\Gamma_{G_l}\) is a deterministic channel, \(c_lG_l\in\mathcal W\), and \(W\in\mathcal W\) by the step on limits. Hence \(\mathcal W\) contains every unitary.
\end{proof}

The two rings have different roles. The first supplies the block and
its one-qubit gates. A hub gate couples a block to a system on the hub wire \(\bar\rw_4'\) of the second ring, never two blocks. The second ring
therefore supplies the ancilla through which two blocks interact.
Universality needs the setting \(\gT\otimes\one\): the gates \(\gH\),
\(\CZ\) and \(\SWAP\) alone generate a finite group of real matrices. A finite group contains the limits of its elements, so closure adds nothing to it, and it does not contain all unitaries.

\newsection{Quantum theory inside the code}{sec:inside}
This section carries out Step~5 of the proof: dilations and positivity. It uses standard facts of quantum information theory
in the encoded picture. Every pure state is a unitary applied to
\(\ket{0^n}\). Every POVM and every instrument is a unitary on the
system and on ancilla qubits, followed by a measurement of the ancillas
in the computational basis. These are the dilations of Naimark and
Stinespring, and with \(\Gamma_W\) and the tests of \(\sigma_3\) they
give every state, measurement and instrument of quantum theory on the
code. Conversely, a matrix is positive if every projective measurement
assigns it nonnegative probabilities, and a map is completely positive
if its Choi matrix is positive. This shows that the code contains
nothing else.

\topic{States and measurements}
The product
\[
 \enc(\proj0)^{\opt n}=\enc_n(\proj{0^n})
\]
of steered states
is a normalized state (Fig.~\ref{fig:copies}a). Applying \(\Gamma_W\) shows that
\(\enc_n(\proj\psi)\in\Omega_{kn}\) for every unit vector \(\psi\),
since \(\ket\psi=W\ket{0^n}\) for a unitary \(W\). By
convexity
\[
 \enc_n(\rho)\in\Omega_{kn}
\]
for every density matrix
\(\rho\), which is a mixture of pure states. For the blocks this supplies what was missing at the end of Step~1: every encoded density matrix is a state, and not only the six steered states.

Let
\[
 z_a=e_{a_1|3}\opt\cdots\opt e_{a_n|3}\qquad(a\in\{\pm1\}^n)
\]
be
the product of the tests \(e_{a|3}=e^{\bar\rw_4}_{a|3}\) on \(n\) blocks.
By \eqref{eq:E1},
\[
 z_a\bigl(\enc_n(X)\bigr)=\bra aX\ket a
\]
in the joint
eigenbasis of the matrices \(\sigma_3\). In the encoded picture
\(z\) is the measurement in the computational basis.

The following construction shows that every POVM on \(n\) qubits is implemented on the code: for every POVM \((E_b)_b\) there is an observation \((f_b)_b\) of \(A_{kn}\) whose effective operators are the \(E_b\). This is one half of the second claim of part~(ii) of Theorem~\ref{thm:code}, and the other half follows under Positivity below. The construction is Naimark's dilation, carried out with the channels \(\Gamma_W\) of Lemma~\ref{lem:unitaries}. We first recall it in quantum theory. Let \((E_b)_{b<q}\) be a POVM
on \(n\) qubits. Choose \(r\) with \(2^r\ge q\), and write \(\ket b\), with \(b=0,\ldots,2^r-1\), for the joint eigenbasis of the matrices \(\sigma_3\) on \(r\) qubits, the computational basis. There is thus a basis vector \(\ket b\) for each label \(b<q\). The map
\[
 \ket\psi\otimes\ket{0^r}\mapsto\sum_{b<q}E_b^{1/2}\ket\psi\otimes\ket b
\]
is an isometry, because the \(E_b\) sum to \(\one\): for vectors \(\phi\) and \(\psi\) of \(n\) qubits the images have the inner product
\[
 \sum_{b,b'<q}\bra\phi E_b^{1/2}E_{b'}^{1/2}\ket\psi\,\langle b|b'\rangle=\sum_{b<q}\bra\phi E_b\ket\psi=\langle\phi|\psi\rangle,
\]
since \(\langle b|b'\rangle=\delta_{bb'}\), and \(\langle\phi|\psi\rangle\) is also the inner product of \(\ket\phi\otimes\ket{0^r}\) and \(\ket\psi\otimes\ket{0^r}\). Extend it to a
unitary \(W\) on \(n+r\) qubits: it maps the subspace of the vectors \(\ket\psi\otimes\ket{0^r}\), of dimension \(2^n\), onto a subspace of the same dimension, and an orthonormal basis of the orthogonal complement of the first subspace can be mapped onto one of the second. This is Naimark's dilation of
the POVM: the unitary \(W\) on the system and \(r\) ancilla qubits,
followed by a measurement of the ancillas in the computational basis. Indeed, the component of \(W(\ket\psi\otimes\ket{0^r})\) along \(\ket b\) is \(E_b^{1/2}\ket\psi\otimes\ket b\) for \(b<q\) and zero for \(b\ge q\). The measurement of the ancillas therefore gives an outcome \(b<q\) with the probability \(\|E_b^{1/2}\psi\|^2=\bra\psi E_b\ket\psi\), and every outcome \(b\ge q\) with probability zero. Both are linear in \(\proj\psi\), and these projectors span \(\Herm_{2^n}\), so that
\[
 \Tr\bigl[(\one\otimes\proj b)\,W(X\otimes\proj{0^r})W^\dagger\bigr]=
 \begin{cases}\Tr(E_bX), & b<q,\\ 0, & b\ge q,\end{cases}
\]
for every \(X\in\Herm_{2^n}\).

In the theory the same steps are operations on blocks. Adjoin \(r\) ancilla blocks in the state
\(\enc(\proj0)\), apply \(\Gamma_W\), measure \(z\) and keep the label
\(b\) read on the adjoined blocks. In detail, label the outcomes of \(z\) on the \(r\) adjoined blocks by \(b\), as the basis vectors \(\ket b\), so that \(z_b(\enc_r(Y))=\bra bY\ket b\) by the formula for \(z_a\) above, and put
\[
 f_b'(v)=(u_{kn}\opt z_b)\bigl(\Gamma_W(v\opt\enc_r(\proj{0^r}))\bigr)\qquad(v\in V_{kn},\ b<2^r).
\]
Here \(\enc_r(\proj{0^r})=\enc(\proj0)^{\opt r}\) is the state of the ancilla blocks, \(\Gamma_W\) acts on all \(n+r\) blocks, and \(u_{kn}\) discards the first \(n\) blocks, whose labels are not kept. Each \(f_b'\) is an effect of \(A_{kn}\), because adjoining a prepared state, applying the deterministic channel \(\Gamma_W\) of Lemma~\ref{lem:unitaries}, testing and discarding are operations of the theory (F6). The \(f_b'\) sum to \(u_{kn}\), because \(\sum_bz_b=u_{kr}\) by \eqref{eq:discard}, \(\Gamma_W\) preserves the discard and the ancilla state is normalized. So \((f_b')_{b<2^r}\) is an observation of \(A_{kn}\).

Since \(\Gamma_W\) begins with the
selector, an input \(v\) enters only through
\[
 X=\enc_n^{-1}\Sel^{\opt n}v.
\]
Indeed, the selector \(\Sel^{\opt(n+r)}\) at the beginning of \(\Gamma_W\) acts on \(v\opt\enc_r(\proj{0^r})\) as \(\Sel^{\opt n}\) on \(v\) and as \(\Sel^{\opt r}\) on the ancilla blocks, which it leaves unchanged by part~(i). Also by part~(i), \(\Sel^{\opt n}v\) lies in \(\enc_n(\Herm_{2^n})\), so that it equals \(\enc_n(X)\) for exactly one matrix \(X\), since \(\enc_n\) is injective. Hence
\[
 \Sel^{\opt(n+r)}\bigl(v\opt\enc_r(\proj{0^r})\bigr)=\enc_n(X)\opt\enc_r(\proj{0^r})=\enc_{n+r}\bigl(X\otimes\proj{0^r}\bigr),
\]
and \(\Gamma_W\) then applies \(W\) in the coordinates \(\enc_{n+r}\), which gives \(\enc_{n+r}(W(X\otimes\proj{0^r})W^\dagger)\). The effective operator of \(u_{kn}\opt z_b\) is \(\one\otimes\proj b\), because
\[
 (u_{kn}\opt z_b)\bigl(\enc_n(Y_1)\opt\enc_r(Y_2)\bigr)=\Tr(Y_1)\,\bra bY_2\ket b=\Tr\bigl[(\one\otimes\proj b)(Y_1\otimes Y_2)\bigr]
\]
by \(u_{kn}\circ\enc_n=\Tr\) and the formula for \(z_b\), and these products span the encoded vectors of \(n+r\) blocks. Hence
\[
 f_b'(v)=\Tr\bigl[(\one\otimes\proj b)\,W(X\otimes\proj{0^r})W^\dagger\bigr],
\]
the probability of the outcome \(b\) in Naimark's dilation of \(X\). The label \(b\) then has probability
\[
 \Tr(E_bX)\quad\text{for }b<q,\qquad 0\quad\text{for }b\ge q.
\]
Merge the labels
\(b\ge q\) with \(b=0\), that is, put
\[
 f_0=f_0'+\sum_{b\ge q}f_b',\qquad f_b=f_b'\quad(0<b<q).
\]
Joining labels is an operation of (F6), and the merged labels have probability zero for every input. This gives an observation \((f_b)_{b<q}\) of
\(A_{kn}\) with
\[
 f_b\bigl(\enc_n(X)\bigr)=\Tr(E_bX).
\]
More generally
\[
 f_b(v)=\Tr(E_bX)\quad\text{with }X=\enc_n^{-1}\Sel^{\opt n}v
\]
for every \(v\in V_{kn}\). The effective operator of \(f_b\) is thus \(E_b\), and the observation \((f_b)_b\) acts on the code as the POVM \((E_b)_b\).

\topic{Positivity}
Let \(v=\enc_n(X)\) be a normalized state. Then \(\Tr X=u_{kn}(v)=1\).
For each unit vector \(\psi\) the last construction gives an effect
\(f\) with
\[
 \bra\psi X\ket\psi=f(v)\ge0,
\]
from the POVM with the
elements \(\proj\psi\) and \(\one-\proj\psi\). So \(X\) is a density
matrix. By part (i), \(\Sel^{\opt n}\) maps \(\Omega_{kn}\) into
\(\Omega_{kn}\cap\enc_n(\Herm_{2^n})\) and fixes
\(\enc_n(\Den(\C^{2^n}))\). Hence
\[
 \Sel^{\opt n}\Omega_{kn}=\enc_n\bigl(\Den(\C^{2^n})\bigr).
\]

Next let
\((e_b)_b\) be an observation of \(A_{kn}\) and define \(E_b\) by
\[
 \Tr(E_bX)=e_b\bigl(\enc_n(X)\bigr),
\]
the effective operator of \(e_b\). Then
\(0\le\bra\psi E_b\ket\psi\le1\), since \(\enc_n(\proj\psi)\) is a state,
and \(\sum_bE_b=\one\), since \(u_{kn}\circ\enc_n=\Tr\). So \((E_b)_b\)
is a POVM, and every POVM arises from some \((f_b)_b\). This is part
(ii). In particular the effective operator of every effect of the blocks is a POVM element, which Step~1 left open. For a table in \(\PS(A_{kn};G)\), each entry
\(e_{b|y}(\Sel^{\opt n}\omega_x)\) equals
\(\Tr(\rho_xE_{b|y})\) with \(\enc_n(\rho_x)=\Sel^{\opt n}\omega_x\).
Conversely, every table in \(\PQ(2^n;G)\) is obtained from
\(\omega_x=\enc_n(\rho_x)\), which \(\Sel^{\opt n}\) fixes.

\topic{Instruments}
Let \((T_o)_o:A_{km}\to A_{kn}\) be an instrument and
\[
 \Phi_o=\enc_n^{-1}\,\Sel^{\opt n}T_o\,\enc_m.
\]
This is a linear map
from \(\Herm_{2^m}\) to \(\Herm_{2^n}\), which is extended complex
linearly to all matrices. Put \(D=2^m\) and write
\[
 \proj{\Omega_D}=\sum_\ell X_\ell\otimes Y_\ell
\]
with Hermitian
matrices. The branch \(\id\opt\Sel^{\opt n}T_o\) takes the state
\[
 \enc_{2m}(\proj{\Omega_D})=\sum_\ell\enc_m(X_\ell)\opt\enc_m(Y_\ell)
\]
to
\[
 \sum_\ell\enc_m(X_\ell)\opt\enc_n\bigl(\Phi_o(Y_\ell)\bigr)
 =\enc_{m+n}\bigl((\id\otimes\Phi_o)(\proj{\Omega_D})\bigr).
\]
A substate
of this form has a positive matrix, as just shown. Multiplying by \(D\)
gives the Choi matrix of \(\Phi_o\),
\begin{equation}
 \chi_o=D(\id\otimes\Phi_o)(\proj{\Omega_D})
     =\sum_{i,j=0}^{D-1}\ket i\!\bra j\otimes\Phi_o(\ket i\!\bra j)
     \ \ge\ 0 . \label{eq:choi}
\end{equation}
So \(\Phi_o\) is completely positive by Choi's
criterion~\cite{choi}. This is the usual argument with the Choi
matrix: the map is applied to one half of a maximally entangled state,
and the other half is the reference. The sum of the \(\Phi_o\)
preserves the trace, because \(\Sel^{\opt n}\) and \(\sum_oT_o\)
preserve the discard.

Conversely let \((\Phi_o)_o\) be completely positive maps from \(m\) to
\(n\) qubits whose sum is trace preserving. Choose
Kraus operators \(K_{o,\ell}\) for them, so that
\[
 \Phi_o(X)=\sum_\ell K_{o,\ell}XK_{o,\ell}^\dagger,\qquad
 \sum_{o,\ell} K_{o,\ell}^\dagger K_{o,\ell}=\one .
\]
Choose \(r\) with \(2^r\) at least the number of Kraus labels and
\(n+r\ge m\). Assign to each label a different vector \(\ket{o,\ell}\)
of the joint eigenbasis of the matrices \(\sigma_3\) on a register of
\(r\) qubits, and define an operator \(J\) from \(m\) qubits to \(n\)
qubits and the register by
\begin{equation}
 J\ket\psi=\sum_{o,\ell}K_{o,\ell}\ket\psi\otimes\ket{o,\ell}.
 \label{eq:dilation}
\end{equation}
Then \(J^\dagger J=\one\). This is the Stinespring dilation of
the instrument, with the register in the role of the environment. The rule
\[
 \ket\psi\otimes\ket{0^{n+r-m}}\mapsto J\ket\psi
\]
is therefore an
isometry between two subspaces of \(n+r\) qubits, and completing
orthonormal bases extends it to a unitary \(W\) on \(n+r\) qubits.
Adjoin \(n+r-m\) blocks in the
state \(\enc(\proj0)\), apply \(\Gamma_W\), measure \(z\) on the \(r\)
register blocks and keep \(o\). Register labels that belong to no Kraus
label have probability zero and are assigned to one of the outcomes.
For an input \(\enc_m(X)\) the state
after \(\Gamma_W\) is \(\enc_{n+r}(JXJ^\dagger)\), and the labels that
belong to \(o\) leave \(\enc_n(\Phi_o(X))\) on the first \(n\) blocks,
by the encoded picture \eqref{eq:picture}.
The resulting instrument therefore satisfies
\[
 T_o\enc_m=\enc_n\Phi_o,
\]
also beside references. This is part (iii),
and Theorem~\ref{thm:code} is proved.

\topic{Where the premises enter}
Premise (R) is used through one realization of \(P^\star\), and only
through the marginals of the table in \sref{sec:rings} specified in Lemma~\ref{lem:tests}, Eqs.~\eqref{eq:pair} and~\eqref{eq:tests}. Principle (IC) is used
once, in Lemma~\ref{lem:steer}, for the Bell measurements of the ring
laboratories, and only for protocols with two bits, one transmitted bit and two settings for each laboratory. Closure of deterministic channels makes \(\Lambda_U\) and
\(\Gamma_W\) exact. Normalized preparation branches turn the swapped
links and the steered states into preparations. Local tomography is not
assumed, and the states and effects of \(A_{kn}\) outside the code
remain unconstrained.
\end{document}